\documentclass[12pt]{article}
\usepackage[margin=1in]{geometry}
\usepackage{amsmath,amssymb,amsthm,mathtools,array,parskip,booktabs,graphicx,tikz,type1cm,pgfplots,natbib,placeins, enumerate,hyperref}
\usepackage[font=small,labelfont=bf,margin=0.5cm,skip=10pt]{caption}
\pgfplotsset{compat=1.18} 
\usetikzlibrary{arrows.meta,calc,positioning}
\definecolor{userblue}{RGB}{4,96,230}
\definecolor{creatorred}{RGB}{203,3,9}
\definecolor{notefill}{RGB}{237,244,250}
\definecolor{noteborder}{RGB}{111,131,143}
\newcommand{\E}{\mathbb E}
\newcommand{\Prb}{\mathbb P}

\newcommand{\N}{\mathcal N}

\newcommand{\norm}[1]{\left\lVert #1\right\rVert}

\title{Learning to Compete: Intellectual Property \\ and Generative AI}
\author{Peter Achim\thanks{Department of Economics, University of York. Email: \texttt{peter.achim@york.ac.uk}.}}

\definecolor{human}{RGB}{160,56,43}
\definecolor{ai}{RGB}{34,91,142}
\definecolor{muted}{RGB}{83,94,100}

\allowdisplaybreaks[2]

\usepackage{microtype}
\newtheorem{proposition}{Proposition}
\newtheorem{lemma}{Lemma}
\newtheorem{theorem}[proposition]{Theorem}

\begin{document}
\maketitle
\begin{abstract}
This paper develops a microeconomic framework for generative AI as a prompt-responsive production technology whose productive capabilities are learned from existing intellectual works. The quantity and composition of the training corpus determine how accurately the technology can produce works with particular characteristics. By integrating statistical learning with a model of differentiated-product competition, the paper examines the economic foundations and optimal design of intellectual property rights. Under individual input rights, competition from AI can reduce intellectual production sufficiently to constrain its own learning. Collective input rights sustain production incentives but can make the acquisition of training information commercially infeasible. Output protection can simultaneously increase human production and improve AI accuracy by inducing the production of informative works. The optimal assignment of intellectual property rights depends on the differentiation of intellectual works, the efficiency of learning, and the commercial feasibility of compensating creators.
\end{abstract}
\section{Introduction}

Much of the economic value of an artist resides in their ability to produce works that do not yet exist. An artist can apply their techniques and stylistic sensibilities to different subjects, respond to commissions and produce new works for different purposes. Generative AI has made these productive capabilities commercially accessible to other producers. Within weeks of the release of Stable Diffusion in 2022, the name of the illustrator Greg Rutkowski had reportedly appeared in more than 90,000 image-generation prompts \citep{Heikkila2022}. In 2023, OpenAI introduced restrictions on prompts requesting images in the style of living artists when releasing DALL-E 3 \citep{OpenAIDALLE2023}. The economic problem arises because the works through which artists earn their income also provide the information that enables AI to compete with them for future income. Unrestricted access to this information facilitates the development of AI but may undermine the incentives to produce it. Giving creators control over access can preserve these incentives but may impede the acquisition of socially valuable productive capabilities. How should intellectual property rights be designed when the development of a competing technology depends on the continued production of its competitors?

I develop a microeconomic framework for generative AI based on its interpretation as a prompt-responsive production technology. A user directs productive activity by submitting a prompt, and the technology produces a work whose intellectual characteristics depend on the capabilities acquired through training. The framework is organized around a fundamental distinction in intellectual production between \textit{content}, over which consumers agree, and \textit{style}, over which their preferences differ. Creators serve separate audiences and produce works that provide noisy observations of both shared content and individual styles. The platform learns shared characteristics from the entire training corpus and individual characteristics from the corresponding creators' catalogs. It makes its learned capabilities available to imitators, who use prompts to direct production toward the characteristics desired by particular audiences. Creators choose their production quantities in anticipation of subsequent learning and competition, making the supply of training information endogenous. 

I first show that unrestricted imitation weakens creators'  incentives to produce intellectual works. A creator's works supply information about both their individual style and the content shared across the genre. Learning individual styles enables AI to compete with creators in their respective markets, giving creators an incentive to restrict production to preserve the commercial value of their styles. Learning shared content enables AI to compete in every market, so that production by each creator reduces the returns to production throughout the genre. When consumer preferences are sufficiently homogeneous, aggregate human production remains finite even as the population of creators grows without bound, and the platform cannot learn shared content perfectly. When consumer preferences are highly diverse, individual production remains positive but vanishes in the limit as learning becomes more efficient. Under unrestricted access to creators' works for AI training, the competitive consequences of learning can thus undermine its informational foundations.

A natural remedy to restore incentives for human production is to give creators control over the use of their works for AI training. Under individual input rights, each creator controls whether their works may be used for training and receives compensation for the commercial losses attributable to granting permission. Individual input rights can limit the ability of AI to imitate creators' styles, but this protection has two weaknesses. First, when consumer preferences are relatively homogeneous, the platform can acquire much of the economically valuable information contained in each catalog from alternative sources. Individual input rights then offer creators little exclusion power and consequently fail to prevent the contraction of production and the resulting scarcity of training information. Sustaining creators' production incentives may therefore require them to negotiate collectively. Under collective input rights, creators coordinate their licensing decisions and can withhold the entire corpus. Each creator thereby secures the commercial revenues available in the absence of AI, and production returns to its monopoly level. This provides an economic rationale for collective licensing independently of its role in reducing transaction costs.

Second, when consumer preferences are highly diverse, then the exclusion power that sustains human production can also make individual AI training commercially non-viable. For sufficiently diverse preferences, the compensation required to secure training permission can exceed the commercial returns to learning, even when learning individual styles is socially desirable. In this case, it can be socially optimal to protect creators' output by requiring AI-generated works to maintain a minimum intellectual distance from protected human works. Since all human works remain available for training, the additional production induced by output protection expands the information available to the platform. This enables the platform to estimate consumer preferences more accurately and to identify permissible responses that better satisfy these preferences. Extending output protection can therefore simultaneously increase human production and improve AI accuracy.

The optimal assignment of intellectual property rights depends on the diversity of consumer preferences, the commercial feasibility of compensating creators, and the informational productivity of their works. When collective compensation can be financed and the informational benefits of monopoly production justify its resource cost, collective input rights maximize welfare when consumer preferences are relatively homogeneous, and individual input rights maximize welfare when preferences are sufficiently diverse. When collective compensation cannot be financed, individual input rights and output protection yield equal welfare at limited differentiation. Individual input rights are optimal at intermediate degrees of differentiation, and output protection is optimal beyond the threshold at which individual learning ceases to be commercially profitable. As AI training becomes more efficient, smaller catalogs suffice to develop accurate productive capabilities, reducing the social value of preserving monopoly investment incentives and narrowing the range of preference environments in which collective input rights are optimal. Technological progress can therefore change the optimal assignment of intellectual property rights even when consumer preferences and production costs remain unchanged.

\paragraph{Related literature.}

The representation of generative AI developed in this paper relates particularly closely to \citet{LiangLu2026}. They model a generative technology as a closure operator mapping a corpus of existing works into a set of attainable works and develop a counterfactual criterion for copyright infringement. I introduce a prompt-responsive production rule that characterizes the technology's ability to produce works with particular desired characteristics. Prompts identify productive objectives, and the composition of the corpus determines the accuracy with which the technology can attain each objective. Preferences over intellectual characteristics, following \citet{Lancaster1966}, determine the economic value of the corresponding productive capabilities. This allows for an analysis of competition between human and AI production, the commercial incentives to acquire particular capabilities and the effects of intellectual property rights on the production function learned by the platform. The role of prompts in directing productive activity also connects the framework to the analysis of steerability in \citet{VafaBentleyKleinbergMullainathan2025}.

The recent economics literature on generative AI examines copyright, the acquisition of training information and the incentives to produce intellectual works \citep{Gans2026,YangZhang2025,DaiFarboodiGolrezaeiShahshahani2026}. \citet{DaiFarboodiGolrezaeiShahshahani2026} study endogenous information production for a technology that learns a common state from correlated signals. They identify the adverse consequences of decentralized contracting for information production and propose a data intermediary to internalize cross-creator externalities. The framework developed here accommodates multiple productive objectives and derives the commercial returns to learning from competition in the markets for the goods that the technology can produce. The capabilities acquired through learning determine the commercial opportunities of the information suppliers, their compensation for granting training permission and their incentives to produce. This structure makes it possible to characterize both the platform's incentives to acquire different kinds of information and the consequences of regulating its permissible outputs. Related contributions examine creator sharing and platform acquisition \citep{BaeZhang2026}, alternative sources of training information \citep{TaitlerMadmonTennenholtzBenPorat2025}, the effect of compensation on creator displacement \citep{LuoManzoorYangYao2026}, and alternative arrangements for consent, revenue sharing and procurement \citep{KeinanBenPorat2026,Chaimanowong2026,AiSimchiLeviXu2025}.

The interpretation of intellectual works as observations of productive capabilities connects the analysis to the economics of copying and indirect appropriability \citep{NovosWaldman1984,Johnson1985,Liebowitz1985}, reverse engineering \citep{SamuelsonScotchmer2002}, and cumulative innovation \citep{Scotchmer1991,GreenScotchmer1995,BessenMaskin2009}. Existing intellectual products provide information that enables subsequent productive activity and thereby affects the incentives to develop and produce those products. The learning model characterizes the capabilities that can be acquired from intellectual works and the commercial applications of these capabilities. The analysis also builds on the economics of informational externalities \citep{AcemogluMakhdoumiMalekianOzdaglar2022,BergemannBonattiGan2022,Ichihashi2021} and the nonrival nature of data \citep{JonesTonetti2020}. In the environment studied here, the informational relationship between works and the substitutability of the resulting products in consumption jointly determine the commercial value of information. This relationship has implications for the literature on data valuation \citep{GhorbaniZou2019,WangDengChibaOkabeBarakSu2024}, since the contribution of a work to statistical learning need not correspond to its economic value or the compensation required to acquire it.

The analysis of individual and collective input rights draws on the literature on contracting with externalities \citep{Segal1999,Segal2003}, collective copyright administration and patent pools \citep{BesenKirbySalop1992,LernerTirole2004,Gallini2011}, and data unions \citep{CongMayer2026}. I derive the disagreement payoffs in the licensing game from the productive capabilities attainable following refusal and the competition generated by these capabilities. Coordinating rights over informationally substitutable works increases collective exclusion power and can prevent acquisition that would be commercially feasible under individual ownership, consistent with the economics of substitute patent pools in \citet{LernerTirole2004}. In the present environment, the associated increase in protected commercial revenues also sustains investment in the production of information. The welfare consequences of collective ownership consequently depend on the informational benefits and resource costs of the additional production and on the commercial feasibility of acquiring its information.

The treatment of output protection relates to the economics of patent breadth and copyright protection \citep{LandesPosner1989,GilbertShapiro1990,Klemperer1990}, overlapping exclusion rights \citep{HellerEisenberg1998}, and the legal debate over learning from copyrighted works \citep{LemleyCasey2021,Hendersonetal2023,USCO2025}. By representing the scope of protection as a constraint on the platform's response-design problem, I derive its effect on the intellectual characteristics of competing products and the informational returns to human production. This establishes a complementarity between intellectual property protection and learning through the endogenous production of training information. The resulting welfare analysis also relates to the economics of business stealing and excessive entry \citep{MankiwWhinston1986,BerryWaldfogel1999}. I identify the informational productivity of human works as a determinant of the social value of protecting intellectual production and characterize how improvements in learning affect the optimal assignment of intellectual property rights.

\section{Empirical Evidence on Training Information}
\label{sec:evidence}

\paragraph{The acquisition of productive capabilities.} Developers of generative AI acquire intellectual works through a variety of licensing arrangements. Large collections of images can be acquired at remarkably low prices per image. In 2024, Freepik reported licensing most of its catalog of approximately 200 million images to two large technology companies for between two and four cents per image \citep{ReutersTrainingData2024}. Shutterstock's initial agreements with technology companies were reportedly worth between \$25 million and \$50 million each \citep{ReutersTrainingData2024}. Shutterstock distributes an average of 20 percent of its data-licensing revenues among contributors, with individual payments determined primarily by the quantity of their content included in licensed datasets \citep{ShutterstockContributorFund2026}. A substantial aggregate market for training information can thus coexist with limited compensation for individual creators. An economic explanation lies in the availability of informational substitutes: when thousands of photographers provide observations of similar subjects and visual characteristics, withholding the works of any one photographer may have little effect on what an AI developer can learn.

The terms of acquisition can be quite different when developers seek to reproduce the distinctive characteristics of particular creators. Tess, an image-generation platform operating between 2024 and 2026, trained individual models on between 10 and 20 works from each participating illustrator. This enabled customers to generate illustrations on subjects that the artist had never drawn, using the artist's distinctive style. Artists received negotiated royalty advances of between \$400 and \$5,000 and were entitled to 50 percent of the revenues generated through the use of their models \citep{TessHowItWorks2024,TessRetrospective2026}. ElevenLabs operates a similar market in which performers license digital reproductions of their voices and receive payments according to their use \citep{ElevenLabsPayouts2026}. Customers of these services seek characteristics associated with particular individuals, giving the developers a reason to acquire works from those individuals specifically. The contractual terms of bulk and individual licenses differ sufficiently to preclude direct comparisons of prices. The organization of these markets nevertheless suggests that the availability of alternative sources of information is an important determinant of creators' bargaining positions.

\paragraph{The supply of training information.} The commercial consequences of AI for creators can affect the availability of the intellectual works from which developers learn. \citet{DemirciHannaneZhu2025} estimate that the introduction of image-generation technologies reduced job postings for image-creation services on an online freelancing platform by approximately 17 percent. Of particular interest for the analysis in this paper is how creators respond when their own works are used for training. \citet{PeukertEtAl2025} investigate this question using the release of a dataset of 25,000 photographs by Unsplash for commercial AI research in 2020. Photographers whose works were included subsequently contributed fewer photographs and were more likely to leave the platform. These responses were stronger among professional photographers and those more extensively affected by the release. The authors also document changes in the variety and novelty of subsequent contributions. The acquisition of an existing collection of photographs can therefore affect the quantity and composition of the information that a developer will be able to acquire from the same source in the future. Whether this response reduces the aggregate supply of training information also depends on the extent to which photographers continue to produce and publish their works elsewhere.

Creators' concerns about the commercial consequences of learning also become apparent in negotiations over training permission. Of the 325 illustrators approached during Tess's initial recruitment campaign, approximately 6.5 percent agreed to participate. Artists expressed concerns about the commercial value of their distinctive styles, control over their use, and the consequences for their professional reputation \citep{TessRetrospective2026}. Similar concerns arise in publishing. Survey evidence among authors indicates that those who perceive a greater risk of being replaced by AI demand higher compensation and are less willing to grant training permission \citep{AuthorsSentiment2026}. For an illustrator considering whether to license their works, the relevant commercial question is how much income they can earn from the license and how much income they stand to lose when customers can generate new illustrations in their style. The capabilities that a developer seeks to acquire thus have consequences for the terms on which creators are willing to supply the information needed to acquire them.

\paragraph{Collective licensing.} Organizations representing creators have begun to develop collective arrangements for licensing intellectual works to AI developers. In 2025, the Swedish music collecting society STIM introduced a collective AI license for participating songwriters and publishers, combining a fixed training fee with a share of revenues from the resulting AI service \citep{STIMAILicense2025}. In 2026, the British Copyright Licensing Agency, in collaboration with organizations representing authors and publishers, introduced an opt-in collective license for AI training \citep{ALCSAILicense2026}. These arrangements allow developers to negotiate access to entire collections of works and enable participating rightsholders to coordinate the terms on which their information is made available. Collective bargaining also extends to the acquisition and commercial use of capabilities associated with individual creators. In 2024, SAG-AFTRA negotiated agreements with Narrativ covering the commercial use of individual performers' digital voice replicas and with Ethovox covering the acquisition of recordings for a foundational voice model \citep{SAGAFTRAAI2026,SAGAFTRAEthovox2024}. The Narrativ agreement provided for individual consent to commercial uses of a performer's voice, while the Ethovox agreement provided compensation for contributing recordings to the development of a shared productive capability, including participation in subsequent revenues. These arrangements illustrate how collective institutions can coordinate access to training information, determine compensation, and regulate the commercial use of the capabilities acquired through learning.

\paragraph{The commercial feasibility of licensing.} The ability to acquire training information through licensing depends on whether developers can generate sufficient revenues from the resulting capabilities to compensate creators. The experience of Tess illustrates the difficulties involved. The platform ceased operating in January 2026 after approximately twenty months, having generated gross revenues of \$12,172 and paid royalty advances of \$18,000. None of its participating artists generated sufficient usage royalties to exceed their advance. Its founder attributed the closure to limited demand, difficulties recruiting artists, legal uncertainty, and resource constraints \citep{TessRetrospective2026}. Similar difficulties arose in the market for digital voice replicas. Narrativ established a marketplace for individually licensed voices but ultimately discontinued its operations because it was unable to generate sufficient revenues to sustain the business \citep{NarrativClosure2025}. Although the contribution of licensing costs to these commercial failures cannot be isolated, both experiences illustrate the difficulties of generating revenues from learned capabilities on a scale sufficient to sustain a business that compensates the owners of the underlying information.

Other markets have generated substantial revenues for owners of training information. In academic publishing, Informa's 2024 agreement with Microsoft included an initial data-access payment exceeding \$10 million and recurring payments over three years \citep{InformaMarketUpdate2024}. Continuing commercial operations based on licensed creative works can also be found in image and voice generation. Getty Images operates generative-image services trained on licensed content, and ElevenLabs has extended its licensing activities from individual voices to music \citep{Getty10Q2026,ElevenLabsUMG2026}. The commercial prospects of licensing depend on the capabilities that developers can acquire from intellectual works, the demand for the products that these capabilities enable, and the compensation required to acquire the underlying information. An economic analysis of licensing must therefore account for both the commercial opportunities that learning creates for AI developers and those that it affects for creators.

\section{Model}\label{sec:model}

We consider a genre of intellectual works with $n$ local markets, each comprising a unit mass of consumers and one prospective human creator. A platform learns from the creators' works and sells access to its technology to a competitive fringe of AI imitators. A regulator determines the intellectual property rights governing the acquisition of works for training and the commercialization of AI outputs.

\paragraph{Creators.}
A work has content $x\in\mathbb R^d$ and style $y\in\mathbb R^d$. The genre has common characteristics $(t,0)$, with common style normalized to zero. Creator $i$ produces works with characteristics $(t+\alpha_i,\beta_i)$, where
\begin{equation}
 \alpha_i\sim\N(0,\sigma^2 I_d),\qquad
 \beta_i\sim\N(0,\delta^2 I_d).
\end{equation}
The draws are independent across creators, characteristics and coordinates. The parameter $\sigma^2>0$ measures content heterogeneity and $\delta^2\geq0$ measures stylistic differentiation. Creator $i$ chooses a catalog size $k_i\in[0,1]$ at cost $ck_i$, where $c>0$. The catalog provides a capacity of $k_i$ saleable works. At the sales stage, the creator sets a price $p_i\geq0$ and sells a quantity $s_{H,i}\leq k_i$. Sales incur no additional costs and unsold works have no salvage value. Including any license payment $F_i$, the creator's profit is
\begin{equation}
 \pi_i=p_i s_{H,i}+F_i-ck_i.
\end{equation}
The creator maximizes expected profit.

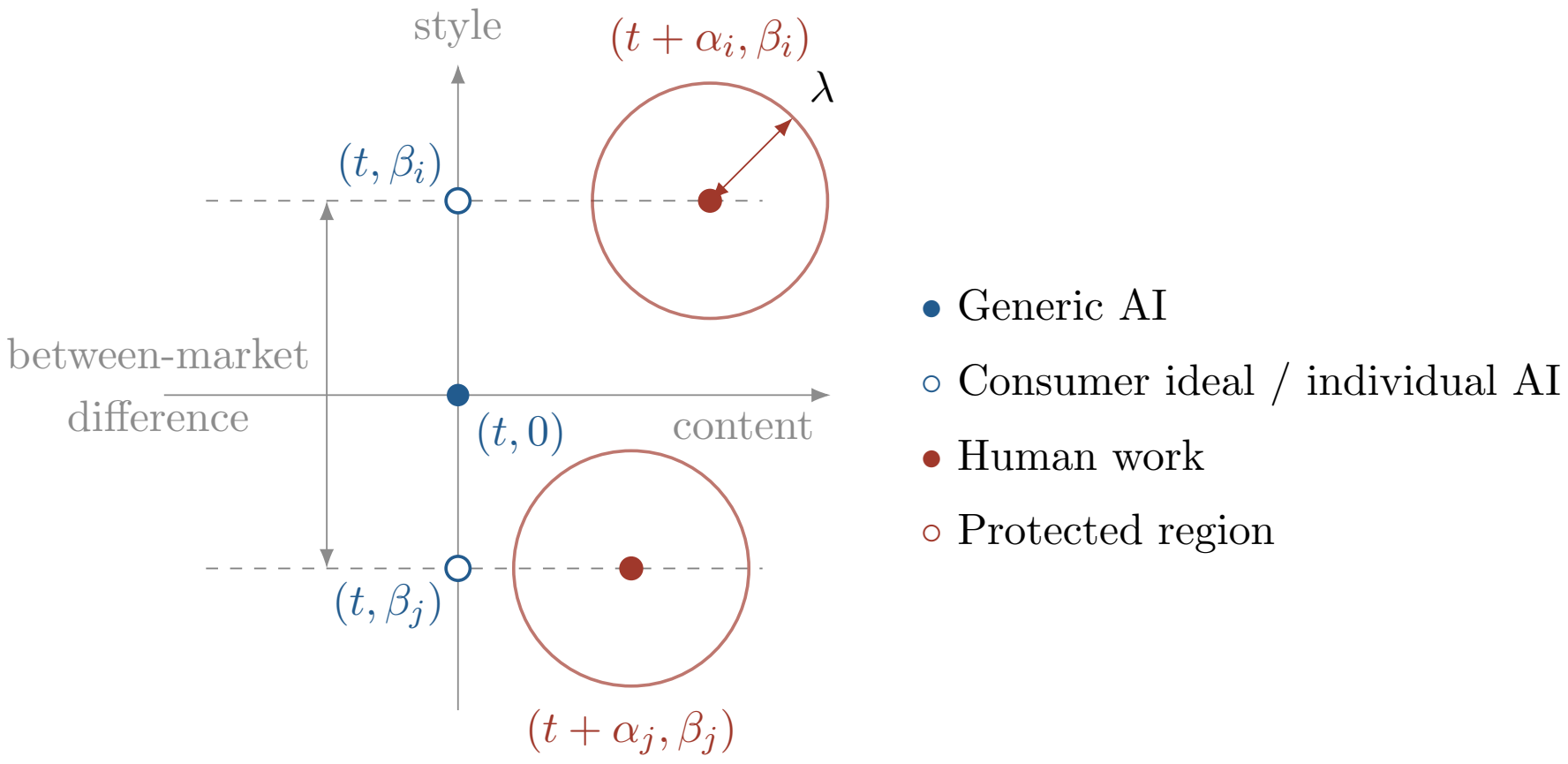
\begin{figure}[t]
\centering
\resizebox{0.72\linewidth}{!}{%
\begin{tikzpicture}[x=.92cm,y=.92cm,>=Latex,font=\small]
\draw[->,gray!90] (-.4,0)--(5.95,0)
 node[below left] {content};
\draw[->,gray!90] (2.4,-3.0)--(2.4,3.15)
 node[above] {style};
\draw[dashed,gray] (0,1.85)--(5.3,1.85);
\draw[dashed,gray] (0,-1.65)--(5.3,-1.65);

\fill[ai] (2.4,0) circle (2.8pt)
 node[below right,inner sep=4pt] {$(t,0)$};
\draw[ai,thick,fill=white] (2.4,1.85) circle (3pt)
 node[above left,inner sep=3pt] {$(t,\beta_i)$};
\draw[ai,thick,fill=white] (2.4,-1.65) circle (3pt)
 node[below left,inner sep=3pt] {$(t,\beta_j)$};

\fill[human] (4.8,1.85) circle (3pt);
\node[anchor=south,text=human] at (4.8,3.02)
 {$(t+\alpha_i,\beta_i)$};
\fill[human] (4.05,-1.65) circle (3pt);
\node[anchor=north,text=human] at (4.05,-2.83)
 {$(t+\alpha_j,\beta_j)$};

\draw[human,thick,opacity=.68]
 (4.8,1.85) circle (1.12);
\draw[human,thick,opacity=.68]
 (4.05,-1.65) circle (1.12);
\draw[<->,human] (4.8,1.85)--++(.79,.79)
 node[above right,black] {$\lambda$};
\draw[<->,gray!90] (1.15,1.85)--(1.15,-1.65)
 node[midway,left,align=center]
 {between-market\\difference};

\node[align=left,anchor=west] at (6.65,-.25) {
 \textcolor{ai}{\textbullet}\ Generic AI\\[3pt]
 \textcolor{ai}{$\circ$}\ Consumer ideal / individual AI\\[3pt]
 \textcolor{human}{\textbullet}\ Human work\\[3pt]
 \textcolor{human}{$\circ$}\ Protected region
};
\end{tikzpicture}}
\caption{Intellectual characteristics in two local markets,
precisely learned AI responses and protected regions of
radius $\lambda$.}
\label{fig:geometry}
\end{figure}

\paragraph{Consumers.}
Consumers in market $i$ have ideal characteristics $(t,\beta_i)$. They differ in their valuation $v$ of an ideal work and their sensitivity $\theta$ to deviations from its characteristics. We assume that both variables are independently exponentially distributed with unit rate. A consumer's gross valuation of a work with characteristics $(x,y)$ is
\begin{equation}
 v-\theta\frac{\|x-t\|^2+\|y-\beta_i\|^2}{d}.
 \label{eq:value}
\end{equation}
Figure~\ref{fig:geometry} illustrates the characteristics of human works and consumer ideals in two local markets. Each consumer purchases at most one work and maximizes valuation net of price, with an outside option of zero. At equal utility, human works receive priority subject to capacity. Excess human demand is rationed in decreasing order of willingness to pay relative to the best remaining offer, with gross valuation breaking ties. Unserved consumers choose their best remaining offer. Identical AI responses are treated as one product.

\paragraph{Platform and AI imitators.}
The platform learns from intellectual works. It chooses an acquisition fraction $\rho_i\in[0,1]$ for each creator $i$, subject to the applicable permission requirements. The acquisition profile is $\boldsymbol{\rho}=(\rho_1,\ldots,\rho_n)$. A catalog of size $k_i$ contributes a quantity $\rho_i k_i$ to the training corpus, providing the platform with independent Gaussian signals, for $\rho_i k_i>0$,
\begin{equation}
 \begin{aligned}
 \bar X_i\mid t,\alpha_i
 &\sim\N\left(t+\alpha_i,\frac{\nu_t^2}{\rho_i k_i}I_d\right),\\
 \bar Y_i\mid\beta_i
 &\sim\N\left(\beta_i,\frac{\nu_s^2}{\rho_i k_i}I_d\right).
 \end{aligned}
 \label{eq:signals}
\end{equation}
Here $\nu_t^2,\nu_s^2>0$ measure the noise in observations of content and style, and $I_d$ denotes the $d$-dimensional identity matrix. Signal disturbances are independent of creator characteristics and of one another. The signals correspond to normalized increments of independent Brownian motions with drifts $t+\alpha_i$ and $\beta_i$ and variance rates $\nu_t^2$ and $\nu_s^2$, respectively. This provides a continuous analogue of independent sampling, with signal precision increasing proportionally to the acquired quantity of works.

The platform offers a response rule $f_{\mathcal C}:\mathcal X\to\mathbb R^{2d}$, where $\mathcal C$ is the corpus of acquired catalog signals. An imitator submits a prompt $\xi\in\mathcal X$ to produce a work with characteristics $f_{\mathcal C}(\xi)$. The prompt space contains a generic prompt $\xi_g$ and creator-specific prompts $\xi_i$, targeting the characteristics
\begin{equation}
 z(\xi_g)=(t,0),\qquad z(\xi_i)=(t,\beta_i).
 \label{eq:targets}
\end{equation}
The prompts identify the genre or creator without revealing the numerical target. The generic response is available in all markets; the creator-specific response is available only in market $i$ and only if $\rho_i k_i>0$. No AI works are supplied when the corpus is empty.

For each available prompt, the platform learns the response that minimizes expected squared error,
\begin{equation}
 f_{\mathcal C}(\xi)\in\arg\min_{w\in\mathbb R^{2d}}
 \E_0\big[\norm{w-z(\xi)}^2\mid\mathcal C,\xi\big].
 \label{eq:trainingobjective}
\end{equation}
The expectation $\E_0$ is taken with respect to the platform's beliefs, formed using the Gaussian priors on creator characteristics and an improper diffuse prior on shared content $t$. The diffuse prior can be interpreted as the limit of a Gaussian prior with arbitrarily large variance, representing the absence of prior information about shared content. Although the prior itself is not a proper probability distribution, the posterior is proper whenever the training corpus is nonempty. Training uses the acquired signals, treating production, participation and acquisition decisions as noninformative.

AI imitators have unlimited capacity and pay the platform an exogenous access price $h$ per work sold. They incur no additional costs, so competition sets the price of AI works at $h$. We assume $0<h<c$ and zero resource costs of training. Given AI sales $s_{A,i}$ in market $i$ and license payments $F_i$, the platform maximizes expected profit,
\begin{equation}
 \Pi=h\sum_{i=1}^n s_{A,i}-\sum_{i=1}^n F_i.
\end{equation}

\paragraph{Regulator and intellectual property.}
The regulator maximizes total surplus per market, given by the sum of consumer utilities, creator profits and platform profits divided by $n$. It chooses one of three intellectual property instruments before production. We also consider unrestricted imitation as the benchmark in which all works are available without compensation and all AI responses are permissible.

\begin{enumerate}[(i)]

\item \emph{Individual input rights $(I)$.}
Each creator controls access to its catalog. The platform chooses acquisition fractions $\boldsymbol{\rho}$, subject to permission from every creator whose works it requests, or abstains. Each participating creator receives a nonnegative license payment equal to its expected loss of sales revenue from granting permission, holding acquisitions from other creators fixed.

\item \emph{Collective input rights $(C)$.}
An association of active creators authorizes the proposed acquisition profile $\boldsymbol{\rho}$ or withholds the entire corpus. Each active creator receives a license payment equal to its expected loss of sales revenue relative to collective refusal. Under both input-rights regimes, permission is granted at indifference and the platform retains the residual commercial surplus.

\item \emph{Output rights $(O)$.}
Output rights protect creators by restricting the intellectual characteristics of AI-generated works. All catalogs are available for training without compensation ($\rho_i=1$ for all $i$), and the regulator requires AI responses to maintain a minimum intellectual distance $\lambda\geq0$ from protected human works. An AI response $(x,y)$ is permissible if
\begin{equation}
 \frac{\|x-t-\alpha_i\|^2+\|y-\beta_i\|^2}{d}
 \geq\lambda^2
 \label{eq:output}
\end{equation}
for every creator $i$ with positive production. The protection radius determines the breadth of protection, as illustrated in Figure~\ref{fig:geometry}. Protection applies across markets and to all AI responses, irrespective of their training inputs. Creators with zero production have no protected works. Protection is nonlicensable, and enforcement is perfect and costless. The platform learns from the entire corpus and minimizes expected intellectual error subject to the protection constraints in the high-dimensional limit. The information acquired during training thus enables the platform both to approximate the characteristics desired by consumers and to differentiate its responses from protected works. The regulator observes protected characteristics, and enforcement provides no additional information to the platform. Given the diffuse prior on shared content, response design is translation equivariant in content: a common translation of the content signals induces an identical translation of the response. Under input rights and unrestricted imitation, the response-design problem is unconstrained.
\end{enumerate}

\paragraph{Timing.}
First, the regulator chooses the intellectual property instrument
and, under output rights, the protection radius. Second, creators
simultaneously choose their catalog sizes. Third, under input
rights, the platform chooses the acquisition profile and offers
license payments, which rights holders accept or reject.
Fourth, training signals are realized and the platform determines
its response rule. Fifth, AI imitators offer permissible works
and creators set prices. Finally, consumers observe the available
works and their prices and make their purchase decisions.

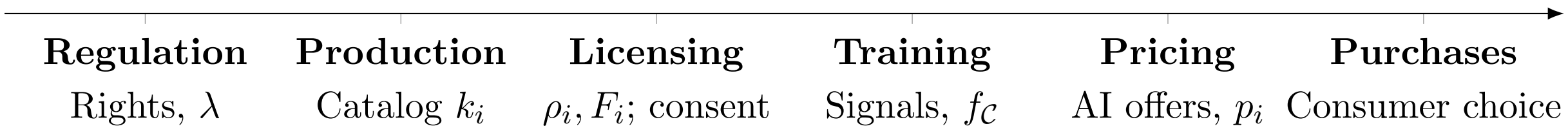
\begin{tikzpicture}
\begin{axis}[
    width=0.97\linewidth,
    height=0.45cm,
    scale only axis,
    xmin=0.45, xmax=6.55,
    ymin=0, ymax=1,
    axis x line=bottom,
    axis y line=none,
    axis line style={-Latex},
    ytick=\empty,
    xtick={1,2,3,4,5,6},
    xticklabels={
        {\textbf{Regulation}\\Rights, $\lambda$},
        {\textbf{Production}\\Catalog $k_i$},
        {\textbf{Licensing}\\$\rho_i,F_i$; consent},
        {\textbf{Training}\\Signals, $f_{\mathcal C}$},
        {\textbf{Pricing}\\AI offers, $p_i$},
        {\textbf{Purchases}\\Consumer choice}
    },
    xticklabel style={font=\small,align=center},
    tick align=outside,
    major tick length=3pt,
    enlargelimits=false,
]
\end{axis}
\end{tikzpicture}

\paragraph{Equilibrium.}
We first take $d\to\infty$ for fixed $t$ and fixed production and acquisition profiles, so that the intellectual errors and protection distances associated with each profile converge to deterministic values. We study perfect Bayesian equilibrium (PBE) of the resulting game. The primitives and past public decisions are common knowledge.

A creator's strategy specifies its production quantity given the regulatory regime, its licensing decision under individual input rights given the platform's offer and the acquisitions from other creators, and its price given its capacity and the available AI products. Under collective input rights, the association's strategy specifies acceptance or refusal of the platform's offer given the production profile. Licensing decisions follow the compensation requirements specified above.

The platform's strategy specifies its acquisition profile and license offers given the regulatory regime and production profile. Its response rule is determined by the training objective given the acquired corpus. AI imitators supply permissible responses at the competitive price $h$. A consumer's strategy specifies which work, if any, to purchase given its preferences and the available offers. The regulator chooses the intellectual property instrument and, under output rights, the protection radius, anticipating equilibrium welfare.

We solve by backward induction, focusing on symmetric production. We also analyze the common-fraction contracting benchmark, in which $\rho_i=\rho$ for every creator, including following unilateral production deviations. Away from acquisition indifference, exact finite-population symmetric equilibria under individual input rights are established for unrestricted acquisition in the full-learning and sparse-corpus regimes, and for the common-fraction benchmark in the generic-learning regime. The unrestricted generic-learning analysis establishes limiting best responses and approximate symmetric equilibria. Under output rights we establish approximate symmetric equilibria at positive limiting optimal production quantities. In an approximate equilibrium the maximal gain from a unilateral deviation tends to zero as the population grows. At acquisition indifference we characterize limiting best responses and approximate equilibria. The welfare comparison concerns the established equilibrium and approximate-equilibrium branches.

\section{Learning and Training Response Rules}\label{sec:learning}

The platform uses Bayes' rule to form posterior beliefs about shared content $t$ and individual styles $\beta_i$ conditional on the training corpus. The informational content of the acquired works is summarized by the catalog signals $\bar X_i$ and $\bar Y_i$. The platform observes these signals, knows the quantity of works acquired from each creator, and knows the statistical structure of the signals. Its training corpus is therefore represented by
\[
 \mathcal C=\{(\rho_i k_i,\bar X_i,\bar Y_i):i=1,\ldots,n,\ \rho_i k_i>0\}.
\]
The acquired quantity $\rho_i k_i$ determines the precision of the signals, while their realized values provide information about the underlying intellectual characteristics. Its training objective \eqref{eq:trainingobjective} is to minimize the expected squared distance between its response and the requested characteristics. Under squared-error loss, the optimal prediction is the posterior mean. To see this, consider the prediction of shared content $t$. For any prediction $x\in\mathbb R^d$, expected squared error can be decomposed as
\[
 \E_0[\|x-t\|^2\mid\mathcal C]
 =
 \|x-\E_0[t\mid\mathcal C]\|^2
 +
 \E_0[\|t-\E_0[t\mid\mathcal C]\|^2\mid\mathcal C].
\]
The first term on the right hand side measures the squared distance of the platform's prediction from its posterior mean. The second measures the uncertainty about $t$ that remains after observing the corpus and is independent of the prediction $x$. The platform minimizes expected squared error by setting the first term to zero, i.e., by choosing the posterior mean. The same argument applies to the prediction of individual style.

\paragraph{Learning shared content.}
The estimation of shared content is a hierarchical Gaussian inference problem \citep[Section 5.4]{Gelmanetal2013}. Each creator's content characteristic $t+\alpha_i$ is drawn from a distribution centered on the shared characteristic $t$, and the catalog signal $\bar X_i$ is in turn a noisy observation of the creator's characteristic. Since the sum of independent Gaussian random variables is itself Gaussian, with additive variances, integrating out the creator-specific characteristic $\alpha_i$ gives
\begin{equation}
 \bar X_i\mid t\sim\N\left(t,\left(\sigma^2+\frac{\nu_t^2}{\rho_i k_i}\right)I_d\right).
 \label{eq:contentsignal}
\end{equation}
Each catalog thus provides a signal of shared content whose variance comprises two sources of uncertainty: the heterogeneity of content across creators, measured by $\sigma^2$, and the noise in observing the characteristics of a particular creator, measured by $\nu_t^2/(\rho_i k_i)$. Increasing the acquired quantity reduces the latter source of uncertainty. Learning shared content accurately therefore also requires observations from independent creators.

Under Gaussian Bayesian updating, posterior precision equals prior precision plus the sum of the precisions of conditionally independent observations. The diffuse prior on $t$ contributes zero precision, so the posterior precision per coordinate is simply the sum over inverse variances:
\begin{equation}
 P=\sum_{i=1}^n\frac{\rho_i k_i}{\nu_t^2+\sigma^2\rho_i k_i}.
 \label{eq:precision}
\end{equation}
Shared precision is consequently additive across catalogs, with each catalog contributing the inverse of its observation variance. Its reciprocal, $1/P$, measures the uncertainty about shared content that remains after training.

\paragraph{Learning individual style.}
The platform must also estimate the style characteristic $\beta_i$ of each represented creator. Since individual styles are independently distributed across creators, only the works of creator $i$ provide information about $\beta_i$. Before observing the catalog, the platform's belief about $\beta_i$ is given by the prior distribution $\N(0,\delta^2 I_d)$. The prior mean is the common style, normalized to zero, and the prior variance per coordinate $\delta^2$ measures the extent of stylistic differentiation across creators. For $\delta^2>0$ and $\rho_i k_i>0$, the platform combines this prior, with precision $1/\delta^2$, with the catalog observation $\bar Y_i$, whose precision by \eqref{eq:signals} is $\rho_i k_i/\nu_s^2$. By Gaussian conjugacy, the posterior precision per coordinate is the sum of the prior and observation precisions,
\[
 \frac{1}{\delta^2}+\frac{\rho_i k_i}{\nu_s^2}.
\]
The first term measures how much the platform knows about the creator's style from its knowledge of the distribution of styles across the population. The second measures the information acquired from the creator's own works. Greater stylistic differentiation reduces the precision of the prior, while acquiring more works increases the precision of the observation.

Under Gaussian Bayesian updating, the posterior mean is a weighted average of the prior mean and the observed signal, with weights given by their respective shares of total precision. Since the prior mean is zero, the posterior mean is
\[
 \hat\beta_i
 =\frac{\rho_i k_i/\nu_s^2}{1/\delta^2+\rho_i k_i/\nu_s^2}\bar Y_i
 =\frac{\delta^2\rho_i k_i}{\nu_s^2+\delta^2\rho_i k_i}\bar Y_i.
\]
The weight attached to the observed style increases with both the quantity of acquired works and stylistic differentiation. When styles differ little across creators, the common style provides an accurate prediction of individual style. As differentiation increases, the platform relies more heavily on the information supplied by the individual catalog.

Taking the reciprocal of the posterior precision gives the posterior variance per coordinate. Together with the posterior mean derived above, this characterizes the posterior distribution of individual style,
\[
 \beta_i\mid\mathcal C
 \sim\N\left(
 \hat\beta_i,
 \frac{\delta^2\nu_s^2}{\nu_s^2+\delta^2\rho_i k_i}I_d
 \right).
\]
The posterior variance measures the uncertainty about creator $i$'s style that remains after training. It decreases with the quantity of works acquired from that creator and is independent of acquisition from other creators. If the creator is not represented in the corpus, the platform retains its prior belief and its posterior mean is the common style. If $\delta^2=0$, individual styles coincide with the common style and the platform knows them without acquiring any works.

\begin{proposition}[Learning]\label{prop:learning}
Given a nonempty training corpus $\mathcal C$, the platform's optimal response rule for the generic prompt $\xi_g$ and an available creator-specific prompt $\xi_i$ is
\[
 f_{\mathcal C}(\xi_g)=(\hat t,0),
 \qquad
 f_{\mathcal C}(\xi_i)=(\hat t,\hat\beta_i),
\]
where the shared content estimate $\hat t$ and, for a represented creator, the individual style estimate $\hat\beta_i$ are given by
\[
 \hat t=\frac{1}{P}
 \sum_{j:\rho_j k_j>0}
 \frac{\rho_j k_j\bar X_j}{\nu_t^2+\sigma^2\rho_j k_j},
 \qquad
 \hat\beta_i=
 \frac{\delta^2\rho_i k_i}
 {\nu_s^2+\delta^2\rho_i k_i}\bar Y_i,
\]
with shared precision $P$ defined in \eqref{eq:precision}. The corresponding posterior distributions are
\begin{align}
 t\mid\mathcal C
 &\sim\N(\hat t,I_d/P),\notag\\
 \beta_i\mid\mathcal C
 &\sim\N\left(
 \hat\beta_i,
 \frac{\delta^2\nu_s^2}{\nu_s^2+\delta^2\rho_i k_i}I_d
 \right).
 \label{eq:posterior}
\end{align}
\end{proposition}

\hyperref[proof_prop:learning]{The proof is in Appendix~\ref*{sec:proofs} on page~\pageref*{proof_prop:learning}}.

\paragraph{The scale and composition of intellectual production.}
From \eqref{eq:precision}, the contribution of catalog $i$ to shared precision is $\rho_i k_i/(\nu_t^2+\sigma^2\rho_i k_i)$. This contribution is increasing and strictly concave in the acquired quantity and bounded above by $1/\sigma^2$. Acquiring additional works from a creator reduces uncertainty about that creator's content characteristics. The informational return to doing so diminishes as those characteristics become more accurately known. Even exact observation of a creator's characteristics leaves uncertainty about shared content because of the creator-specific deviation $\alpha_i$.

For a given number of creators and a given total quantity of acquired works, the concavity of individual precision contributions implies that shared precision is maximized by distributing acquisition equally across creators, whenever such an allocation is feasible. Concentrating acquisition on a small number of creators leaves the platform with considerable uncertainty about the shared content characteristic, even if it learns the characteristics of those creators very accurately.

To distinguish the informational contribution of the number of independent sources from that of the total quantity of works, consider a symmetric corpus in which every creator produces $k$ works and the platform acquires a common fraction $\rho$. Substituting $k_i=k$ and $\rho_i=\rho$ into \eqref{eq:precision} and taking the reciprocal gives the posterior variance of shared content,
\begin{equation}
 \frac1P=\frac{\sigma^2}{n}+\frac{\nu_t^2}{n\rho k}.
 \label{eq:symmetricP}
\end{equation}
The first term measures the uncertainty arising from sampling a finite number of independent creators. It decreases with the number of creators represented in the corpus. The second term measures the uncertainty arising from imperfect observation of their characteristics. It decreases with the total quantity of acquired works $n\rho k$. Increasing the number of sources at a fixed total acquired quantity therefore improves shared learning, although the second source of uncertainty remains. Perfect shared learning in the population limit $n\to\infty$ requires the aggregate acquired quantity to diverge as well.

\paragraph{Substitutability of informational inputs.}
The precision of shared learning depends on the entire corpus. We therefore ask how the information available from other creators affects the informational contribution of a particular catalog. Holding the acquisition profile $\boldsymbol{\rho}$ and the production of all other creators fixed, we differentiate the posterior variance $1/P$ with respect to creator $i$'s production quantity. Using \eqref{eq:precision}, the reduction in shared error per additional work is
\[
 -\frac{\partial (1/P)}{\partial k_i}
 =\frac{\rho_i\nu_t^2}
 {P^2(\nu_t^2+\sigma^2\rho_i k_i)^2}.
\]
This expression measures the marginal informational contribution of creator $i$'s production to shared learning. Additional information from other creators increases total precision $P$ and thereby reduces this marginal contribution. When the remaining corpus is sufficiently informative, the contribution of any individual catalog to shared learning can become arbitrarily small. Information about shared content is therefore substitutable across creators.

The corresponding calculation for individual style gives a different relationship. Differentiating the posterior style variance in \eqref{eq:posterior} with respect to creator $i$'s production yields
\[
 -\frac{\partial}{\partial k_i}
 \left(
 \frac{\delta^2\nu_s^2}
 {\nu_s^2+\delta^2\rho_i k_i}
 \right)
 =
 \frac{\rho_i\delta^4\nu_s^2}
 {(\nu_s^2+\delta^2\rho_i k_i)^2}.
\]
This expression measures the improvement in the platform's prediction of creator $i$'s style attributable to an additional work by that creator. It depends exclusively on the acquired quantity from creator $i$, the extent of stylistic differentiation, and the precision of style observations. Information supplied by other creators does not reduce this contribution.

The distinction between these two forms of learning is central to the economics of intellectual property rights. An image generator seeking to reproduce the shared characteristics of a genre of illustration can learn from the works of thousands of illustrators, acquiring only a small portion of each catalog. The exclusion of any one illustrator's catalog may have little effect on its capabilities. A platform such as Tess, whose customers wished to generate illustrations in the style of a particular artist, required information about that artist \citep{TessHowItWorks2024}. Individual creators may therefore retain considerable control over the reproduction of their distinctive characteristics, even when they have little control over the reproduction of the characteristics shared across their profession.
\section{Product-Market Competition}\label{sec:competition}
The commercial consequences of learning depend on the intellectual advantage that human creators retain over AI imitators.

\subsection{Consumer choice}\label{sec:consumers}

Recall that consumers in market $i$ have ideal intellectual characteristics $(t,\beta_i)$ and evaluate works according to their normalized squared distance from these characteristics. A useful implication of the high-dimensional structure of the model is that these distances can be expressed directly in terms of the variances of the underlying intellectual characteristics and prediction errors. By the law of large numbers, for a centered random vector $Z\in\mathbb R^d$ with independent and identically distributed coordinates of variance $V$,
\[
 \frac{\|Z\|^2}{d}=\frac{1}{d}\sum_{j=1}^d Z_j^2
 \xrightarrow[d\to\infty]{\mathrm{a.s.}} V.
\]
As the dimensionality of intellectual space increases, the variation in normalized squared distances across realizations of the underlying characteristics vanishes. Intellectual characteristics remain uncertain, but the magnitude of the resulting intellectual error becomes deterministic.

Consider first the geometry of individual style. Since the style characteristics $\beta_i$ are independently drawn from $\N(0,\delta^2 I_d)$, the law of large numbers implies that, for any two distinct creators $i$ and $l$,
\[
 \frac{\|\beta_i\|^2}{d}\longrightarrow\delta^2,
 \qquad
 \frac{\beta_i^\top\beta_l}{d}\longrightarrow 0,
 \qquad
 \frac{\|\beta_i-\beta_l\|^2}{d}\longrightarrow 2\delta^2.
\]
As $d\to\infty$, the normalized style vectors $\beta_i/\sqrt{d}$ concentrate on a sphere of radius $\delta$ centered at the common style and become asymptotically orthogonal. For $\delta>0$, every creator occupies a distinct direction in style space, while being equally differentiated from the common style and from every other creator. This geometry captures our economic notion of individual style as the collection of intellectual characteristics distinctive to a particular creator. The parameter $\delta^2$ measures the extent of this differentiation. An important implication is that, although creators know their own style characteristics, the magnitude of their stylistic differentiation becomes deterministic in the limit.

Recall that consumers in market $i$ evaluate intellectual works according to their normalized squared distance from their ideal characteristics $(t,\beta_i)$. A human work $(t+\alpha_i,\beta_i)$ reproduces the consumer's desired style exactly, and its intellectual error arises entirely from the creator's individual interpretation of shared content. A generic AI work $(\hat t,0)$ exhibits both an error in the prediction of shared content and a deviation from the consumer's desired style. An individual AI work $(\hat t,\hat\beta_i)$ replaces the latter deviation with an error in the prediction of individual style. The intellectual errors of these three products are therefore, respectively,
\[
 \frac{\|\alpha_i\|^2}{d},\qquad
 \frac{\|\hat t-t\|^2+\|\beta_i\|^2}{d},\qquad
 \frac{\|\hat t-t\|^2+\|\hat\beta_i-\beta_i\|^2}{d}.
\]
Each component is a normalized squared norm of a centered random vector with independently and identically distributed coordinates. The coordinate variances of $\alpha_i$ and $\beta_i$ are $\sigma^2$ and $\delta^2$, respectively, while the prediction-error variances of $\hat t-t$ and $\hat\beta_i-\beta_i$ correspond to the posterior variances established in Section~\ref{sec:learning}. Applying the law of large numbers to each component as $d\to\infty$ gives the limiting intellectual errors of human, generic AI and individual AI works,
\begin{equation}
 D_H=\sigma^2,\qquad
 D_G=\delta^2+\frac1P,\qquad
 D_{L,i}=\frac1P+\frac{\delta^2\nu_s^2}{\nu_s^2+\delta^2\rho_i k_i}.
 \label{eq:errors}
\end{equation}
The accuracy of each product in the limiting economy is thus independent of the realized locations of creators in intellectual space and the realized training signals, conditional on production and acquisition quantities.

The expressions in \eqref{eq:errors} reveal how stylistic differentiation affects the competitive consequences of learning. As the platform acquires information about shared content, both AI products become more accurate in every market. With perfect shared learning, the intellectual error of generic AI converges to $\delta^2$. If stylistic differentiation exceeds content heterogeneity, $\delta^2>\sigma^2$, human creators retain an intellectual advantage regardless of how accurately the platform learns shared content. To overcome this advantage, the platform must acquire information about individual styles. The extent to which it can do so depends on the quantity of works acquired from the corresponding creator and the precision with which these works reveal its style. With sufficiently accurate learning of both characteristics, AI can produce works closer to the consumer's ideal than those produced by the human creator.

Throughout the remainder of the analysis, we consider the limiting economy as $d\to\infty$. The AI products available to consumers in market $i$ depend on the information acquired by the platform and the intellectual property restrictions governing its use. Whenever both AI responses are available, consumers weakly prefer the individual response, since both are offered at price $h$ and $D_{L,i}\leq D_G$. We can therefore restrict attention to the available AI product with the smallest intellectual error, denoting this error by $D$ and suppressing the market index. Conditional on the availability of AI, competition in a market can thus be characterized in terms of the intellectual errors $D_H=\sigma^2$ and $D$. Under output protection, $D$ also incorporates the error required for compliance.

\paragraph{Consumer demand.}
Since either product may be intellectually more accurate, we index the two products in order of increasing intellectual error, $D_1<D_2$, and denote their respective prices by $p_1$ and $p_2$. This allows us to derive a demand system that accommodates both a human and an AI quality advantage. Abstracting initially from capacity constraints, a consumer with valuation $v$ and sensitivity to intellectual error $\theta$ chooses the offer that maximizes net utility,
\[
 \max\{0,v-p_1-\theta D_1,v-p_2-\theta D_2\}.
\]
The consumer's choice between the two products depends on whether the reduction in intellectual loss from purchasing the more accurate product justifies its price premium. Comparing the net utilities of the two products, the consumer weakly prefers product 1 whenever
\[
 p_1-p_2\leq\theta(D_2-D_1).
\]
If the more accurate product is also cheaper, all consumers prefer it. If it carries a price premium, consumers sort between the two products according to the importance they attach to intellectual accuracy. Writing $(z)_+=\max\{z,0\}$, we define the sorting cutoff as
\begin{align}\label{eq:theta_star}
 \theta^*=\frac{(p_1-p_2)_+}{D_2-D_1}.
\end{align}
Consumers with $\theta>\theta^*$ prefer the more accurate product, while those with $\theta<\theta^*$ prefer the cheaper, less accurate product. Whether a consumer purchases its preferred product also depends on whether its valuation is sufficiently high to cover both the price and the intellectual loss associated with that product.

Since $v$ is exponentially distributed with unit rate and independently of $\theta$, the probability that a consumer with sensitivity $\theta$ purchases its preferred product $j$ is $\Prb(v\geq p_j+\theta D_j)=e^{-p_j-\theta D_j}$. Denote the unconstrained demands for the two products by $q_1$ and $q_2$. Integrating the respective purchase probabilities over the groups of consumers who prefer each product, using the density $e^{-\theta}$, gives
\begin{align}\label{eq:q1&q2}
 q_1&=\int_{\theta^*}^{\infty} e^{-p_1-(1+D_1)\theta}\,d\theta
 =\frac{e^{-p_1}}{1+D_1}e^{-(1+D_1)\theta^*},\\
 q_2&=\int_0^{\theta^*} e^{-p_2-(1+D_2)\theta}\,d\theta
 =\frac{e^{-p_2}}{1+D_2}\left(1-e^{-(1+D_2)\theta^*}\right).
\end{align}
The integration bounds reflect the sorting of consumers between the products, while the integrands account for their participation decisions. Changes in intellectual accuracy therefore affect demand both by changing which consumers prefer a product and by changing the probability that those consumers find it worthwhile to purchase it. Evaluating the integrals gives the following demand system.

\begin{proposition}[Consumer demand]\label{prop:consumer}
For two available products with prices $p_1,p_2$ and intellectual errors $D_1<D_2$, unconstrained demands are
\begin{align*}
 q_1&=\frac{e^{-p_1}}{1+D_1}
 \exp\left[-\frac{(1+D_1)(p_1-p_2)_+}{D_2-D_1}\right],\\
 q_2&=\frac{e^{-p_2}}{1+D_2}
 \left(1-\exp\left[-\frac{(1+D_2)(p_1-p_2)_+}{D_2-D_1}\right]\right).
\end{align*}
At equal intellectual errors, the cheaper product receives all unconstrained demand, with human priority at equal prices.
\end{proposition}

\hyperref[proof_prop:consumer]{The proof is in Appendix~\ref*{sec:proofs} on page~\pageref*{proof_prop:consumer}}. The sorting cutoff identifies the commercial value of an intellectual advantage. For a given positive price premium, a larger difference in intellectual errors lowers the cutoff, expanding the population of consumers who prefer the more accurate product. A small intellectual advantage can sustain a substantial price premium only among consumers with particularly high sensitivity to intellectual error. Under the exponential distribution of $\theta$, the mass of consumers who prefer the more accurate product when $p_1>p_2$ is $e^{-\theta^*}$. The commercial opportunities associated with a quality advantage consequently depend strongly on the price premium relative to that advantage. The creator's available capacity will determine how far it can exploit these opportunities through its pricing decision.

The exponential distribution of consumer valuations also gives a useful characterization of consumer surplus. Conditional on $\theta$, the expected positive surplus generated by the preferred product $j$ is
\[
 \int_{p_j+\theta D_j}^{\infty}
 (v-p_j-\theta D_j)e^{-v}\,dv
 =e^{-p_j-\theta D_j}.
\]
This expression equals the probability of purchasing the product. By the memoryless property of the exponential distribution, purchasing consumers obtain an expected surplus of one, independently of the price and intellectual accuracy of the product they purchase. Aggregate unconstrained consumer surplus is consequently equal to aggregate demand, $q_1+q_2$. This identity and the closed-form demand expressions rely on the exponential specification. The sorting of consumers according to their sensitivity to intellectual error follows directly from their utility functions.

For the subsequent pricing analysis, we denote by $q_H(p,D)$ and $q_A(p,D)$ the unconstrained demands for human and AI works, respectively, when the human price is $p$ and the AI access price is $h$. These demand functions are obtained from Proposition~\ref{prop:consumer} by assigning the human and AI products their respective intellectual errors $\sigma^2$ and $D$. When product $j$ is offered alone, its demand is $e^{-p_j}/(1+D_j)$.

\subsection{Monopoly}\label{sec:monopoly}

\paragraph{Optimal pricing.} Taking its catalog size $k>0$ as given, the creator chooses the price $p$ of its works. In the absence of AI competition, consumers purchase a work if $v\geq p+\theta\sigma^2$. Since $v$ and $\theta$ are independently exponentially distributed with unit rate, aggregate demand at price $p$ is given by
\begin{equation}\label{eq:monodemand}
 \int_0^\infty e^{-(p+\theta\sigma^2)}e^{-\theta}\,d\theta
 =\frac{e^{-p}}{1+\sigma^2},
\end{equation}
where the first exponential is the probability of purchase conditional on $\theta$ and the second is the density of $\theta$. Sales cannot exceed the available quantity $k$. Since production costs are sunk at the pricing stage, the creator maximizes sales revenue,
\begin{equation}\label{eq:monopricing}
 \max_{p\geq0}\ p\min\left\{k,\frac{e^{-p}}{1+\sigma^2}\right\}.
\end{equation}
When the capacity constraint does not bind, sales revenue is $pe^{-p}/(1+\sigma^2)$. Differentiating with respect to price gives the first-order condition
\begin{equation}\label{eq:monopriceFOC}
 \frac{e^{-p}(1-p)}{1+\sigma^2}=0,
\end{equation}
which yields the unconstrained monopoly price $p=1$. This price is optimal whenever available capacity is sufficient to meet the corresponding demand, i.e., $k\geq e^{-1}/(1+\sigma^2)$. For smaller production quantities, the creator can raise its price without losing sales until demand equals capacity. Equating demand to available production gives the capacity-clearing price
\begin{equation}\label{eq:m}
 m(k)=-\log((1+\sigma^2)k).
\end{equation}
At this price the creator sells its entire catalog. Any further price increase reduces revenue, since $m(k)>1$ and unconstrained sales revenue is decreasing for prices above one.

\paragraph{Optimal catalog size.} From the preceding pricing analysis, the monopoly revenue associated with capacity $k$ is
\begin{equation}\label{eq:monorev_piecewise}
 R^H(k)=
 \begin{cases}
 0, & k=0,\\[3pt]
 km(k), & 0<k\leq \dfrac{e^{-1}}{1+\sigma^2},\\[6pt]
 \dfrac{e^{-1}}{1+\sigma^2}, & k>\dfrac{e^{-1}}{1+\sigma^2}.
 \end{cases}
\end{equation}
Revenue increases with capacity up to the quantity demanded at the unconstrained monopoly price and remains constant thereafter. Anticipating this revenue and incurring a production cost of $ck$, the creator solves
\begin{equation}\label{eq:monoproduction}
 \max_{k\in[0,1]}\ R^H(k)-ck.
\end{equation}
Since production is costly, the creator has no incentive to expand capacity beyond $e^{-1}/(1+\sigma^2)$. Within this bound, the creator sells its entire catalog at the capacity-clearing price $m(k)$. Substituting $R^H(k)=km(k)$ and using $m'(k)=-1/k$, we obtain the first-order condition
\begin{equation}\label{eq:monoproductionFOC}
 \frac{d}{dk}[km(k)-ck]=m(k)-1-c=0.
\end{equation}
An additional work generates revenue $m(k)$ but requires a reduction in the price charged on all existing works, resulting in a revenue loss of $-km'(k)=1$. The creator expands capacity until the net marginal revenue equals the marginal cost of production $c$. Substituting the expression for $m(k)$ into the first-order condition and solving for $k$ gives the optimal monopoly capacity
\begin{equation}\label{eq:monocapacity}
 k_H=\frac{e^{-(1+c)}}{1+\sigma^2}.
\end{equation}
Since marginal revenue is strictly decreasing in $k$ and $c>0$, this solution is unique and lies strictly within the capacity-constrained region. Substituting $k_H$ into the optimal pricing and revenue functions yields the following equilibrium characterization.

\begin{proposition}[Monopoly equilibrium]\label{prop:monopoly}
In the absence of AI competition, a creator with positive capacity $k$ sets the monopoly price 
\[
p_H(k)=\max\{1,m(k)\},
\]
where $m(k)$ is the capacity-clearing price in \eqref{eq:m}. With production cost $c$ and human intellectual error $\sigma^2$, its unique optimal production quantity $k_H$ and corresponding equilibrium price $p_H$ are
\[
k_H=\frac{e^{-(1+c)}}{1+\sigma^2},\qquad p_H=1+c.
\]
\end{proposition}

\hyperref[proof_prop:monopoly]{The proof is in Appendix~\ref*{sec:proofs} on page~\pageref*{proof_prop:monopoly}}. Greater content error reduces demand and thus the profitable catalog size. Higher production cost requires a higher price and a smaller catalog. At the equilibrium quantity all works are sold at a markup of one over production cost. The monopoly revenue opportunity at arbitrary capacity is what collective compensation will protect.

For later use, monopoly sales revenue at arbitrary capacity is
\begin{equation}
R^H(k)=p_H(k)\min\{k,e^{-p_H(k)}/(1+\sigma^2)\},\label{eq:monorev}
\end{equation}
with $R^H(0)=0$. Monopoly production generates revenue $(1+c)k_H$, creator profit $k_H$, and consumer surplus $k_H$. Welfare in the absence of AI is consequently $W_H=2k_H$. The no-AI outcome serves as the disagreement allocation under collective input rights.
\subsection{Competition with AI Imitators}\label{sec:AIimitators}

\paragraph{Pricing with a human quality advantage.}
Suppose human works are intellectually more accurate than AI works, i.e., $D>\sigma^2$. The creator's ability to charge a premium over the AI access price $h$ depends on the importance consumers attach to this quality advantage. If the creator charges a price $p\leq h$, every consumer who purchases a work prefers the human product, and the creator faces the same demand as under monopoly. If the creator charges $p>h$, consumers prefer human works whenever $\theta(D-\sigma^2)\geq p-h$. The creator thus loses those consumers whose valuation of the human quality advantage is insufficient to justify the price premium. From Proposition~\ref{prop:consumer}, human demand is
\begin{equation}\label{eq:premiumdemand}
 q_H(p,D)=
 \begin{cases}
 \dfrac{e^{-p}}{1+\sigma^2}, & p\leq h,\\[8pt]
 \dfrac{e^{-p}}{1+\sigma^2}
 \exp\left[-\dfrac{(1+\sigma^2)(p-h)}{D-\sigma^2}\right], & p>h.
 \end{cases}
\end{equation}
Demand decreases more rapidly with price once the creator charges a premium over AI. Below $h$, a price increase induces some consumers to leave the market. Above $h$, a price increase additionally induces consumers to substitute toward AI. The strength of this substitution effect depends on the quality advantage $D-\sigma^2$: the smaller the advantage, the more sensitive human demand becomes to the price premium.

Taking its production capacity $k>0$, AI intellectual error $D$ and access price $h$ as given, the creator chooses its price to maximize sales revenue,
\begin{equation}\label{eq:pricingproblem}
 \max_{p\geq0}\ p\min\{k,q_H(p,D)\}.
\end{equation}

When the capacity constraint does not bind, the creator's revenue is $pq_H(p,D)$. Differentiating with respect to price in the two pricing regions gives
\begin{equation}\label{eq:premiumprice_derivative}
 \frac{\partial}{\partial p}[pq_H(p,D)]
 =
 \begin{cases}
 q_H(p,D)(1-p), & p<h,\\[6pt]
 q_H(p,D)\left(1-p\dfrac{1+D}{D-\sigma^2}\right), & p>h.
 \end{cases}
\end{equation}
Within the first region, the unconstrained monopoly price remains optimal whenever $1\leq h$. Within the second region, the increased sensitivity of demand to price reduces the unconstrained optimal price to $(D-\sigma^2)/(1+D)$. If this price exceeds $h$, the creator finds it profitable to charge a premium even when capacity is abundant. Otherwise, when $h<1$, the optimal price is $h$: increasing the price up to $h$ raises revenue, while charging a premium reduces it. Combining these cases, the optimal price in the absence of a binding capacity constraint is
\begin{equation}\label{eq:premium_p0}
 p_0=\max\left\{\min\{1,h\},\frac{D-\sigma^2}{1+D}\right\}.
\end{equation}
The unconstrained optimal price therefore depends on both the access price and the quality of AI works. As AI becomes more accurate, the creator's ability to charge a premium diminishes.

If demand at $p_0$ exceeds available capacity, the creator can increase its price without losing sales until demand equals capacity. When the capacity-clearing price is below $h$, the creator faces monopoly demand, so the clearing price is again $m(k)$ as defined in \eqref{eq:m}. When capacity is sufficiently scarce that $m(k)>h$, the creator can charge a premium. Substituting the demand function for $p>h$ into the market-clearing condition $q_H(p,D)=k$ and taking logarithms gives
\begin{equation}\label{eq:premiumclearing}
 -\log((1+\sigma^2)k)
 =p+\frac{(1+\sigma^2)(p-h)}{D-\sigma^2}.
\end{equation}
The left-hand side is the monopoly capacity-clearing price $m(k)$. Solving for the price gives
\begin{equation}\label{eq:premiumclearingprice}
 p=h+\frac{D-\sigma^2}{1+D}(m(k)-h)=m(k)-\frac{1+\sigma^2}{1+D}(m(k)-h).
\end{equation}
The creator can thus retain a fraction $(D-\sigma^2)/(1+D)$ of the premium it could charge over the AI access price under monopoly. This fraction increases with the creator's quality advantage and approaches one as AI becomes arbitrarily inaccurate. As the quality advantage disappears, the capacity-clearing price approaches the AI access price $h$.

\paragraph{Pricing with an AI quality advantage.}
Suppose instead that AI works are intellectually more accurate than human works, i.e., $D<\sigma^2$. The creator must now compensate consumers for the lower quality of its works by offering a price below $h$. Consumers prefer human works whenever the price discount $h-p$ exceeds the additional intellectual loss $\theta(\sigma^2-D)$ associated with purchasing a human work. The creator therefore attracts consumers with relatively low sensitivity to intellectual error. From Proposition~\ref{prop:consumer}, human and AI demand for $0\leq p<h$ are
\begin{align}
 q_H(p,D)
 &=\frac{e^{-p}}{1+\sigma^2}
 \left(1-\exp\left[-\frac{(1+\sigma^2)(h-p)}{\sigma^2-D}\right]\right),
 \label{eq:discountdemandH}\\
 q_A(p,D)
 &=\frac{e^{-h}}{1+D}
 \exp\left[-\frac{(1+D)(h-p)}{\sigma^2-D}\right].
 \label{eq:discountdemandA}
\end{align}
The expression for human demand captures the two conditions that must be satisfied for a consumer to purchase a human work. The consumer must have a sufficiently high valuation to purchase a work and a sufficiently low sensitivity to intellectual error to prefer the cheaper human product. Raising the human price reduces demand through both channels. In particular, as the human price approaches $h$, human demand vanishes.

The creator again solves the revenue maximization problem \eqref{eq:pricingproblem}, with the relevant price range now restricted to $0\leq p<h$. To characterize optimal pricing when capacity is abundant, differentiate human demand with respect to price. Using the expressions for human and AI demand above, we obtain
\begin{equation}\label{eq:discountdemand_derivative}
 \frac{\partial q_H(p,D)}{\partial p}
 =-q_H(p,D)-\frac{1+D}{\sigma^2-D}q_A(p,D).
\end{equation}
The first term captures the loss of consumers who cease purchasing works following a price increase. The second captures the loss of consumers who substitute toward AI. This second source of demand sensitivity becomes particularly important when the price discount offered by the creator is small relative to its intellectual disadvantage.

The creator's unconstrained optimal price equates the additional revenue obtained from existing customers to the revenue lost from the consumers who no longer purchase human works. Differentiating sales revenue $pq_H(p,D)$ and substituting the demand derivative gives the first-order condition
\begin{equation}\label{eq:discountpriceFOC}
 (1-p)q_H(p,D)
 =p\frac{1+D}{\sigma^2-D}q_A(p,D).
\end{equation}
As the creator raises its price, the ratio of AI to human demand increases strictly. The first-order condition consequently has a unique solution $p_0\in(0,\min\{1,h\})$. If demand at this price exceeds the creator's available capacity, it can increase its price until demand equals capacity. Since human demand vanishes at $h$, the capacity-clearing price is necessarily below the AI access price.

Finally, when human and AI works are equally accurate, consumers choose between them solely on the basis of price. Under the human-priority convention, the creator faces monopoly demand at all prices up to and including $h$. Charging a price above $h$ eliminates human demand. The creator's optimal price is therefore its capacity-constrained monopoly price, subject to the upper bound $h$. Combining the three quality rankings gives the following characterization.

\begin{proposition}[Pricing under AI competition]\label{prop:premium}\label{prop:discount}
For positive human capacity $k$, AI access price $h$, AI intellectual error $D$ and human intellectual error $\sigma^2$, the creator's optimal price $p^*(k,D)$ is characterized as follows, where $m(k)$ denotes the monopoly capacity-clearing price.
\begin{enumerate}[(i)]
 \item \emph{Human quality advantage ($D>\sigma^2$).}
 \begin{align*}
 p^*(k,D)=\max\Big\{&\min\{1,h\},\frac{D-\sigma^2}{1+D},m(k)-\frac{1+\sigma^2}{1+D}(m(k)-h)_+\Big\}.
 \end{align*}
 \item \emph{AI quality advantage ($D<\sigma^2$).} The unconstrained optimal human price $p_0\in(0,\min\{1,h\})$ uniquely satisfies
 \[
 p_0=\frac{(\sigma^2-D)q_H(p_0,D)}
 {(\sigma^2-D)q_H(p_0,D)+(1+D)q_A(p_0,D)}.
 \]
 If human demand at this price satisfies $q_H(p_0,D)\leq k$, the creator sets $p^*(k,D)=p_0$. Otherwise, it sets the unique higher price below $h$ satisfying $q_H(p^*(k,D),D)=k$.
 \item \emph{Equal quality ($D=\sigma^2$).} The creator sets
 \[
 p^*(k,\sigma^2)=\min\{h,\max\{1,m(k)\}\}.
 \]
\end{enumerate}
\end{proposition}

\hyperref[proof_prop:premium]{The proof is in Appendix~\ref*{sec:proofs} on page~\pageref*{proof_prop:premium}}. When human works are more accurate, the creator retains some market power through its ability to serve consumers with high intellectual requirements. The extent to which it can exploit this market power depends on its available capacity. A creator with a small catalog can concentrate its sales on consumers who attach considerable value to its intellectual advantage and thereby sustain a high price. As AI becomes more accurate, sustaining a given premium requires increasingly scarce human production.

\paragraph{Market allocations and revenues.}
Having established the creator's optimal pricing strategy, we can now characterize the commercial revenues associated with different production quantities and AI capabilities. We denote by $s_H(k,D)$ and $s_A(k,D)$ the equilibrium sales of human and AI works, respectively, given human capacity $k$, AI intellectual error $D$, and optimal human price $p^*(k,D)$. When the products differ in intellectual accuracy, optimal pricing ensures that human demand does not exceed available capacity, so that
\begin{equation}\label{eq:equilibriumsales}
 s_H(k,D)=q_H(p^*(k,D),D),
 \qquad
 s_A(k,D)=q_A(p^*(k,D),D).
\end{equation}
When the products are equally accurate and both priced at $h$, the human-priority convention allocates demand to the creator up to its available capacity, with AI serving the remaining demand. In this case,
\begin{equation}\label{eq:equalsales}
 s_H(k,\sigma^2)=\min\left\{k,\frac{e^{-h}}{1+\sigma^2}\right\},
 \qquad
 s_A(k,\sigma^2)=\left(\frac{e^{-h}}{1+\sigma^2}-k\right)_+.
\end{equation}
If equally accurate human works are offered at a lower price, the creator serves all purchasing consumers and AI sales are zero. If human production is zero, AI faces its standalone demand. Equilibrium sales and revenues are continuous in $k$ and $D$, including at equal quality, zero capacity and the no-AI limit (\hyperref[proof_prop:premium]{see the proof of Proposition~\ref*{prop:premium}}).

For the subsequent analysis of production and acquisition decisions, we define the sales revenue of the human creator as
\begin{equation}\label{eq:humanrevenue}
 R(k,D)=p^*(k,D)s_H(k,D).
\end{equation}
This revenue determines the commercial return to intellectual production at given AI capabilities. The platform earns access revenue $hs_A(k,D)$ from the sale of AI works. We define combined commercial revenue as the sum of human sales revenue and AI access revenue,
\begin{equation}\label{eq:combinedrevenue}
 T(k,D)=R(k,D)+hs_A(k,D).
\end{equation}
The human revenue function determines the creator's commercial return to production. The combined revenue function measures the revenues available to the creator and the platform together and will allow us to examine the commercial feasibility of compensating creators for the losses associated with AI competition. Human revenue is weakly increasing in AI intellectual error $D$ and bounded above by monopoly revenue $R^H(k)$. We incorporate markets without AI by adopting the convention $D=\infty$, with $R(k,\infty)=T(k,\infty)=R^H(k)$ and $s_A(k,\infty)=0$.

Of particular interest for the analysis of production incentives are capacities at or below the optimal monopoly quantity $k_H$. Since $c>h$, these capacities satisfy $k\leq e^{-(1+h)}/(1+\sigma^2)$ and hence $m(k)\geq 1+h$ for positive $k$. Whenever human works possess a quality advantage ($D>\sigma^2$), the capacity-clearing price exceeds the unconstrained optimal price. The creator therefore sells its entire catalog, $s_H(k,D)=k$, at the premium price
\begin{equation}\label{eq:premiumprice}
 p^*(k,D)=h+\frac{D-\sigma^2}{1+D}(m(k)-h).
\end{equation}
Human revenue in this capacity range is consequently $R(k,D)=kp^*(k,D)$. Substituting the premium price into the AI demand function and using $e^{-m(k)}=(1+\sigma^2)k$ gives equilibrium AI sales
\begin{equation}\label{eq:premiumQ}
 s_A(k,D)=\frac{e^{-h}-(1+\sigma^2)k}{1+D}.
\end{equation}
Substituting \eqref{eq:premiumprice} and \eqref{eq:premiumQ} into \eqref{eq:combinedrevenue} and collecting terms gives combined commercial revenue
\begin{equation}\label{eq:T}
 T(k,D)=km(k)+\frac{he^{-h}-(1+\sigma^2)km(k)}{1+D}.
\end{equation}
At a given human capacity, improvements in AI accuracy reduce human sales revenue and increase the platform's access revenue. Expanding human capacity reduces AI sales. The numerator of the second term in \eqref{eq:T} determines whether the additional access revenue generated by more accurate AI exceeds the associated loss of human revenue. When $D<\sigma^2$, improvements in AI accuracy affect both the discount required to sell human works and the allocation of consumers between human and AI production. The following lemma characterizes the commercial returns to learning across both quality rankings.

\begin{lemma}[Commercial returns to learning]\label{lm:commercial}
Fix a human capacity $k$ with $0<k\leq e^{-(1+h)}/(1+\sigma^2)$. Combined commercial revenue $T(k,D)$ attains its maximum over any closed interval of feasible AI intellectual errors at an endpoint. Whenever one endpoint yields strictly higher revenue than the other, it is the unique maximizer. If $he^{-h}>(1+\sigma^2)km(k)$, combined commercial revenue is strictly decreasing in AI intellectual error. If equality holds, it is strictly decreasing below $D=\sigma^2$ and constant above it.
\end{lemma}

\hyperref[proof_lm:commercial]{The proof is in Appendix~\ref*{sec:proofs} on page~\pageref*{proof_lm:commercial}}.

The exponential distribution of consumer valuations also gives a particularly simple characterization of consumer surplus. By the memoryless property of the exponential distribution, the expected valuation of a purchasing consumer in excess of the threshold required for purchase equals one. Aggregate consumer surplus is consequently $s_H(k,D)+s_A(k,D)$. This relationship continues to hold when equally accurate and equally priced human works are rationed, since both products offer the same net utility.

\paragraph{Optimal catalog size.}
To isolate the competitive effect of AI on production incentives, we hold the intellectual error $D$ of the available AI product fixed. Given the optimized sales revenue $R(k,D)$ derived above and production costs $ck$, the creator solves
\begin{equation}\label{eq:AIproduction}
 \max_{k\in[0,1]}\ R(k,D)-ck.
\end{equation}
The profitability of producing intellectual works depends critically on whether the creator retains a quality advantage over AI. If AI is at least as accurate as human production, i.e., $D\leq\sigma^2$, the creator cannot charge a price above $h$ on positive sales. Its revenue is consequently bounded above by $hk$. Since $h<c$, producing a positive quantity of works necessarily generates a loss, and the creator chooses zero capacity.

When human works are more accurate than AI works, the creator can sustain a price premium by limiting its production to consumers with sufficiently high intellectual requirements. Consider first the scarce-capacity region, in which all human works are sold at the premium price in \eqref{eq:premiumprice}. Substituting this price into the creator's objective gives profit as a function of capacity,
\begin{equation}\label{eq:AIproductionprofit}
 R(k,D)-ck
 =k\left[h+\frac{D-\sigma^2}{1+D}(m(k)-h)-c\right].
\end{equation}
An increase in capacity allows the creator to sell more works but reduces the price premium it can charge. As in the monopoly case, the creator must balance the revenue from additional sales against the loss in revenue on existing works. Differentiating profit with respect to capacity and using $km'(k)=-1$ gives the first-order condition
\begin{equation}\label{eq:AIproductionFOC}
 h+\frac{D-\sigma^2}{1+D}(m(k)-h-1)=c.
\end{equation}
The expression on the left-hand side is marginal revenue. The term $h$ represents the price of the competing AI product, while the second term is the marginal revenue attributable to the creator's intellectual advantage. The fraction $(D-\sigma^2)/(1+D)$ determines how much of the monopoly scarcity premium the creator can appropriate under AI competition.

Solving the first-order condition for the monopoly capacity-clearing price gives
\begin{equation}\label{eq:AIproductionscarcity}
 m(k)=1+c+\frac{(c-h)(1+\sigma^2)}{D-\sigma^2}.
\end{equation}
Under monopoly, the creator expands production until the capacity-clearing price equals $1+c$. Competition from AI requires the creator to maintain a higher scarcity price to recover its production costs. Since $m(k)$ decreases with $k$, the creator achieves this by reducing its production quantity. Substituting the definition of $m(k)$ from \eqref{eq:m} and solving for capacity gives
\begin{equation}\label{eq:AIproductioninterior}
 k=k_H\exp\left[-\frac{(c-h)(1+\sigma^2)}{D-\sigma^2}\right],
\end{equation}
where $k_H$ is the optimal monopoly capacity from Proposition~\ref{prop:monopoly}. The resulting capacity is strictly below $k_H$ and therefore lies within the scarce-capacity region used to derive the first-order condition. Marginal revenue decreases strictly with capacity in this region. Marginal revenue equals $h<c$ at $m(k)=h+1$ and is no greater than $h$ at larger capacities. The optimal capacity is consequently characterized as follows.

\begin{proposition}[Production against given AI capabilities]\label{prop:bestk}
Against an externally given AI intellectual error $D$, the creator's unique optimal production quantity is
\begin{equation}\label{eq:bestk}
 k(D)=
 \begin{cases}
 k_H\exp\left[-\dfrac{(c-h)(1+\sigma^2)}{D-\sigma^2}\right], & D>\sigma^2,\\[8pt]
 0, & D\leq\sigma^2.
 \end{cases}
\end{equation}
\end{proposition}

\hyperref[proof_prop:bestk]{The proof is in Appendix~\ref*{sec:proofs} on page~\pageref*{proof_prop:bestk}}. As long as human works retain an intellectual advantage, the creator can sustain profitable production by serving consumers who attach considerable importance to intellectual accuracy. As AI becomes more accurate, the population of consumers willing to pay the premium required to cover production costs contracts. The creator responds by producing fewer works.

To examine how the reduction in capacity affects the price and profitability of human works, substitute the optimal capacity into the premium pricing expression \eqref{eq:premiumprice}. For $D>\sigma^2$, the equilibrium price and creator profit are
\begin{equation}\label{eq:AIproductionpriceprofit}
 p^*(k(D),D)=c+\frac{D-\sigma^2}{1+D},
 \qquad
 R(k(D),D)-ck(D)=k(D)\frac{D-\sigma^2}{1+D}.
\end{equation}
The creator's markup over production cost decreases with AI accuracy. Reducing capacity allows the creator to continue covering its production costs, but the resulting price and sales volume are both below their monopoly levels. Improvements in AI consequently reduce creator profit through both the reduction in the number of profitable sales and the reduction in profit per work sold.

The difference between the production cost $c$ and the AI access price $h$ is a central determinant of the strength of the production response. A larger difference requires the creator to sustain a greater premium over AI to cover the costs of human production. An illustrator who previously served a broad range of commercial clients may increasingly specialize in commissions for which clients attach particular importance to the illustrator's artistic abilities. As image-generation technologies improve, fewer clients are willing to pay the premium required to cover the costs of human production. The decline in demand for image-creation services estimated by \citet{DemirciHannaneZhu2025} gives an indication of the competitive pressures facing such creators. When the human quality advantage is small relative to the cost-price difference, even a modest improvement in AI can induce a substantial contraction of human production.
\section{Institutional Protections}\label{sec:institutions}

We treat the platform as a monopolist in the acquisition of training information, making take-it-or-leave-it offers to rights holders. The platform chooses how much of each creator's catalog to acquire and the compensation to offer for permission. The willingness of creators to grant permission depends on the effect of the proposed acquisition on their sales revenues. Intellectual property rights determine the capabilities that the platform can acquire and commercialize without their permission and thus the commercial losses for which creators must be compensated. Anticipating these compensation payments and the revenues they can obtain from selling their works, creators choose how much to produce.

Intellectual property rights determine the AI technology with which a creator competes upon granting or withholding training permission. Let $D_i$ denote the intellectual error of the best available AI product in market $i$ upon acceptance of the platform's offer, and let $B_i(\mathbf{k},\boldsymbol{\rho})$ denote the sales revenue attainable following refusal. The creator's willingness to accept compensation for granting permission is determined by the commercial loss $B_i(\mathbf{k},\boldsymbol{\rho})-R(k_i,D_i)$, which depends on the information that the creator can prevent the platform from acquiring or exploiting. Taking the production profile $\mathbf{k}$ as given, the platform chooses acquisition fractions $\boldsymbol{\rho}$ and compensation payments $\mathbf{F}$ to solve
\begin{align}
 \max_{\boldsymbol{\rho},\mathbf{F}}\quad
 &\sum_{i=1}^n[h\cdot s_A(k_i,D_i)-F_i]\notag\\
 \text{subject to}\quad
 &R(k_i,D_i)+F_i\geq B_i(\mathbf{k},\boldsymbol{\rho}),
 \qquad i=1,\ldots,n,\notag\\
 &\boldsymbol{\rho}\in[0,1]^n,\qquad
 \mathbf{F}\in\mathbb R_+^n.
 \label{eq:generalacquisition}
\end{align}
Under take-it-or-leave-it contracting, the participation constraints bind.  Intellectual property rights affect the platform's purchasing incentives through the capabilities it can commercialize and the compensation required to acquire them. Since compensation preserves the revenue attainable following refusal, the dependence of this revenue on catalog size also determines the creator's incentives to produce intellectual works.

\subsection{Unrestricted Imitation}\label{sec:unrestricted}

\paragraph{The creator's production problem.}
Under unrestricted imitation, the platform acquires all available works ($\rho_i=1$ for all $i$) without compensating creators ($F_i=0$), and both generic and individual AI responses can be commercialized. Since individual AI is at least as accurate as generic AI, each active creator competes against individual AI. Substituting full acquisition into the learning technology in \eqref{eq:errors} gives the intellectual error of individual AI in market $i$,
\begin{equation}
 D_{L,i}(\mathbf{k})=
 \left(\sum_{j=1}^n\frac{k_j}{\nu_t^2+\sigma^2k_j}\right)^{-1}
 +\frac{\delta^2\nu_s^2}{\nu_s^2+\delta^2k_i},
 \label{eq:unrestrictederror}
\end{equation}
where $\mathbf{k}=(k_1,\ldots,k_n)$ denotes the production profile of all creators. Production by any creator improves the platform's prediction of shared content and thus strengthens AI competition in every market. Production by creator $i$ additionally improves the platform's prediction of its individual style, strengthening competition specifically in market $i$.

At the production stage, creator $i$ anticipates the effect of its catalog size on the accuracy of the competing AI product and the revenue it can subsequently obtain from selling its works. Taking the production quantities $\mathbf{k}_{-i}$ of all other creators as given, creator $i$ solves
\begin{equation}
 \max_{k_i\in[0,1]}\ R(k_i,D_{L,i}(\mathbf{k}))-ck_i.
 \label{eq:unrestrictedproblem}
\end{equation}
At a profitable interior optimum, differentiating the objective with respect to own production gives
\begin{equation}
 R_k(k_i,D_{L,i})+
 R_D(k_i,D_{L,i})\frac{\partial D_{L,i}}{\partial k_i}=c.
 \label{eq:unrestrictedFOC}
\end{equation}
The learning term is strictly negative in the profitable premium-pricing region. Production by other creators also improves the technology competing in market $i$, generating a competitive externality across otherwise separate markets. The relative importance of the own-production effect and the externality depends on stylistic differentiation.

\paragraph{High stylistic differentiation.}
Consider first economies in which $\delta^2>\sigma^2$, so that human creators retain an intellectual advantage against generic AI even when the platform has learned shared content perfectly. A creator can guarantee itself positive profit by producing a sufficiently small catalog. Such a catalog contains too little information about individual style for the platform to eliminate the human quality advantage, and its scarcity allows the creator to charge a price above production cost. Consequently, symmetric equilibrium production remains bounded away from zero as the number of creators grows.

As $n\to\infty$, the resulting aggregate corpus becomes arbitrarily informative about shared content, and the shared prediction error $1/P$ vanishes. Individual AI intellectual error in market $i$ then depends only on the creator's own production quantity. Suppressing the market index, we denote this limiting individual AI error by
\begin{equation}
 D_L(k)=\frac{\delta^2\nu_s^2}{\nu_s^2+\delta^2k}.
 \label{eq:limitingindividualerror}
\end{equation}
In this limit, the creator's ability to retain an intellectual advantage depends entirely on the amount of information it supplies about its individual style. Expanding its catalog reduces the uncertainty about that style and thus reduces its intellectual advantage over AI.

For given AI capabilities, Proposition~\ref{prop:bestk} establishes that optimal production is at most the monopoly quantity $k_H$. Since expanding production also improves AI capabilities, production above $k_H$ cannot be optimal under unrestricted imitation. In the relevant capacity range $0<k\leq k_H$, a creator with a quality advantage sells its entire catalog at the premium price in \eqref{eq:premiumprice}. Substituting this price and the limiting individual AI error into the production objective in \eqref{eq:unrestrictedproblem} gives
\begin{equation}
 \max_{\substack{0<k\leq k_H\\D_L(k)>\sigma^2}}
 k\left[h+\frac{D_L(k)-\sigma^2}{1+D_L(k)}(m(k)-h)-c\right].
 \label{eq:unrestrictedlimitingproblem}
\end{equation}
Zero production gives zero profit. Quantities for which $D_L(k)\leq\sigma^2$ are unprofitable because the human price cannot exceed the AI access price $h<c$. The creator must therefore limit its catalog size sufficiently to preserve a quality advantage.

To characterize optimal production, define the retained share of the monopoly scarcity premium as
\begin{equation}
 \eta(k)=\frac{D_L(k)-\sigma^2}{1+D_L(k)}.
 \label{eq:unrestrictedeta}
\end{equation}
This share decreases with catalog size because the information contained in additional works enables AI to reproduce the creator's style more accurately. Using $km'(k)=-1$, the first-order condition for optimal production becomes
\begin{equation}
 h+\eta(k)(m(k)-h-1)+k\eta'(k)(m(k)-h)=c.
 \label{eq:unrestrictedmarginal}
\end{equation}
The first two terms constitute the marginal revenue from production at given AI capabilities, as in \eqref{eq:AIproductionFOC}. The third term captures the reduction in the price of all existing works attributable to the improvement in AI induced by additional production. This additional revenue loss reduces the creator's incentive to expand its catalog.

Denote by $k_G=k(\delta^2)$ the optimal production quantity against perfectly learned generic AI, as characterized in Proposition~\ref{prop:bestk}. At this quantity, the marginal revenue from production against generic AI equals the marginal cost $c$. Under unrestricted imitation, individual learning reduces the creator's quality advantage below that available against generic AI, and the additional learning term in \eqref{eq:unrestrictedmarginal} is negative. If human works retain a quality advantage at $k_G$, marginal profit is therefore strictly negative there. If individual AI has already eliminated the quality advantage at $k_G$, production at that quantity is unprofitable. Since marginal profit is positive near zero, there exists a stationary production quantity strictly between zero and $k_G$. The proof establishes that this quantity is the unique global optimum and that symmetric equilibrium quantities converge to it as the population grows.

\paragraph{Low stylistic differentiation.}
When $\delta^2\leq\sigma^2$, perfectly learned generic AI is at least as accurate as human works. If every creator maintained a positive catalog size as the population grew, the platform would learn shared content arbitrarily accurately. Learning individual styles from these catalogs would then make AI strictly more accurate than human production, including when $\delta^2=\sigma^2$. Positive production could consequently no longer cover its costs. Individual production must therefore vanish in the population limit.

The decline in production has consequences for the accuracy of the competing technology. In a symmetric equilibrium with catalog size $k_n$ and full acquisition, shared content error is given by \eqref{eq:symmetricP}. The intellectual error of individual AI is consequently
\begin{equation}
 D_{L,n}=\frac{\sigma^2}{n}+\frac{\nu_t^2}{nk_n}
 +\frac{\delta^2\nu_s^2}{\nu_s^2+\delta^2k_n}.
 \label{eq:unrestrictedsymmetricerror}
\end{equation}
As individual production vanishes, the platform acquires progressively less information about individual styles, and the last term approaches $\delta^2$. The remaining question is how much shared information the shrinking catalogs collectively supply.

Positive human production requires AI intellectual error to exceed $\sigma^2$, since creators cannot otherwise recover their production costs. A quality advantage bounded away from zero, however, is incompatible with vanishing equilibrium production. A creator could then profitably deviate to a sufficiently small but fixed positive catalog size, retaining part of that advantage despite the additional information its works supply to the platform. Equilibrium AI intellectual error must therefore approach $\sigma^2$ as the population grows. Since individual style error approaches $\delta^2$, \eqref{eq:unrestrictedsymmetricerror} implies that the remaining shared content error satisfies
\begin{equation}
 \frac{\nu_t^2}{nk_n}\longrightarrow\sigma^2-\delta^2.
 \label{eq:unrestrictedaggregate}
\end{equation}
For $\delta^2<\sigma^2$, aggregate production thus converges to the finite quantity $\nu_t^2/(\sigma^2-\delta^2)$. At $\delta^2=\sigma^2$, shared content must become arbitrarily accurate, requiring aggregate production to diverge even though individual production vanishes. These arguments determine the limiting equilibrium quantities, while the proof establishes the existence of symmetric equilibria for sufficiently large populations.

\begin{proposition}[Equilibrium under unrestricted imitation]\label{prop:unrestricted}
Under unrestricted imitation, symmetric production equilibria exist for all sufficiently large populations. Let $k_{U,n}$ and $D_{U,n}$ denote symmetric equilibrium production and AI intellectual error, respectively.
\begin{enumerate}[(i)]
 \item \emph{High stylistic differentiation ($\delta^2>\sigma^2$).} As $n\to\infty$, production converges to $k_U\in(0,k_G)$, the unique solution of \eqref{eq:unrestrictedmarginal} in the region $0<k\leq k_H$ and $D_L(k)>\sigma^2$, where $k_G=k(\delta^2)$. AI intellectual error converges to $D_U=D_L(k_U)>\sigma^2$.
 \item \emph{Low stylistic differentiation ($\delta^2\leq\sigma^2$).} As $n\to\infty$, $k_{U,n}\to0$ and $D_{U,n}\to\sigma^2$.
\end{enumerate}
\end{proposition}

\hyperref[proof_prop:unrestricted]{The proof is in Appendix~\ref*{sec:proofs} on page~\pageref*{proof_prop:unrestricted}}. At substantial stylistic differentiation, creators restrict their individual catalog sizes to preserve the intellectual advantage associated with their distinctive styles. At limited stylistic differentiation, competition from AI contracts production throughout the genre, reducing the aggregate quantity of information available for learning shared content. In both cases, equilibrium production is governed by the need to preserve a sufficient quality advantage over AI to recover production costs. The experience of Unsplash illustrates how the acquisition of training information can affect its subsequent supply: photographers whose works were included in a commercial AI dataset subsequently reduced their contributions to the platform \citep{PeukertEtAl2025}. To the extent that such responses reduce the aggregate availability of informative works, they can limit the capabilities attainable by AI developers.

When stylistic differentiation is substantial, the platform can learn shared content almost perfectly from the works of other creators. Each creator's production decision then primarily affects its own competitive environment through individual style learning. When differentiation is limited, the commercial opportunities of every creator depend on the amount of shared information supplied by the entire population. An expansion of production by other creators reduces shared content error, thereby weakening the incentives of each creator to produce. The aggregate corpus is determined by the interaction of these production decisions.

A further implication concerns the efficiency of the learning technology itself. For $\delta^2>\sigma^2$, positive production under unrestricted imitation requires $D_L(k_U)>\sigma^2$. Using the individual learning technology in \eqref{eq:limitingindividualerror}, this condition imposes the upper bound
\begin{equation}
 k_U<\nu_s^2\left(\frac1{\sigma^2}-\frac1{\delta^2}\right).
 \label{eq:unrestrictedbound}
\end{equation}
As style-learning noise $\nu_s^2$ decreases, the upper bound on profitable production falls. In the limit as $\nu_s^2\to0$, individual production vanishes even when stylistic differentiation is substantial. Improvements in the informational productivity of intellectual works thus reduce the incentives to supply those works.

\subsection{Individual Input Rights}\label{sec:individual}

Under individual ownership, creators control access to their own works. The commercial value of that control depends on the characteristics AI imitators can supply when the platform learns from other sources.

\paragraph{Individual refusal and compensation.}
A creator can withhold its own catalog. Following creator $i$'s refusal, the platform can learn shared content from the remaining creators, whose combined precision is
\[
 P_{-i}=\sum_{j\ne i}\frac{\rho_j k_j}{\nu_t^2+\sigma^2\rho_j k_j}.
\]
Since the remaining works provide no information about $\beta_i$, the platform can supply only generic AI in market $i$. The intellectual error of this refusal technology is
\begin{equation}
 D_{-i}=\delta^2+\frac{1}{P_{-i}},
 \label{eq:refusal}
\end{equation}
with $D_{-i}=\infty$ if the remaining corpus is empty. For positive remaining precision, the improvement in AI accuracy made possible by creator $i$'s permission is
\[
 D_{-i}-D_{L,i}
 =
 \frac{1}{P_{-i}}-\frac{1}{P}
 +\frac{\delta^4\rho_i k_i}{\nu_s^2+\delta^2\rho_i k_i}.
\]
The first difference measures the contribution of the creator's catalog to shared learning and can become arbitrarily small when the remaining corpus is sufficiently informative. The last term measures the contribution to individual learning. Individual ownership therefore gives the creator control over information about its own style, while its control over shared information depends on the availability of alternative sources.

Under individual ownership, disagreement revenue is $B_i(\mathbf{k},\boldsymbol{\rho})=R(k_i,D_{-i})$. The compensation payment is
\begin{equation}
 F_i^I=R(k_i,D_{-i})-R(k_i,D_{L,i}).
 \label{eq:inclusiveI}
\end{equation}
The creator retains the commercial opportunities available against the refusal technology. In particular, at a fixed acquisition profile, $D_{-i}$ is independent of its own production quantity. Compensation eliminates the marginal revenue loss attributable to learning from its own works. Production incentives remain dependent on learning from other catalogs and on the platform's response to changes in production.

\paragraph{Acquisition and commercial returns to learning.}
Given the available catalogs, the platform maximizes
\begin{equation}
 \max_{\boldsymbol{\rho}\in[0,1]^n}\Pi_I(\boldsymbol{\rho})
 =\sum_i[T(k_i,D_{L,i})-R(k_i,D_{-i})].
 \label{eq:PiI}
\end{equation}
The objective is continuous on the compact acquisition set, including at abstention, so an optimum exists for every production profile. An expansion of the training corpus affects the platform's profit through two channels. It improves the accuracy of the AI technology that the platform can commercialize and can reduce the disagreement revenues that the platform must protect by improving the technology available following individual refusal.

By Lemma~\ref{lm:commercial}, for given disagreement revenue, the platform prefers one of the extreme learning opportunities. Since $km(k)\to0$ as $k\to0$, improvements in AI accuracy increase combined commercial revenue when human catalogs are sufficiently small. Larger catalogs can sustain substantial human revenues, making compensation for learning more costly relative to the additional access revenue that learning generates.

For the acquisition decision, the crucial issue is which capabilities the platform can acquire without substantial compensation. Consider symmetric positive production $k\leq e^{-(1+h)}/(1+\sigma^2)$ and high stylistic differentiation, $\delta^2>\sigma^2$. As the population grows, the platform can learn shared content increasingly accurately while acquiring a vanishing fraction of each creator's catalog. For example, \eqref{eq:symmetricP} shows that acquiring a fraction $\rho=n^{-1/2}$ from each creator suffices to make shared intellectual error vanish, although the quantity acquired from each individual creator tends to zero. Individual styles remain essentially unlearned, and both the actual AI error and the refusal error approach $\delta^2$. The platform can consequently commercialize increasingly accurate generic AI while compensation per creator tends to zero.

If the platform instead acquired a corpus whose shared precision remained bounded as the population grew, individual learning would still vanish in all but a vanishing proportion of markets. The platform would earn access revenue against a less accurate generic technology. Since the access revenue generated by generic AI increases with its accuracy, the dispersed acquisition strategy described above would be strictly more profitable. As established in the \hyperref[proof_prop:prodI]{proof of Proposition~\ref*{prop:prodI}}, the platform's optimal acquisition decision therefore makes shared intellectual error vanish.

Once shared content is learned perfectly, the refusal error approaches $\delta^2$ irrespective of the extent to which the platform learns individual styles. The platform can then choose the intellectual error of individual AI between $\delta^2\nu_s^2/(\nu_s^2+\delta^2 k)$, attained under full acquisition, and $\delta^2$, attained when the acquired fraction of each catalog vanishes. Since disagreement revenue approaches $R(k,\delta^2)$ in either case, Lemma~\ref{lm:commercial} implies that full individual learning is strictly preferred whenever
\[
 T\left(k,\frac{\delta^2\nu_s^2}{\nu_s^2+\delta^2k}\right)
 >
 T(k,\delta^2).
\]
The reverse strict inequality implies that the platform prefers to learn generic AI alone. The additional access revenue generated by individual learning must therefore be sufficient to cover the additional commercial losses imposed on creators. This comparison also applies when acquisition fractions can differ across creators: under either strict inequality, the proportion of acquired fractions bounded away from the preferred endpoint tends to zero (\hyperref[proof_prop:prodI]{proof of Proposition~\ref*{prop:prodI}}).

Both acquisition strategies make shared intellectual error vanish and consequently give creators the same disagreement revenue. This common continuation payoff determines their production incentives.

\paragraph{Human production.}\label{sec:Iproduction}
The creator chooses production before acquisition. Its inclusive revenue is the revenue attainable if its own catalog is withheld, evaluated at the platform's optimal acquisition decision. By \eqref{eq:inclusiveI}, the production problem is
\[
 \max_{k_i\in[0,1]}\{R(k_i,D_{-i})-ck_i\}.
\]
In this maximization, other creators' quantities are held fixed, and $D_{-i}$ is evaluated at the platform's optimal acquisition response to each feasible $k_i$. The refusal corpus excludes the creator's own works, but the size of its catalog can still affect the platform's decision about acquisition from others. The production incentives generated by individual ownership depend on the intellectual advantage that a creator retains against a perfectly learned generic technology.

\noindent\emph{High stylistic differentiation.}
Suppose $\delta^2>\sigma^2$. Near a symmetric profile with positive production per creator, the preceding acquisition analysis implies that the remaining catalogs make shared intellectual error vanish. The proof verifies that this convergence holds uniformly over unilateral production deviations: changing one catalog cannot undo the commercial gain from learning shared content in the remaining markets. The creator's production objective consequently converges to
\[
 R(k_i,\delta^2)-ck_i.
\]
Its unique limiting best response is the production quantity $k(\delta^2)$ characterized in Proposition~\ref{prop:bestk}. Since the refusal technology retains intellectual error $\delta^2$ independently of the creator's own production, individual ownership eliminates the disincentive to produce information about individual styles. The creator can expand its catalog without reducing the commercial opportunities that it can secure through individual refusal.

\noindent\emph{Low stylistic differentiation.}
Suppose $\delta^2\leq\sigma^2$. If the platform could learn shared content perfectly from the remaining catalogs, the refusal technology would be sufficiently accurate to make human production unprofitable. Creators' production incentives consequently depend on the residual shared intellectual error that the available catalogs leave unresolved.

As human catalogs shrink, $km(k)$ tends to zero. Lemma~\ref{lm:commercial} then implies that combined commercial revenue increases with AI accuracy. Since disagreement revenues also weakly decrease with acquisition, both effects favor full acquisition whenever all catalogs are sufficiently small. Under full acquisition, \eqref{eq:refusal} gives the refusal error of a creator facing $n-1$ other catalogs of size $k$ as
\[
 D_{-i}
 =
 \delta^2+\frac{\sigma^2}{n-1}
 +\frac{\nu_t^2}{(n-1)k}.
\]
The creator responds to this error by choosing the optimal production quantity characterized in Proposition~\ref{prop:bestk}. A symmetric equilibrium with full acquisition must therefore satisfy
\begin{equation}
 k_{I,n}
 =
 k_H\exp\left[
 -\frac{(c-h)(1+\sigma^2)}
 {\delta^2-\sigma^2+\sigma^2/(n-1)+\nu_t^2/((n-1)k_{I,n})}
 \right],
 \label{eq:sparseI}
\end{equation}
where the denominator is positive.

Holding the other creators' common quantity fixed, the right-hand side of \eqref{eq:sparseI} characterizes the creator's best response under full acquisition. The best response decreases as the other creators expand their catalogs, since their additional works improve the refusal technology. It approaches $k_H$ as the other creators' quantity tends to zero, whereas it is strictly below $k_H$ when the other creators produce $k_H$. Extending the best response by zero whenever $D_{-i}\leq\sigma^2$ gives a continuous, weakly decreasing function with a unique positive symmetric fixed point. If this quantity were bounded away from zero as the population grew, shared intellectual error would vanish and the refusal error would converge to $\delta^2\leq\sigma^2$. The creator's best response would then converge to zero. Hence the symmetric fixed point satisfies $k_{I,n}\to0$.

The limiting intellectual error of the refusal technology follows directly from the production condition. Taking logarithms in \eqref{eq:sparseI} gives
\[
 D_{-i}-\sigma^2
 =
 \frac{(c-h)(1+\sigma^2)}
 {\log(k_H/k_{I,n})}.
\]
As individual production vanishes, the intellectual advantage that the creator requires to recover its production costs also vanishes. The refusal technology consequently approaches human intellectual accuracy. Since the informational contribution of an individual catalog to both shared and individual learning vanishes, the actual AI technology approaches the same intellectual accuracy, $D_{L,i}\to\sigma^2$.

The symmetric fixed point was obtained conditional on full acquisition. To verify that it constitutes an equilibrium, the proof establishes that small unilateral production deviations preserve full acquisition. Larger deviations cannot generate positive profit because the information acquired from the remaining catalogs continues to support a refusal technology approaching human intellectual accuracy.

\begin{proposition}[Production under individual input rights]\label{prop:prodI}
Under common-fraction contracting, away from acquisition indifference, there exist symmetric equilibria for all sufficiently large populations with limiting production
\[
 k_I=k(\delta^2),
\]
where $k(\cdot)$ is defined in \eqref{eq:bestk}. When $\delta^2>\sigma^2$, refusal error converges to $\delta^2$. When $\delta^2\leq\sigma^2$, acquisition is full and both actual and refusal AI errors converge to $\sigma^2$.

Under unrestricted creator-specific acquisition, the same limits are attained along exact symmetric equilibria at low stylistic differentiation and in the strict individual-learning regime, and along approximate symmetric equilibria with $k_i=k_I$ in the strict generic-learning regime.
\end{proposition}

\hyperref[proof_prop:prodI]{The proof is in Appendix~\ref*{sec:proofs} on page~\pageref*{proof_prop:prodI}}. The effectiveness of individual ownership depends on the informational relationship between creators' catalogs. When stylistic differentiation is high, individual refusal prevents the platform from learning the characteristics that distinguish the creator's works from those of other creators. The creator retains an intellectual advantage $\delta^2-\sigma^2$ against generic AI and produces a positive catalog. Production approaches the monopoly quantity as stylistic differentiation increases. As differentiation approaches human intellectual error, the creator must concentrate sales among consumers with especially demanding intellectual requirements, and the quantity of profitable production falls sharply.

When stylistic differentiation is low, much of the commercially valuable information contained in a creator's catalog can be acquired from other creators. Individual ownership cannot protect the creator against the competitive consequences of learning this shared information. The production externality therefore remains: additional works improve the refusal technology faced by other creators, reducing their incentives to produce. Production contracts until the intellectual advantage required to sustain human production becomes arbitrarily small. Individual input rights consequently fail to prevent the contraction of human production and the resulting constraint on AI learning identified under unrestricted imitation.

\paragraph{Equilibrium acquisition.}
Having established equilibrium production, we return to the platform's choice of capabilities. For $\delta^2>\sigma^2$, substituting the equilibrium quantity $k_I$ into the individual learning technology gives the intellectual error under full acquisition,
\[
 D_I=\frac{\delta^2\nu_s^2}{\nu_s^2+\delta^2k_I}.
\]
The preceding acquisition analysis shows that the platform compares $T(k_I,D_I)$, combined commercial revenue with individual learning, to $T(k_I,\delta^2)$, combined commercial revenue with generic learning. This comparison determines whether the platform can finance the compensation required to learn individual styles.

As stylistic differentiation increases, production approaches the monopoly quantity $k_H$ and generic competition becomes negligible. The perfect-learning benchmark for the incremental commercial return is consequently
\begin{equation}
 F_0=T(k_H,0)-R^H(k_H).
 \label{eq:F0}
\end{equation}
This is also the commercial surplus available to finance collective compensation at perfect AI accuracy.

Consider sufficiently small positive individual learning noise $\nu_s^2$ after the population limit, so that the full-learning error at any fixed positive production quantity is small. Near $\delta^2=\sigma^2$, equilibrium production is small and $he^{-h}>(1+\sigma^2)k_I m(k_I)$. By Lemma~\ref{lm:commercial}, full individual learning is then strictly profitable relative to generic learning.

As stylistic differentiation increases, creators produce larger catalogs and can charge higher prices against generic AI. Both effects increase the disagreement revenues that the platform must preserve when acquiring information about individual styles. In the region where $he^{-h}\leq(1+\sigma^2)k_I m(k_I)$, differentiating \eqref{eq:T} establishes that combined revenue under generic learning increases with stylistic differentiation. The proof shows that, for sufficiently small individual learning noise, the improvement in individual AI accuracy is too small to offset this increase in the commercial opportunities available following refusal. The commercial advantage of full individual learning therefore strictly decreases in this region when $F_0\leq0$.

If $F_0\leq0$, the incremental commercial return from individual learning converges, as stylistic differentiation increases, to
\[
 T(k_H,\nu_s^2/k_H)-R^H(k_H)<0,
\]
with strict inequality also at $F_0=0$. Since individual learning is strictly profitable near $\delta^2=\sigma^2$, there exists a unique financing threshold $\bar\delta_I^2$ defined by the indifference condition
\[
 T(k_I,D_I)=T(k_I,\delta^2).
\]
If $F_0>0$, the proof establishes that full individual learning remains profitable relative to generic learning throughout the positive-production region. In this case, set $\bar\delta_I^2=\infty$.

\begin{proposition}[Equilibrium acquisition under individual input rights]\label{prop:financeI}
For sufficiently small positive individual learning noise $\nu_s^2$ after the population limit, there exists a unique financing threshold $\bar\delta_I^2\in(\sigma^2,\infty]$ such that, along the equilibrium and approximate-equilibrium branches in Proposition~\ref{prop:prodI},
\[
 \lim_{n\to\infty}\frac{1}{n}\sum_{i=1}^n\rho_i=
 \begin{cases}
 1,&\delta^2<\bar\delta_I^2,\\
 0,&\delta^2>\bar\delta_I^2.
 \end{cases}
\]
The threshold is infinite if and only if $F_0>0$.
\end{proposition}

\hyperref[proof_prop:financeI]{The proof is in Appendix~\ref*{sec:proofs} on page~\pageref*{proof_prop:financeI}}.  The threshold reflects the increasing commercial value of the opportunities available to differentiated creators following individual refusal. This creates a difficulty for platforms seeking to commercialize distinctive artistic styles: the very characteristics that make an artist attractive to prospective customers may also allow that artist to earn considerable income independently of the platform. The experience of Tess, which paid more in royalty advances to artists than it ultimately generated in revenues, illustrates the difficulty of establishing such a market \citep{TessRetrospective2026}.

Appendix~\ref{sec:extensions} shows that, at low stylistic differentiation, advance commissioning can alleviate the constraint on shared learning: dispersed procurement can improve shared learning at sublinear aggregate cost, subject to creators' participation constraints. For $h\leq1$, sufficiently small positive individual learning noise and smooth pricing points in the strict full-learning regime, sharing bilateral licensing surplus can locally weaken marginal production incentives. In the generic-learning regime, the limiting surplus available from individual licensing vanishes.

The actual AI technology attainable under individual ownership follows from the production and acquisition results. At low stylistic differentiation, AI intellectual error converges to $\sigma^2$. At high stylistic differentiation, it converges to $D_I$ below the financing threshold and to $\delta^2$ above it. The refusal technology governs production incentives, while the technology that the platform ultimately acquires determines consumption and prices.
\subsection{Collective Input Rights}\label{sec:collective}

Collective ownership allows creators to withhold the entire corpus and thereby prevent the development of the AI technology. This protects the commercial returns to production but increases the compensation that the platform must pay to acquire information.

Under collective ownership, each creator can secure its monopoly revenue $R^H(k_i)$ through collective refusal. Since the platform's offer compensates each creator for its loss of monopoly revenue, its inclusive revenue is
\begin{equation}
 R(k_i,D_{L,i})+F_i^C=R^H(k_i).
 \label{eq:inclusiveC}
\end{equation}
At a given acquisition profile, collective compensation exceeds individual compensation by $R^H(k_i)-R(k_i,D_{-i})$. This difference measures the commercial loss attributable to learning from other creators, which individual ownership cannot prevent. Since collective compensation preserves monopoly revenue independently of the platform's acquisition decision, each creator maximizes $R^H(k_i)-ck_i$. Its unique dominant production choice is consequently the monopoly quantity $k_H$ characterized in Proposition~\ref{prop:monopoly}.

Consider a songwriter deciding whether to make their compositions available for AI training. Withholding these compositions may do little to prevent a developer from learning the conventions of the musical genre from other songwriters. An organization such as STIM, negotiating access to a repertoire on behalf of many songwriters, can exercise greater control over the acquisition of these capabilities \citep{STIMAILicense2025}. The result above identifies a rationale for collective licensing independently of the associated savings in transaction costs: coordinating exclusion can preserve the commercial returns to producing the works from which the platform learns.

Substituting the collective participation constraints into the platform's purchasing problem gives
\[
 \max_{\boldsymbol{\rho}\in[0,1]^n}
 \sum_{i=1}^n[T(k_H,D_{L,i})-R^H(k_H)],
\]
where $T(k,D)$ is the combined commercial value defined in \eqref{eq:combinedrevenue}. Since the disagreement revenues are independent of acquisition, the platform maximizes combined commercial revenue. The smallest intellectual error attainable in each market is the error under full acquisition,
\[
 D_L(1)=\frac{\sigma^2}{n}+\frac{\nu_t^2}{nk_H}
 +\frac{\delta^2\nu_s^2}{\nu_s^2+\delta^2k_H}.
\]
By Lemma~\ref{lm:commercial}, combined commercial revenue attains its maximum over the feasible error interval $[D_L(1),\infty]$ at an endpoint. Both endpoints can be attained simultaneously in all markets through full acquisition or abstention. Consequently, allowing the platform to acquire different fractions from different creators cannot improve its profit relative to these two acquisition strategies.

To characterize the conditions under which acquisition is commercially feasible, substitute monopoly production into \eqref{eq:T}. For AI intellectual errors $D\geq\sigma^2$, the commercial surplus available after collective compensation is
\[
 T(k_H,D)-R^H(k_H)
 =\frac{he^{-h}-(1+c)e^{-(1+c)}}{1+D}.
\]
When $he^{-h}>(1+c)e^{-(1+c)}$, the platform can finance collective compensation even with an inferior AI technology. When the inequality is reversed, the platform requires a sufficiently accurate technology to generate the commercial surplus necessary for compensation. Whether such accuracy is commercially sufficient depends on the perfect-learning surplus $F_0$ and whether it is technologically attainable depends on the informativeness of the corpus.

\begin{proposition}[Production and acquisition under collective input rights]\label{prop:C}
Collective input rights induce monopoly production $k_i=k_H$ as a unique dominant strategy. Full acquisition or abstention maximizes platform profit, including under creator-specific acquisition. Full acquisition is strictly preferred to abstention if and only if
\[
 T(k_H,D_L(1))>R^H(k_H).
\]
For sufficiently small positive individual learning noise after the population limit, full acquisition is optimal if $F_0>0$, and abstention is optimal if $F_0\leq0$.
\end{proposition}

\hyperref[proof_prop:C]{The proof is in Appendix~\ref*{sec:proofs} on page~\pageref*{proof_prop:C}}.   Collective ownership can sustain substantial intellectual production even when the resulting corpus cannot be commercially acquired. The financing constraint arises because the platform must compensate creators for the commercial losses associated with both shared and individual learning. Acquiring a smaller portion of the corpus does not resolve this constraint: the reduction in required compensation is accompanied by a reduction in the commercial opportunities available to AI imitators.

When acquisition requires a sufficiently accurate technology, the financing threshold identifies a role for the size of the creator population and the efficiency of learning. Increasing the number of independent creators improves shared learning, while reducing style-learning noise improves individual learning. Both can make collective compensation commercially feasible without changing the quantity produced by each creator. Greater stylistic differentiation, by increasing the residual uncertainty about individual styles, can instead prevent acquisition.

In the population limit, the intellectual error attainable under collective ownership is
\[
 D_C=\frac{\delta^2\nu_s^2}{\nu_s^2+\delta^2k_H}
 \leq\frac{\nu_s^2}{k_H}.
\]
Thus, for sufficiently small positive style-learning noise, collective acquisition is commercially feasible whenever $F_0>0$. If $F_0\leq0$, improving the learning technology cannot make acquisition strictly profitable. The commercial financing constraint therefore persists even when intellectual works become arbitrarily informative.

\subsection{Output Rights}\label{sec:output}

A creator may be willing to contribute to the development of generative AI while wishing to retain control over the kinds of works it can produce. Voice performers, for example, may be willing to supply recordings for the development of synthetic speech technologies while objecting to the use of these technologies to reproduce their own voices. This distinction is reflected in SAG-AFTRA's agreements governing the acquisition of recordings for foundational voice models and the commercial use of individual digital replicas \citep{SAGAFTRAEthovox2024,SAGAFTRAAI2026}. To isolate the economic effects of restricting AI outputs, we consider an institution under which works remain freely available for training and creators can prevent the commercialization of AI-generated works that are sufficiently similar to their own. Specifically, a creator $j$ who produces a positive quantity of works is entitled to exclude any AI-generated work $(x,y)$ that lies within a normalized intellectual distance $\lambda$ of their work $(t+\alpha_j,\beta_j)$. An AI-generated work can therefore be commercialized only if
\begin{equation}
 \frac{\|x-t-\alpha_j\|^2+\|y-\beta_j\|^2}{d}
 \geq\lambda^2
 \qquad\text{for every }j\text{ with }k_j>0.
 \label{eq:outputconstraint}
\end{equation}
The protection requirement applies irrespective of the market in which the AI-generated work is commercialized, the identity of the creator whose style the imitator seeks to reproduce, or whether the protected work was used in training. The radius $\lambda$ measures the scope of output protection by determining how much differentiation in content and style an AI-generated work must exhibit relative to existing human works. We assume that protection is perfectly enforced and that creators cannot license the commercialization of otherwise prohibited works.

A platform can comply with output protection by using information about protected works to design responses that satisfy the protection requirement. Under the maintained output-rights specification, the platform acquires the entire corpus and chooses its response rule to minimize expected intellectual error subject to \eqref{eq:outputconstraint}. As $d\to\infty$, the normalized intellectual distances between learned responses and protected works concentrate around deterministic quantities that depend on the information acquired by the platform and the design of its response rule. The platform can therefore account for the protection requirement when designing its responses, without having to evaluate individual realizations of AI-generated works.

\paragraph{Permissible AI capabilities.}
Under output protection, the platform uses the information acquired during training to design responses that satisfy the protection requirement in \eqref{eq:outputconstraint}. Consider its response to an individual prompt $\xi_i$. The platform seeks to reproduce the consumer's ideal intellectual characteristics $z_i=(t,\beta_i)$, for which its posterior estimate is $\hat z_i=(\hat t,\hat\beta_i)$. In the high-dimensional limit, the posterior prediction residual is orthogonal to any bounded-normalized-norm modification chosen using the acquired signals (\hyperref[proof_prop:acqO]{proof of Proposition~\ref*{prop:acqO}}). The intellectual error of a response $w$ is therefore
\begin{equation}
 \operatorname{dist}(w,z_i)^2=D_{L,i}+\operatorname{dist}(w,\hat z_i)^2.\label{eq:posteriorgeometry}
\end{equation}
The additional intellectual error is the squared distance from the unconstrained response. The platform therefore seeks to produce a permissible response as close as possible to the estimated consumer ideal.

The same geometric property allows the platform to determine the distance of its response from protected works. Let $w_j=(t+\alpha_j,\beta_j)$ denote creator $j$'s work and $\hat w_j=(\hat t+\hat\alpha_j,\hat\beta_j)$ its posterior estimate, where
\[
 \hat\alpha_j
 =\frac{\sigma^2k_j}{\nu_t^2+\sigma^2k_j}
 (\bar X_j-\hat t).
\]
Let $V_j$ denote the limiting squared prediction error associated with $\hat w_j$. Although the platform does not observe the true location of $w_j$, it knows its limiting distance $\sqrt{V_j}$ from $\hat w_j$. Moreover, the prediction error is asymptotically orthogonal to the direction connecting $\hat w_j$ to any response $w$ chosen on the basis of the acquired information. The three points therefore form a right triangle in the dimensional limit. By Pythagoras, their distances satisfy
\[
 \operatorname{dist}(w,w_j)^2
 =
 \operatorname{dist}(w,\hat w_j)^2+V_j,
\]
where $\operatorname{dist}(\cdot,\cdot)$ denotes normalized intellectual distance in the dimensional limit. Output protection consequently requires the platform to maintain a distance of at least $\sqrt{(\lambda^2-V_j)_+}$ from the estimated work. Every protected work thus generates an effective exclusion sphere around its posterior estimate, and the platform's problem is to find the point closest to the estimated consumer ideal that lies outside the interior of every such sphere.

To solve this problem, let $g_j=\hat w_j-\hat z_i$ denote the vector connecting the estimated consumer ideal to the center of creator $j$'s exclusion sphere. The relative locations of these centers are characterized by the matrix $G$ of limiting normalized inner products,
\[
 G_{jl}=\lim_{d\to\infty}\frac{g_j^\top g_l}{d}.
\]
Its diagonal elements give the squared distances of the centers from the estimated consumer ideal, while its remaining elements characterize the relative orientations of these directions. Any modification of the response can be decomposed into a component in the space spanned by the vectors $g_j$ and a component orthogonal to that space. Let $\mathbf c$ denote the coefficients of the first component and $e$ the total normalized squared magnitude of the modification. The first component has squared magnitude $\mathbf c^\top G\mathbf c$, so feasibility requires $\mathbf c^\top G\mathbf c\leq e$. Any remaining magnitude can be allocated to the orthogonal component, increasing the squared distance from every exclusion center by the same amount. Expanding the squared distance between the modified response and $\hat w_j$ gives
\[
 \operatorname{dist}(w,\hat w_j)^2
 =e-2(G\mathbf c)_j+G_{jj}.
\]
Substituting this expression into the protection constraints, the platform's problem becomes
\begin{align}
 \min_{e\geq0,\mathbf c}\quad& e
 \notag\\
 \text{subject to}\quad&
 \mathbf c^\top G\mathbf c\leq e,
 \notag\\
 &e-2(G\mathbf c)_j+G_{jj}+V_j
 \geq\lambda^2
 \qquad\forall j:\ k_j>0.
 \label{eq:finiteoutput}
\end{align}
Since $G$ is positive semidefinite, the problem is convex. Its solution $e^*$ determines the additional intellectual error required for compliance with output protection, and the optimal permissible response attains intellectual error $D_{L,i}+e^*$. If only creator $j$'s protection constraint needs to be imposed, the solution has a particularly simple geometric characterization. The estimated consumer ideal is at distance $\sqrt{G_{jj}}$ from the center of an exclusion sphere of radius $\sqrt{(\lambda^2-V_j)_+}$. If the ideal lies inside the sphere, the platform can reach its boundary by moving directly away from the center. The resulting intellectual error is
\begin{equation}
 D_{L,i}+
 \left(
 \sqrt{(\lambda^2-V_j)_+}-\sqrt{G_{jj}}
 \right)_+^2.
 \label{eq:singleconstraint}
\end{equation}
This expression also gives the solution to \eqref{eq:finiteoutput} whenever a response attaining it satisfies the remaining protection constraints.

The formulation reveals two consequences of learning for compliance with output protection. First, reducing the prediction error $V_j$ expands the effective exclusion sphere around the estimated work. When $V_j\geq\lambda^2$, the remaining prediction uncertainty is sufficient to guarantee compliance with creator $j$'s protection constraint. As the platform learns the characteristics of the protected work more accurately, the effective exclusion radius approaches the statutory radius $\lambda$. Second, learning determines the relative locations of the estimated consumer ideal and the exclusion centers, and thereby the directions in which the platform can differentiate its response. In the single-constraint case, the distance $\sqrt{G_{jj}}$ determines how much differentiation is already present in the unconstrained response. With several binding constraints, the cost of compliance additionally depends on the relative orientations of the directions in which the platform must differentiate its response.

\paragraph{Optimal AI capabilities in the large population limit.} To characterize these effects more explicitly, consider the population limit in which aggregate shared precision $P$ diverges. The platform learns shared content $t$ arbitrarily accurately, and the intellectual error of the unconstrained individual response converges to
\[
 D_L(k_i)=\frac{\delta^2\nu_s^2}{\nu_s^2+\delta^2k_i}.
\]
The geometry of the exclusion spheres simplifies because, with uncertainty about shared content vanishing, the estimated individual characteristics of different creators become asymptotically orthogonal. Let $b(k_i)$ and $a(k_i)$ denote the limiting normalized magnitudes of the estimated individual content deviation and style of creator $i$. From the posterior distributions,
\begin{equation}
 b(k_i)^2=\frac{\sigma^4k_i}{\nu_t^2+\sigma^2k_i},
 \qquad
 a(k_i)^2=\delta^2-D_L(k_i).
 \label{eq:learnedcharacteristics}
\end{equation}
The platform can increase its distance from creator $i$ by modifying its content in the direction opposite to $\hat\alpha_i$. If $d_x$ denotes the normalized magnitude of this modification, the distance from the estimated content of creator $i$ is $b(k_i)+d_x$. By Pythagoras, the squared distance from the true content characteristic is $(b(k_i)+d_x)^2+\sigma^2-b(k_i)^2$, where the last two terms account for the remaining prediction error. The content modification is orthogonal to the individual content deviations of other creators, so the squared content distance from their works is $\sigma^2+d_x^2$.

Similarly, the platform can increase its distance from all other creators by modifying its style in the direction of $\hat\beta_i$. If $d_y$ denotes the normalized magnitude of this modification, the squared style distance from creator $i$ is $D_L(k_i)+d_y^2$. Since the modified style is orthogonal to the styles of other creators, its squared distance from any other creator's style is $\delta^2+(a(k_i)+d_y)^2$. These two directions suffice to characterize the optimal response in the population limit. As we establish in the proof, the normalized magnitude of the average of the estimated individual characteristics of other creators vanishes as their number grows. Modifications directed against particular other creators therefore cannot increase the minimum distance from all their works by a positive amount in the population limit.

Adding the squared content and style distances, the response-design problem reduces to
\begin{align}
 \min_{d_x,d_y\geq0}\quad&
 D_L(k_i)+d_x^2+d_y^2
 \notag\\
 \text{subject to}\quad&
 (b(k_i)+d_x)^2+\sigma^2-b(k_i)^2
 +D_L(k_i)+d_y^2\geq\lambda^2,
 \notag\\
 &
 \sigma^2+d_x^2+\delta^2+(a(k_i)+d_y)^2
 \geq\lambda^2.
 \label{eq:reducedresponse}
\end{align}
The first constraint protects creator $i$, while the second protects the remaining population of creators. To solve the problem, consider a candidate intellectual error $D\geq D_L(k_i)$. Substituting $d_x^2+d_y^2=D-D_L(k_i)$ into the protection constraints gives lower bounds on the magnitudes of the two modifications. The candidate error is attainable if the sum of the squares of these lower bounds does not exceed the available modification error $D-D_L(k_i)$. Minimizing over the attainable values of $D$ yields the following characterization.

\begin{proposition}[Permissible AI capabilities]\label{prop:acqO}
Under full acquisition and universal output protection, as $n\to\infty$ with $P\to\infty$, the intellectual error $D_O(k_i,\lambda)$ of the optimal permissible individual response, for $k_i>0$, is the smallest $D\geq D_L(k_i)$ satisfying
\begin{equation}
 \frac{(\lambda^2-\sigma^2-D)_+^2}{4b(k_i)^2}
 +
 \frac{(\lambda^2-\sigma^2-D-2a(k_i)^2)_+^2}
 {4a(k_i)^2}
 \leq D-D_L(k_i).
 \label{eq:outputerror}
\end{equation}
When a denominator vanishes, the corresponding numerator must vanish and the corresponding term is taken to be zero. The intellectual error $D_O(k_i,\lambda)$ is weakly increasing in $\lambda$ and weakly decreasing in $k_i$.

When the solution obtained by imposing only creator $i$'s protection constraint satisfies the remaining protection constraints, the optimal permissible intellectual error is
\begin{equation}
 D_O(k_i,\lambda)
 =
 D_L(k_i)+
 \left(
 \sqrt{\left(\lambda^2-\sigma^2-D_L(k_i)+b(k_i)^2\right)_+}
 -b(k_i)
 \right)_+^2.
 \label{eq:outputerrorlocal}
\end{equation}
\end{proposition}

\hyperref[proof_prop:acqO]{The proof is in Appendix~\ref*{sec:proofs} on page~\pageref*{proof_prop:acqO}}.   A larger catalog reduces the unconstrained prediction error $D_L(k_i)$ and increases the magnitudes $b(k_i)$ and $a(k_i)$ of the learned individual characteristics. The latter two effects allow the platform to achieve greater differentiation from protected works for a given magnitude of modification. Information about protected works is consequently valuable to the platform both for reproducing the characteristics desired by consumers and for identifying directions of differentiation that facilitate compliance with output protection. This informational return to production persists even when the platform is legally required to maintain intellectual distance from human works.

With both shared and individual characteristics learned perfectly (including the content deviation of the protected work), $D_L(k_i)=0$ and $b(k_i)=\sigma$. Provided that the protection constraints of other creators are satisfied, the intellectual error reduces to $(\lambda-\sigma)_+^2$. The consumer's ideal lies at distance $\sigma$ from the protected work, and the platform can comply with protection by extending the line connecting the protected work to the consumer's ideal until it reaches the boundary of the exclusion sphere.
\paragraph{Human production.}
We now examine how output protection affects the incentives to produce intellectual works. Under unrestricted imitation, creators anticipate that expanding their catalogs improves the accuracy of competing AI products, reducing the commercial value of their existing works. Output protection can alleviate this disincentive by preserving an intellectual advantage for human works. Proposition~\ref{prop:acqO} nevertheless implies that additional production continues to improve the capabilities of permissible AI, since it provides the platform with information that facilitates both learning and compliance with the protection requirement. A creator choosing its production quantity must therefore account for the direct commercial return to additional capacity and the effect of the information contained in additional works on the capabilities of its competitors. Since individual responses minimize intellectual error relative to local consumers' ideal characteristics over the set of permissible responses, consumers weakly prefer them to any permissible generic response offered at the same price. The creator's limiting production problem against the optimal permissible AI response is consequently
\begin{equation}
 \max_{k_i\in[0,1]}
 \left\{
 R(k_i,D_O(k_i,\lambda))-ck_i
 \right\}.
 \label{eq:outputproductionproblem}
\end{equation}
The production objective is continuous, including at zero since $0\leq R(k_i,D)\leq R^H(k_i)\to0$, and attains a maximum. Every positive optimum satisfies $k_O\leq k(D_O(k_O,\lambda))\leq k_H$. Otherwise, reducing production to the fixed-error optimum in Proposition~\ref{prop:bestk} would strictly increase profit at given AI capabilities and would additionally weakly increase the intellectual error of the competing technology.

The minimum scope of output protection required to sustain positive production depends on the intellectual advantage that a creator can preserve when producing an arbitrarily small catalog. As $k_i\downarrow0$, the platform's individual style prediction error approaches $\delta^2$, and the magnitudes of its estimates of individual content and style vanish. In \eqref{eq:outputerror}, $\max\{D_L(k_i),\lambda^2-\sigma^2\}$ is feasible, while the vanishing denominator of the first term requires $\liminf_{k_i\downarrow0}D_O(k_i,\lambda)\geq\lambda^2-\sigma^2$. Together with $D_O\geq D_L$, this gives
\[
 \lim_{k_i\downarrow0}D_O(k_i,\lambda)
 =\max\{\delta^2,\lambda^2-\sigma^2\}.
\]
Since production costs exceed the AI access price, positive production can generate profits only if human works retain an intellectual advantage over AI. If even an arbitrarily small catalog fails to preserve such an advantage, increasing production cannot restore profitability, since additional information weakly improves the accuracy of permissible responses. If an intellectual advantage can be preserved as production vanishes, the creator can sustain a price premium sufficient to cover its production costs by producing a sufficiently scarce catalog. Hence the limiting production problem \eqref{eq:outputproductionproblem} admits a positive optimal production quantity if and only if
\begin{equation}
 \max\{\delta^2,\lambda^2-\sigma^2\}>\sigma^2.
 \label{eq:outputthreshold}
\end{equation}
Every positive optimum supports an approximate symmetric production equilibrium in the population limit (\hyperref[proof_prop:acqO]{proof in the appendix}).

When individual styles are sufficiently distinctive, creators can preserve an intellectual advantage by limiting the quantity of information available to the platform. As stylistic differentiation falls, even generic AI with accurate shared content can become intellectually superior to human production. Output protection can sustain positive limiting production in this region by requiring the platform to introduce additional intellectual error into its responses. The protection radius must be sufficiently large to preserve an intellectual advantage even when the platform can learn shared content perfectly from other creators. Failure of \eqref{eq:outputthreshold} rules out symmetric equilibria with positive limiting individual production. Production quantities may still remain positive at each finite population size and sustain learning through the aggregate supply of information.

Output protection may also strengthen production incentives when stylistic differentiation is already sufficient to sustain positive production. Consider $\delta^2>\sigma^2$, and let $k_U$ and $D_U=D_L(k_U)$ denote production and AI intellectual error under unrestricted imitation. Protection leaves this allocation unchanged whenever $\lambda^2\leq2\sigma^2$. Indeed, catalogs that would sustain an intellectual advantage under unrestricted imitation remain unaffected by protection, while catalogs that would allow the platform to attain superior intellectual accuracy cannot become profitable under protection of this scope. At the unrestricted production quantity, the protection constraint begins to bind when $\lambda^2=\sigma^2+D_U$. Larger catalogs may already benefit from protection at this radius because the unconstrained intellectual error associated with them is smaller. The availability of protection can consequently make expanding production profitable before it affects the capabilities of the AI technology that would emerge under unrestricted imitation.

To understand how protection affects marginal production incentives, consider a protection radius for which the local protection constraint binds by a small amount. Expanding the solution in \eqref{eq:outputerrorlocal} gives
\[
 D_O(k_i,\lambda)
 =
 D_L(k_i)
 +\frac{(\lambda^2-\sigma^2-D_L(k_i))^2}{4b(k_i)^2}
 +o\left((\lambda^2-\sigma^2-D_L(k_i))^2\right).
\]
The additional intellectual error required to satisfy protection is initially of second order in the extent to which the constraint binds. Its effect on the marginal commercial loss attributable to additional production is of first order, since increasing production reduces $D_L(k_i)$ and thereby tightens the protection constraint. Consequently, when protection begins to bind at $k_U$, the marginal return to production increases while the direct effect of protection on intellectual accuracy remains small. The resulting expansion of the catalog can provide sufficient additional information for the platform to attain greater intellectual accuracy while complying with a more extensive protection requirement.

\begin{proposition}[Complementarity between protection and learning]\label{prop:outputcomplementarity}
Suppose $\delta^2>\sigma^2$. There exist protection radii $\lambda>0$ for which an optimal limiting production quantity $k_O$ and the associated permissible AI intellectual error satisfy
\[
 k_O>k_U,
 \qquad
 D_O(k_O,\lambda)<D_U.
\]
\end{proposition}

\hyperref[proof_prop:outputcomplementarity]{The proof is in Appendix~\ref*{sec:proofs} on page~\pageref*{proof_prop:outputcomplementarity}}.   Under unrestricted imitation, the adverse commercial consequences of supplying information induce creators to restrict production, thereby depriving the platform of information that could improve its capabilities. Output protection can partially alleviate this disincentive by limiting the commercial consequences of learning. The resulting expansion of human catalogs improves the platform's ability to reproduce the characteristics desired by consumers and to satisfy the protection requirement. The informational benefits of the additional works can exceed the direct intellectual cost of compliance. With sufficiently extensive protection, the intellectual error required of any permissible response becomes arbitrarily large, and optimal production approaches its monopoly level $k_H$. The regulator must therefore account for the effect of protection on the supply of information as well as its direct effect on AI capabilities. The scope for addressing underinvestment through output protection remains limited by the commercial opportunities through which creators recover their production costs: since creators receive no compensation for the informational value of their works, sustaining production requires preserving an intellectual advantage over AI.

\section{Optimal Regulation}\label{sec:welfare}

Social welfare is the total gross surplus generated by consumption less the resource cost of production. A consumer with valuation $v$ and sensitivity to intellectual error $\theta$ derives gross surplus $v-\theta D_j$ from consuming a work of intellectual error $D_j$. At price $p_j$, consumers who prefer this work purchase it whenever $v\geq p_j+\theta D_j$. Conditional on $\theta$, integrating gross surplus over the valuations of purchasing consumers gives
\begin{equation}
 \int_{p_j+\theta D_j}^{\infty}
 (v-\theta D_j)e^{-v}\,dv
 =(1+p_j)e^{-(p_j+\theta D_j)}.
\end{equation}
Since $e^{-(p_j+\theta D_j)}$ is also the probability of purchase, each sale generates an expected gross surplus of $1+p_j$. This property of the exponential distribution allows us to derive aggregate consumption surplus directly from equilibrium prices and sales. Recall that, for a given investment in human production $k$ and AI intellectual error $D$, the product-market equilibrium determines the human price $p^*(k,D)$ and the quantities of human and AI works consumed, $s_H(k,D)$ and $s_A(k,D)$. Since the AI access price is $h$, the total gross surplus generated by consumption is
\[
 [1+p^*(k,D)]s_H(k,D)+(1+h)s_A(k,D).
\]
Investment in a catalog of size $k$ incurs a resource cost $ck$, irrespective of how many works are sold or acquired for training. AI production entails no additional resource cost. Deducting production costs from aggregate consumption surplus gives equilibrium welfare per market,
\begin{equation}
 W(k,D)=[1+p^*(k,D)]s_H(k,D)+(1+h)s_A(k,D)-ck.
 \label{eq:W}
\end{equation}

The welfare function captures two effects of investment in human catalogs. At given AI capabilities, additional investment expands the supply of human works, affects equilibrium pricing and the allocation of consumers between the two products, and incurs a resource cost. The informational return to investment arises from the improvement in AI capabilities that additional works enable. For production quantities up to the monopoly quantity $k_H$, the \hyperref[proof_thm:CI]{proof of Theorem~\ref*{thm:CI}} establishes that improvements in AI accuracy increase equilibrium welfare ($W_D<0$). When AI is at least as accurate as human production ($D\leq\sigma^2$), the direct effect of additional investment is negative ($W_k<0$): expanding human capacity incurs production costs and can displace consumption of superior AI. The social value of sustaining investment in this region consequently depends on whether the improvement in learning compensates for its negative direct effect on welfare. We denote equilibrium welfare under individual input rights, collective input rights and optimal output protection by $W_I$, $W_C$ and $W_O$, respectively.

\paragraph{Welfare under individual input rights.}
Individual input rights sustain investment in catalogs to the extent that stylistic differentiation allows creators to retain valuable commercial opportunities against generic AI. At limited stylistic differentiation ($\delta^2\leq\sigma^2$), investment per creator vanishes and consumers obtain works of human-level accuracy at the AI access price $h$. The reduction in human production saves resources, while the lower price expands consumption. At greater stylistic differentiation, creators can sustain a price premium against generic AI and consequently invest in larger catalogs. Whether the information generated by this investment improves AI capabilities depends on the commercial feasibility of individual compensation. From Propositions~\ref{prop:prodI} and~\ref{prop:financeI}, equilibrium welfare under individual input rights is
\begin{equation}
 W_I=
 \begin{cases}
 W(0,\sigma^2),&\delta^2\leq\sigma^2,\\
 W(k_I,D_I),&\sigma^2<\delta^2<\bar\delta_I^2,\\
 W(k_I,\delta^2),&\delta^2>\bar\delta_I^2,
 \end{cases}
 \label{eq:welfareI}
\end{equation}
where $\bar\delta_I^2$ is the individual-learning financing threshold and $D_I=D_L(k_I)$ is the intellectual error under full acquisition. Below the financing threshold, individual compensation enables the platform to exploit the information contained in individual catalogs, improving the intellectual quality of consumption and intensifying product-market competition. Above the threshold, increasing stylistic differentiation raises investment and human prices while reducing demand for generic AI. Welfare in this latter region decreases towards monopoly welfare $W(k_H,\infty)$. For every finite degree of differentiation, individual input rights nevertheless yield strictly higher welfare than monopoly, owing to the additional consumption opportunities supplied by AI and the reduction in production costs.

\paragraph{Welfare under collective input rights.}
Collective input rights preserve monopoly investment incentives by allowing creators to withhold the entire corpus from training. When collective compensation is commercially feasible, the resulting larger catalogs enable more accurate learning, improving the intellectual quality of consumption and putting downward pressure on human prices. When compensation is commercially infeasible, consumers face monopoly prices and have no access to AI. From Proposition~\ref{prop:C}, for sufficiently small positive individual learning noise, equilibrium welfare under collective input rights is
\begin{equation}
 W_C=
 \begin{cases}
 W(k_H,D_C),&F_0>0,\\
 W(k_H,\infty),&F_0\leq0,
 \end{cases}
 \label{eq:welfareC}
\end{equation}
where $D_C=D_L(k_H)$ is the intellectual error under collective acquisition. To assess the social value of the additional investment induced by collective ownership, suppose that the consumption benefits of learning perfectly from a monopoly-size corpus justify its resource cost relative to the allocation attained under individual ownership at limited stylistic differentiation,
\begin{equation}
 W(k_H,0)>W(0,\sigma^2).
 \label{eq:Bcondition}
\end{equation}
Under this condition, collective rights yield higher welfare at $\delta^2\leq\sigma^2$ whenever collective compensation is feasible and learning is sufficiently accurate. At greater stylistic differentiation, individual ownership also sustains positive investment. When both institutions enable individual learning, their welfare difference can be decomposed as
\begin{align}
 W_C-W_I={}&
 [W(k_I,D_C)-W(k_I,D_I)]
 \nonumber\\
 &+[W(k_H,D_C)-W(k_I,D_C)].
 \label{eq:collectivewelfare}
\end{align}
The first difference measures the welfare benefit of improving AI capabilities through the additional investment induced by collective ownership. The second measures the direct welfare effect of this additional production at given AI capabilities and is negative when $D_C\leq\sigma^2$. For individual investment bounded away from zero, the improvement in AI accuracy per additional work vanishes as learning becomes more accurate, while the direct welfare cost remains positive. For sufficiently small positive learning noise, the proof establishes a unique welfare threshold $\delta_C^2>\sigma^2$ separating economies in which the additional learning benefits of collective investment justify its costs from those in which individual investment already supplies sufficient information. When collective compensation is commercially infeasible, individual rights yield higher welfare because they permit shared learning and improve upon the monopoly allocation.

\paragraph{Welfare under output rights.}
By choosing the protection radius $\lambda$, the regulator influences the intellectual advantage of human works, the prices creators can charge and consequently their investment in catalogs. Stronger protection can improve the information available for learning by inducing greater investment, while imposing restrictions on the AI capabilities that consumers can access. Let $k_O(\lambda)$ and $D_O(\lambda)=D_O(k_O(\lambda),\lambda)$ denote an optimal limiting production quantity and its permissible AI intellectual error under protection radius $\lambda$. Since creators must recover their investment costs through sales, positive production requires an intellectual advantage over AI ($D_O>\sigma^2$). Using the welfare properties established above,
\begin{equation}
 W(k_O,D_O)<W(k_O,\sigma^2)
 =W(0,\sigma^2)-ck_O.
 \label{eq:welfareboundO}
\end{equation}
At equal intellectual accuracy, additional human production replaces AI consumption at the same price without expanding aggregate demand. Welfare under output protection is consequently bounded above by $W(0,\sigma^2)$. At limited stylistic differentiation, unrestricted imitation attains this bound along the sparse-corpus equilibrium branch. Welfare under optimal output protection is therefore
\begin{equation}
 W_O=
 \begin{cases}
 W(0,\sigma^2),&\delta^2\leq\sigma^2,\\[3pt]
 \displaystyle\sup_{\lambda\geq0}
 W(k_O(\lambda),D_O(\lambda)),&\delta^2>\sigma^2,
 \end{cases}
 \label{eq:welfareO}
\end{equation}
where the supremum is taken over protection radii and their positive limiting optimal-production allocations characterized in Section~\ref{sec:output}. For zero limiting production we use exact symmetric equilibrium sequences, including the unrestricted-imitation branch of Proposition~\ref{prop:unrestricted}. As learning becomes more accurate, smaller catalogs suffice to develop AI capabilities of human-level accuracy. The regulator can consequently reduce both the resources devoted to producing information and the intellectual advantage that creators must retain to finance this investment. As established in the proof, welfare under optimal output protection approaches its upper bound uniformly in stylistic differentiation,
\begin{equation}
 \lim_{\nu_s^2\downarrow0}W_O=W(0,\sigma^2).
 \label{eq:welfareOlimit}
\end{equation}
Individual input rights yield higher welfare at $\sigma^2<\delta^2<\bar\delta_I^2$, since compensation permits investment to be sustained without requiring AI to remain intellectually inferior. Above the financing threshold, individual input rights prevent individual learning and yield welfare strictly below $W(0,\sigma^2)$. For sufficiently accurate learning, output protection consequently yields higher welfare.

We characterize the institutional ranking under condition~\eqref{eq:Bcondition}, taking the population limit before the limit of vanishing individual learning noise $\nu_s^2$ and excluding acquisition indifference at $\bar\delta_I^2$.\footnote{Both financing environments are compatible with condition~\eqref{eq:Bcondition}. For example, with $\sigma^2=1$ and $c=0.6$, monopoly production is $k_H\approx0.101$ and monopoly revenue is approximately $0.162$. At $h=0.5$, the pricing equations give $T(k_H,0)\approx0.291$ and $W(k_H,0)\approx0.845>W(0,\sigma^2)\approx0.455$, so $F_0>0$. At $h=0.1$, $T(k_H,0)\leq h<R^H(k_H)$, so $F_0<0$, while $W(k_H,0)\geq(1+h)e^{-h-h/\sigma^2}-ck_H>W(0,\sigma^2)$. Thus both strict financing cases arise under the maintained restrictions.}

\begin{theorem}[Optimal intellectual property rights]\label{thm:CI}\label{thm:IO}
Suppose condition~\eqref{eq:Bcondition} holds. For sufficiently small positive individual learning noise $\nu_s^2$ after the population limit, and away from acquisition indifference at $\bar\delta_I^2$, the welfare ranking is as follows.
\begin{enumerate}[(i)]
 \item When collective compensation is commercially feasible ($F_0>0$), the unique welfare threshold $\delta_C^2>\sigma^2$ separates the regions
 \[
 \begin{cases}
 W_C>W_I=W_O,&\delta^2\leq\sigma^2,\\
 W_C>W_I>W_O,&\sigma^2<\delta^2<\delta_C^2,\\
 W_C=W_I>W_O,&\delta^2=\delta_C^2,\\
 W_I>W_C>W_O,&\delta^2>\delta_C^2.
 \end{cases}
 \]
 Moreover, $\delta_C^2\to\sigma^2$ as $\nu_s^2\downarrow0$.

 \item When collective compensation is commercially infeasible ($F_0\leq0$), the individual-learning financing threshold $\bar\delta_I^2$ separates the regions
 \[
 \begin{cases}
 W_I=W_O>W_C,&\delta^2\leq\sigma^2,\\
 W_I>W_O>W_C,&\sigma^2<\delta^2<\bar\delta_I^2,\\
 W_O>W_I>W_C,&\delta^2>\bar\delta_I^2.
 \end{cases}
 \]
\end{enumerate}
\end{theorem}

\hyperref[proof_thm:CI]{The proof is in Appendix~\ref*{sec:proofs} on page~\pageref*{proof_thm:CI}}.    Collective ownership has a welfare advantage when the information produced by individual creators is highly substitutable. Individual creators then have little bargaining power over the use of their works for training, since the platform can learn much of the information they contain from other catalogs. The resulting contraction of investment benefits consumers through lower prices and reduces the resource cost of production. Indeed, relative to monopoly, the welfare gain from supplying consumption entirely through AI at human-level accuracy is
\[
 \frac{W(0,\sigma^2)}{W(k_H,\infty)}
 =\frac{(1+h)e^{1+c-h}}{2}>1.
\]
The cost advantage of AI production allows a larger population of consumers to obtain works of the same intellectual accuracy. Collective ownership can improve on this allocation by sustaining investment in individually informative catalogs. Its welfare advantage comes from the possibility of combining the investment incentives associated with monopoly with the consumption opportunities associated with accurate and inexpensive AI. Condition~\eqref{eq:Bcondition} ensures that these additional consumption benefits are sufficiently large to justify the investment.

The value of preserving monopoly investment incentives decreases with the informational productivity of human works. To see this, consider the improvement in AI accuracy per additional work induced by collective ownership. When both institutions enable individual learning, the learning technology implies
\[
 \frac{D_I-D_C}{k_H-k_I}
 =\frac{\delta^4\nu_s^2}
 {(\nu_s^2+\delta^2k_I)(\nu_s^2+\delta^2k_H)}.
\]
For positive $k_I$ bounded away from zero, the expression converges to zero as learning noise vanishes. The additional investment induced by collective ownership consequently has little effect on consumer demand through learning, while its resource cost remains positive. Near the production threshold $\delta^2=\sigma^2$, however, individual investment can be sufficiently small that the additional information produced under collective ownership substantially improves AI capabilities.

The welfare threshold $\delta_C^2$ is therefore determined by the amount of individual investment relative to the informational requirements of learning. To characterize this relationship, consider the region where $k_I/\nu_s^2$ converges to a finite positive ratio $u$ as learning noise vanishes. Individual production converges to zero and differentiation approaches $\sigma^2$ from above. The learning error under individual ownership then approaches $\sigma^2/(1+\sigma^2u)$, while collective ownership sustains the monopoly quantity and enables perfect learning. The limiting welfare-indifference ratio $u^*$ solves
\[
 W\left(0,\frac{\sigma^2}{1+\sigma^2u^*}\right)
 =W(k_H,0).
\]
As $u^*$ increases, the left-hand side increases strictly from $W(0,\sigma^2)$ to $W(0,0)$. Since $W(k_H,0)<W(0,0)$, condition~\eqref{eq:Bcondition} ensures a unique positive solution. The ratio $u^*$ measures the investment relative to learning noise required for individual ownership to generate consumption benefits comparable to those attained under collective ownership. Substituting this ratio into the equilibrium production quantity under individual rights yields
\[
 \delta_C^2
 =\sigma^2+
 \frac{(c-h)(1+\sigma^2)}
 {\log(k_H/(\nu_s^2u^*))+o(1)}.
\]
Improvements in the learning technology thus reduce the range of economies in which preserving monopoly investment incentives is socially desirable. The additional interval of stylistic differentiation over which collective ownership dominates individual ownership contracts towards the production threshold. Collective ownership retains its welfare advantage throughout the region where individual rights fail to sustain positive investment per creator.

The commercial feasibility of compensation depends on the distribution of the benefits from learning between consumers and the platform. At a given production quantity, learning is welfare-improving whenever it reduces intellectual error. Its commercial return depends on whether the additional access revenue covers the reduction in human sales revenue for which creators demand compensation. In particular, a low access price can generate substantial consumer surplus while leaving the platform with insufficient revenue to finance collective compensation. The commercial financing condition $F_0>0$ and the welfare condition~\eqref{eq:Bcondition} therefore impose economically distinct restrictions. The former concerns whether learning can be financed, while the latter concerns whether the investment needed for learning is socially valuable. Individual ownership mitigates the financing problem because creators cannot individually prevent the acquisition of shared information. Informational substitutability thus has two welfare consequences: it weakens investment incentives and reduces the compensation that the platform must pay to develop its capabilities.

Output protection becomes valuable when the information produced by individual creators is sufficiently distinctive that compensation prevents individual learning. The regulator can then use protection to preserve the commercial value of human works to the extent necessary to sustain investment, while allowing the platform to acquire their information. Consider a protection radius $\lambda^2=2\sigma^2+\varepsilon$, for $\varepsilon>0$. For sufficiently small individual learning noise, permissible AI capabilities satisfy $\sigma^2<D_O\leq\sigma^2+\varepsilon$. Since investment under output protection cannot exceed the quantity that would maximize creator profits holding AI capabilities fixed, Proposition~\ref{prop:bestk} gives
\[
 k_O\leq k_H
 \exp\left(-\frac{(c-h)(1+\sigma^2)}{\varepsilon}\right).
\]
The regulator can therefore sustain increasingly small investments as learning becomes more accurate, reducing both the resource cost of producing information and the restrictions on the technology available to consumers. The scope for economizing on investment explains why output rights can outperform individual input rights when the latter preserve profitable human markets at the expense of individual learning. The welfare bound in \eqref{eq:welfareboundO} also identifies the limitation of output protection as an instrument for financing learning: creators must retain an intellectual advantage over the technology their investment helps develop.

The institutional ranking concerns alternative assignments of input and output rights. Under the same compensation and response-design rules, adding output protection to collective input rights cannot improve upon collective ownership: collective compensation already sustains monopoly investment, and the endpoint property of commercial revenue implies that the additional restrictions cannot make acquisition profitable when unrestricted collective acquisition is unprofitable. When unrestricted collective acquisition is profitable, it attains the lowest feasible error at that investment quantity.

\section{Conclusion}\label{sec:conclusion}

This paper develops an economic framework for understanding how generative AI changes the value of intellectual property rights. Our central premise is that intellectual works are both consumption goods and observations of productive characteristics. Through learning, these characteristics become available to competing producers, including for the production of works that have yet to be created. Intellectual property rights consequently govern the acquisition and deployment of productive capabilities and the commercial returns to developing them. An important implication is that the statistical contribution of a work to learning, the commercial value of the capabilities it enables, its contribution to social welfare and the compensation its owner can obtain for permitting training are distinct economic quantities. Their relationship depends on the distribution of productive information across creators and the demand for the characteristics that AI learns to reproduce.

Our methodological contribution is to integrate a statistical model of learning into an economic model of competition, contracting and investment. By representing generative AI as a corpus-dependent response rule, we derive the characteristics of competing products from the quantity and composition of the information acquired by the platform. This allows us to distinguish substitutability in learning from substitutability in consumption. Creators whose works appeal to entirely different audiences can undermine one another's bargaining power because their works supply substitutable information. The commercial value of exclusion rights can thus be derived from the capabilities that remain attainable following refusal and the product-market competition these capabilities generate. The framework also provides a common mathematical representation of input and output rights, through their respective effects on the information available for learning and the set of permissible responses.

Our principal economic finding is that learning can endogenously undermine its own informational foundations. When productive information is highly substitutable across creators, individual ownership provides little protection against the competitive consequences of learning. The resulting contraction of investment can make information sufficiently scarce to limit the capabilities of AI itself. This establishes an economic rationale for collective licensing independently of transaction costs: coordinating ownership of informationally substitutable works can sustain the production of information that decentralized ownership fails to support. The additional bargaining power associated with collective ownership can, however, make the acquisition of this information commercially infeasible. Output protection can also sustain investment by preserving the commercial value of human works. Indeed, we establish that restrictions on imitation can induce sufficient additional production to improve the intellectual accuracy of the AI works available to consumers. Intellectual property protection can therefore facilitate the development of the technology that makes such protection necessary.

Within the institutional comparison, the welfare analysis establishes that the desirability of protecting intellectual production depends fundamentally on its informational productivity. As learning becomes more efficient, the quantity of human production required to develop accurate AI decreases, reducing the social value of preserving existing investment levels. When collective compensation is commercially feasible, collective input rights are optimal at limited stylistic differentiation, while individual input rights become optimal when decentralized investment supplies sufficient information. When collective compensation is infeasible, individual rights can still support learning through the availability of informational substitutes. Output protection becomes preferable when compensation for learning individual characteristics also exceeds its commercial returns. These findings suggest that intellectual property regulation should be sensitive to the informational structure of the activities being regulated, the capabilities of the learning technology and the commercial conditions under which it is deployed. In particular, technological improvements can change the relative desirability of alternative rights regimes even when consumer preferences and the costs of human production remain unchanged.

The welfare analysis is conditional on the price at which AI is made available. Generative AI has applications across a wide range of economic activities, of which competition with creators of intellectual works constitutes only one. As the supplementary analysis illustrates, unrestricted monopoly pricing can alleviate the commercial constraints on financing compensation, with accompanying consequences for consumer welfare.

Direct procurement, advance financing and alternative contracting arrangements provide additional instruments for sustaining the supply of productive information and may improve upon the institutional allocations characterized here. Extending the framework from investment in works revealing existing productive characteristics to the discovery of new characteristics would allow us to investigate how intellectual property rights affect the accumulation of productive knowledge and the long-run development of generative AI.

\clearpage
\appendix
\section{Proofs}\label{sec:proofs}

\paragraph*{\textbf{Proof of Proposition~\ref{prop:learning}.}}\label{proof_prop:learning}

For $\rho_i k_i>0$, integrating out $\alpha_i$ in \eqref{eq:signals} gives independent conditional observations
\[
\bar X_i\mid t\sim\N\left(t,\left(\sigma^2+\frac{\nu_t^2}{\rho_i k_i}\right)I_d\right).
\]
Applying the Gaussian updating formula in \citet[eq.~(3.12)]{Gelmanetal2013} sequentially to these observations, with zero prior precision under the diffuse prior, gives posterior mean $\hat t$ and covariance $I_d/P$ as stated in the proposition. For individual style, applying the same formula to the prior $\beta_i\sim\N(0,\delta^2 I_d)$ and the conditional signal distribution in \eqref{eq:signals} gives the stated posterior mean $\hat\beta_i$ and posterior covariance. If $\delta^2=0$, style is known to be zero; if $\rho_i k_i=0$, the posterior equals the prior. Since the posterior mean minimizes expected squared error, the optimal responses are $(\hat t,0)$ and $(\hat t,\hat\beta_i)$.

\paragraph*{\textbf{Proof of Proposition~\ref{prop:consumer}.}}\label{proof_prop:consumer}

For $D_1<D_2$, substituting \eqref{eq:theta_star} into \eqref{eq:q1&q2} gives the stated demand functions. At equal intellectual errors, comparing net utilities establishes the allocation by price, with human priority at equal prices.
\qed

\paragraph*{\textbf{Proof of Proposition~\ref{prop:monopoly}.}}\label{proof_prop:monopoly}

The sign of the revenue derivative in \eqref{eq:monopriceFOC}, together with the capacity-clearing price in \eqref{eq:m}, establishes that the solution to \eqref{eq:monopricing} is $p_H(k)=\max\{1,m(k)\}$. From \eqref{eq:monorev_piecewise}, profit strictly decreases for $k>e^{-1}/(1+\sigma^2)$. Within the positive capacity-constrained region, differentiating \eqref{eq:monoproductionFOC} gives the second derivative of profit, $m'(k)=-1/k<0$. Since $c>0$, the stationary quantity in \eqref{eq:monocapacity} lies strictly within this region. Substituting this quantity into \eqref{eq:m} gives $p_H=1+c$. The resulting profit is $(p_H-c)k_H=k_H>0$, which also rules out zero production. Hence $k_H$ is the unique global maximizer of \eqref{eq:monoproduction}. \qed

\paragraph*{\textbf{Proof of Proposition~\ref{prop:premium}.}}
\label{proof_prop:premium}

\textit{(i) Human quality advantage.}
The signs of the revenue derivatives in
\eqref{eq:premiumprice_derivative}, together with continuity
of demand at $p=h$, establish that unconstrained revenue
strictly increases up to $p_0$ in \eqref{eq:premium_p0}
and strictly decreases thereafter. Combining the monopoly
clearing price in \eqref{eq:m} and the premium clearing
price in \eqref{eq:premiumclearingprice}, the candidate
capacity-clearing price is
\[
 m(k)-\frac{1+\sigma^2}{1+D}(m(k)-h)_+.
\]
If this expression is negative, capacity exceeds demand
at every nonnegative price. Revenue strictly increases
with price whenever capacity binds. Consequently, if the
capacity-clearing price exceeds $p_0$, revenue increases
up to the clearing price and strictly decreases thereafter.
Otherwise, capacity does not constrain sales at $p_0$,
and the unconstrained optimum remains optimal. Taking the
maximum of the unconstrained optimal price and the
candidate capacity-clearing price establishes part (i).

\phantomsection\label{proof:prop:discount}
\textit{(ii) AI quality advantage.}
To establish uniqueness of the unconstrained optimal price,
divide the AI demand in \eqref{eq:discountdemandA} by human
demand in \eqref{eq:discountdemandH} and simplify:
\[
 \frac{q_A(p,D)}{q_H(p,D)}
 =
 \frac{1+\sigma^2}{1+D}
 \frac{1}{
 \exp\left[
 \dfrac{(1+\sigma^2)(h-p)}{\sigma^2-D}
 \right]-1}.
\]
The denominator strictly decreases with $p$ and approaches
zero as $p\uparrow h$. Hence the ratio strictly increases
with price and diverges at $h$. From
\eqref{eq:discountdemand_derivative}, the derivative of
unconstrained revenue is
\[
 \frac{\partial}{\partial p}[pq_H(p,D)]
 =q_H(p,D)\left[
 1-p\left(1+\frac{1+D}{\sigma^2-D}
 \frac{q_A(p,D)}{q_H(p,D)}\right)
 \right].
\]
The expression in brackets strictly decreases from one
at $p=0$ to minus infinity as $p\uparrow h$. It therefore
has a unique zero $p_0\in(0,h)$, at which unconstrained
revenue attains its global maximum. Rearranging
\eqref{eq:discountpriceFOC} gives the expression for $p_0$
in part (ii). Since the demand ratio is strictly positive,
$p_0<1$, establishing that $p_0\in(0,\min\{1,h\})$. If $q_H(p_0,D)\leq k$, the unconstrained optimum is feasible
and remains optimal. Otherwise, since human demand is
continuous and strictly decreasing on $[0,h)$ by
\eqref{eq:discountdemand_derivative} and approaches zero
as $p\uparrow h$, there exists a unique capacity-clearing
price in $(p_0,h)$. Revenue strictly increases up to this
price because capacity binds and strictly decreases
thereafter because capacity is slack and the price exceeds
the unconstrained revenue-maximizing price $p_0$.
Prices at or above $h$ yield zero human revenue and
are therefore suboptimal. This establishes part (ii).

\textit{(iii) Equal quality.}
From Proposition~\ref{prop:monopoly}, capacity-constrained
monopoly revenue strictly increases up to
$\max\{1,m(k)\}$ and strictly decreases thereafter.
Since the creator faces monopoly demand at prices up to
and including $h$ and obtains zero revenue at higher
prices, its unique optimal price is
$\min\{h,\max\{1,m(k)\}\}$.
\textit{Sales and revenue properties.} The pricing formulas and the unique discount-price root give continuity within each quality region, including capacity transitions. As $D\to\sigma^2$ at positive capacity, the optimal price tends to $\min\{h,\max\{1,m(k)\}\}$. From below, this follows from \eqref{eq:discountpriceFOC} for slack capacity and market clearing for binding capacity. Total demand is continuous because it integrates the purchase probability at the cheaper quality-adjusted offer. Human sales tend to the equal-quality allocation: under binding capacity they equal $k$, and under slack capacity AI sales vanish by \eqref{eq:discountpriceFOC} from below and the premium demand formula from above. At zero capacity, $R\leq R^H(k)\to0$ and $0\leq e^{-h}/(1+D)-s_A\leq k$. As $D\to\infty$, AI demand vanishes and the premium price tends to the monopoly price at positive capacity. These bounds give continuity also at the joint boundaries. Finally, human demand at each fixed price is weakly increasing in $D$ and bounded by monopoly demand; maximizing revenue preserves both inequalities. \qed

\paragraph*{\textbf{Proof of Lemma~\ref{lm:commercial}.}}\label{proof_lm:commercial}

Fix $0<k\leq e^{-(1+h)}/(1+\sigma^2)$ and write $N(k)=he^{-h}-(1+\sigma^2)km(k)$. For $D>\sigma^2$, equation \eqref{eq:T} immediately gives $T_D=-N(k)/(1+D)^2$. Since continuity of combined revenue has been established in the proof of Proposition~\ref{prop:premium}, it remains to characterize combined revenue when $D<\sigma^2$.

Recall that consumers prefer human works whenever their sensitivity to intellectual error lies below the cutoff $\tau=(h-p^*)/(\sigma^2-D)$. Since human sales cannot exceed capacity, \eqref{eq:discountdemandH} implies
\[
 1-e^{-(1+\sigma^2)\tau}
 \leq (1+\sigma^2)ke^h\leq e^{-1}.
\]
In particular, $(1+\sigma^2)\tau<1$. We examine the two pricing regimes characterized in Proposition~\ref{prop:discount}.

\textit{Binding capacity.} When capacity binds, the creator adjusts its price to maintain human sales at $k$. Implicit differentiation of the capacity-clearing condition in \eqref{eq:discountdemandH} gives
\[
 \tau_D=
 \frac{\tau k}{(\sigma^2-D)k+(1+D)s_A},
 \qquad
 p_D=
 \frac{\tau(1+D)s_A}{(\sigma^2-D)k+(1+D)s_A}.
\]
Differentiating AI sales in \eqref{eq:discountdemandA} gives
\[
 s_{A,D}=-s_A\left(\frac{1}{1+D}+\tau+(1+D)\tau_D\right).
\]
Substituting these derivatives into $T_D=kp_D+hs_{A,D}$ yields
\[
 \frac{T_D}{s_A\tau}
 =
 \frac{1-h}{\dfrac{\sigma^2-D}{1+D}+\dfrac{s_A}{k}}
 -h-\frac{h}{(1+D)\tau}.
\]
When $h\geq1$, this expression is negative. When $h<1$, it strictly increases with $D$, since both $(\sigma^2-D)/(1+D)$ and $s_A$ decrease, while $\tau$ increases. Hence marginal commercial revenue can change sign only from negative to positive.

\textit{Slack capacity.} When capacity is slack, the unconstrained pricing condition \eqref{eq:discountpriceFOC}, together with the demand functions, implies
\[
 \frac{p_0}{1-p_0}
 =
 \frac{\sigma^2-D}{1+\sigma^2}
 \left(e^{(1+\sigma^2)\tau}-1\right).
\]
Differentiating this condition and using $p_0=h-(\sigma^2-D)\tau$ gives
\[
 \tau_D=
 \frac{\tau+p_0(1-p_0)/(\sigma^2-D)}
 {(\sigma^2-D)\left[1+
 e^{(1+\sigma^2)\tau}(1-p_0)^2\right]}>0.
\]
By the envelope theorem, $R_D=p_0\tau(1+D)s_A/(\sigma^2-D)$. Combining this with the expression for $s_{A,D}$ above, a sufficient condition for $T_D<0$ is
\[
 h\tau_D>\frac{\tau p_0}{\sigma^2-D}.
\]
Substituting the expression for $\tau_D$ and using the unconstrained pricing condition gives
\begin{align*}
 &\left[1+e^{(1+\sigma^2)\tau}(1-p_0)^2\right]
 \left(h\tau_D-\frac{\tau p_0}{\sigma^2-D}\right)\\
 &\qquad =
 \tau^2+
 \frac{p_0^2(1-p_0)}{(\sigma^2-D)^2}
 \left[1-(1+D)\tau\right]>0,
\end{align*}
where the inequality follows from $(1+D)\tau<1$. Hence combined revenue strictly decreases with intellectual error whenever capacity is slack.

\textit{Transition between pricing regimes.} To exclude an interior maximum at a pricing transition, we show that capacity cannot become slack as $D$ increases. By Proposition~\ref{prop:discount}, capacity binds whenever the capacity-clearing price is at least as high as the unconstrained optimal price. Equivalently, by \eqref{eq:discountpriceFOC}, capacity binds whenever the capacity-clearing price satisfies
\[
 p\geq
 \frac{(\sigma^2-D)k}{(\sigma^2-D)k+(1+D)s_A}.
\]
Along the capacity-clearing curve, the price increases with $D$, while
\[
 \frac{d}{dD}\log\left(
 \frac{(\sigma^2-D)k}{(1+D)s_A}
 \right)
 =
 -\frac{1}{\sigma^2-D}+\tau+(1+D)\tau_D<0.
\]
The inequality follows because $(\sigma^2-D)\tau_D<\tau$ and $(1+\sigma^2)\tau<1$. The right-hand side of the pricing inequality therefore decreases with $D$. Once capacity binds, it continues to bind as $D$ increases. Together with the preceding derivative signs, this establishes that combined revenue below $\sigma^2$ can switch only from strictly decreasing to strictly increasing.

\textit{Commercial returns across quality rankings.} If $N(k)<0$, combined revenue strictly increases above $\sigma^2$, establishing the endpoint property by continuity. If $N(k)\geq0$, then
\[
 h\left[e^{-h}-(1+\sigma^2)k\right]
 \geq (1+\sigma^2)k(m(k)-h)
 \geq (1+\sigma^2)k.
\]
Since capacity binds as $D\uparrow\sigma^2$, the equal-quality sales in \eqref{eq:equalsales} imply
\[
 \lim_{D\uparrow\sigma^2}
 \frac{1}{\dfrac{\sigma^2-D}{1+D}+\dfrac{s_A}{k}}
 =
 \frac{(1+\sigma^2)k}{e^{-h}-(1+\sigma^2)k}
 \leq h.
\]
Consequently, $T_D/(s_A\tau)$ is strictly negative at this boundary and hence throughout the binding-capacity region by the monotonicity established above. Combined revenue therefore strictly decreases below $\sigma^2$. The derivative of \eqref{eq:T} establishes the remaining claims of the lemma. Whenever one endpoint yields strictly higher revenue than the other, it is the unique maximizer.

\textit{Supporting derivative bounds.} For subsequent financing and welfare comparisons, the bound $(1+\sigma^2)\tau<1$ ensures that the cutoff remains uniformly bounded. In the slack-capacity region, the unconstrained pricing condition also bounds $\sigma^2-D$ away from zero for fixed $h>0$. The expressions above therefore establish uniform boundedness of $\tau_D$ and $T_D$ for $0<k\leq k_H$, including one-sided derivatives at pricing transitions.

Differentiating the capacity-clearing condition with respect to $k$ gives
\[
 p_k=-\frac{\sigma^2-D}{(\sigma^2-D)k+(1+D)s_A},
 \qquad
 s_{A,k}=-\frac{(1+D)s_A}{(\sigma^2-D)k+(1+D)s_A}.
\]
Consequently,
\[
 T_k=p-h-(1-h)
 \frac{(\sigma^2-D)k}{(\sigma^2-D)k+(1+D)s_A}.
\]
With slack capacity, $T_k=0$. Thus $T_k\leq0$ for $D<\sigma^2$ whenever $h\leq1$. Finally, $N(k)<0$ for $k\leq k_H$ requires $h<1$, since otherwise $m(k)\geq1+c>h\geq1$ implies $m(k)e^{-m(k)}<he^{-h}$. \qed

\paragraph*{\textbf{Proof of Proposition~\ref{prop:bestk}.}}
\label{proof_prop:bestk}

For $D\leq\sigma^2$, Proposition~\ref{prop:premium} implies that the creator cannot charge a price above $h$ on positive sales. Since $R(k,D)\leq hk$ and $h<c$, every positive production quantity yields strictly negative profit. Hence zero production is uniquely optimal. For $D>\sigma^2$, differentiating marginal profit in \eqref{eq:AIproductionFOC} with respect to capacity gives
\[
 -\frac{D-\sigma^2}{(1+D)k}<0.
\]
Profit is therefore strictly concave in the capacity-constrained premium-pricing region. The stationary quantity derived in \eqref{eq:AIproductioninterior} satisfies $0<k(D)<k_H$, so the pricing expression in \eqref{eq:premiumprice} applies. Equilibrium profit is strictly positive by \eqref{eq:AIproductionpriceprofit}, which rules out zero production.

To establish global optimality, note that the capacity-clearing price decreases strictly with capacity, while the unconstrained optimal price in \eqref{eq:premium_p0} is independent of capacity. Once capacity ceases to bind, it remains slack, sales revenue is constant, and profit strictly decreases with capacity. If the capacity-clearing price instead falls to or below $h$ while capacity still binds, profit is strictly negative because $h<c$. Together with strict concavity in the capacity-constrained premium-pricing region, this establishes that the stationary quantity in \eqref{eq:AIproductioninterior} is the unique global maximizer of \eqref{eq:AIproduction}.
\qed

\paragraph*{\textbf{Proof of Proposition~\ref{prop:unrestricted}.}}
\label{proof_prop:unrestricted}

First, no best response exceeds $k_H$. At given AI intellectual error, profit strictly decreases beyond $k_H$: in the capacity-constrained premium-pricing region, marginal profit is negative by \eqref{eq:AIproductionFOC}; when the capacity-constrained price is at most $h$, profit decreases since $h<c$ and the clearing price is nonincreasing in capacity; and when capacity is slack, revenue is constant. Since AI intellectual error decreases with own production by \eqref{eq:unrestrictederror}, reducing any quantity above $k_H$ to $k_H$ additionally weakly increases revenue through its effect on AI capabilities. An all-zero production profile cannot be an equilibrium, since a sufficiently small unilateral catalog generates arbitrarily large AI intellectual error and strictly positive profit.

\textit{(i) High stylistic differentiation.} By \eqref{eq:unrestrictederror}, $D_{L,i}(\mathbf{k})\geq D_L(k_i)$. The positive-profit deviation identified in the main text therefore guarantees profit bounded away from zero independently of $n$ and $\mathbf{k}_{-i}$. Since $R^H(k)\to0$ as $k\downarrow0$, symmetric equilibrium production is bounded away from zero.

To establish uniqueness of the limiting optimum, substitute \eqref{eq:limitingindividualerror} into \eqref{eq:unrestrictedeta} to obtain
\[
 \eta(k)=
 \frac{1-\sigma^2/\delta^2-\sigma^2k/\nu_s^2}
 {1+1/\delta^2+k/\nu_s^2}.
\]
Let $\pi_L'(k)$ denote marginal profit, given by the left-hand side of \eqref{eq:unrestrictedmarginal} minus $c$. Multiplying marginal profit by the positive factor $(1+1/\delta^2+k/\nu_s^2)^2$ preserves its sign and zeros. Substituting the expression for $\eta(k)$ and differentiating gives
\[
\begin{aligned}
 &\frac{d}{dk}\left[
 \left(1+\frac{1}{\delta^2}+\frac{k}{\nu_s^2}\right)^2
 \pi_L'(k)\right]\\
 &\quad=
 -\left(1+\frac{1}{\delta^2}+\frac{k}{\nu_s^2}\right)
 \left[
 \frac{2\sigma^2}{\nu_s^2}(m(k)-h-1)
 +\frac{1-\sigma^2/\delta^2-\sigma^2k/\nu_s^2}{k}
 +\frac{2(c-h)}{\nu_s^2}
 \right]<0.
\end{aligned}
\]
The inequality follows from $m(k)>h+1$ for $k\leq k_H$, $\eta(k)>0$ in the human quality-advantage region, and $c>h$. The transformed marginal profit is therefore strictly decreasing, so \eqref{eq:unrestrictedmarginal} has at most one solution, at which $\pi_L''(k)<0$. Together with the marginal-profit signs established in the main text, this establishes a unique global optimum $k_U\in(0,k_G)$. If the quality advantage disappears at or before $k_G$, the same conclusion follows since profit is strictly negative at that boundary and strictly positive at sufficiently small quantities.

Since symmetric equilibrium production is bounded away from zero, shared precision diverges and \eqref{eq:unrestrictederror} converges uniformly over unilateral production quantities to \eqref{eq:limitingindividualerror}. Continuity of optimized revenue implies uniform convergence of the production objective in \eqref{eq:unrestrictedproblem} to its limiting counterpart. Uniqueness of the limiting optimum therefore implies convergence of symmetric equilibrium production to $k_U$.

To establish existence, choose a closed interval $J$ containing $k_U$ in its interior on which limiting profit is strictly concave and $D_L(k)>\sigma^2$. When the other creators produce within $J$, shared precision is uniformly of order $n$, so the finite-population objective and its first two own-production derivatives converge uniformly on $J$ to their limiting counterparts. Uniform convergence on $[0,1]$ and uniqueness of the limiting optimum exclude best responses outside the interior of $J$. Strict concavity consequently implies a unique continuous best response. The symmetric best-response map from $J$ into itself has a fixed point for all sufficiently large $n$.

\textit{(ii) Low stylistic differentiation.} The main text establishes that symmetric equilibrium production vanishes as the population grows, $k_n\to0$. It remains to characterize the limiting intellectual error of AI and establish the existence of symmetric equilibria for sufficiently large populations.

We first characterize the limiting intellectual error using the first-order condition. At any positive symmetric equilibrium, creators must retain a quality advantage, since otherwise the price of human works cannot cover production costs. Define $\eta_i=(D_{L,i}-\sigma^2)/(1+D_{L,i})$. From \eqref{eq:unrestrictederror}, the effect of own production on AI intellectual error is
\[
 \frac{\partial D_{L,i}}{\partial k_i}
 =
 -\frac{\nu_t^2}{(\nu_t^2+\sigma^2 k_i)^2}
 \left(D_{L,i}-D_L(k_i)\right)^2
 -\frac{D_L(k_i)^2}{\nu_s^2}.
\]
Since both components of intellectual error are nonnegative and bounded above by $D_{L,i}$, it follows that
\[
 |\eta_i'|
 =
 \frac{1+\sigma^2}{(1+D_{L,i})^2}
 \left|\frac{\partial D_{L,i}}{\partial k_i}\right|
 \leq
 (1+\sigma^2)
 \left(\frac{1}{\nu_t^2}+\frac{1}{\nu_s^2}\right).
\]
Thus, the effect of own production on the retained premium share is uniformly bounded.

Rearranging the first-order condition in \eqref{eq:unrestrictedmarginal}, with $\eta_i$ replacing $\eta$, gives
\[
 \eta_i(m(k_n)-h-1)
 =
 c-h-k_n\eta_i'(m(k_n)-h).
\]
Since $k_n\to0$, $m(k_n)\to\infty$ and $k_nm(k_n)\to0$. Boundedness of $\eta_i'$ therefore implies
\[
 \eta_i(m(k_n)-h-1)\longrightarrow c-h.
\]
Consequently, $\eta_i\to0$ and hence $D_{L,n}\to\sigma^2$.

We next establish the existence of symmetric equilibria. We first find a symmetric production profile satisfying every creator's first-order condition and subsequently verify that no creator can profitably deviate from this profile.

Consider a population of $n$ creators, each producing quantity $k$. We evaluate the marginal profit of an individual creator from increasing their own production, holding the production of all other creators fixed at $k$. By \eqref{eq:unrestrictedsymmetricerror}, AI intellectual error becomes arbitrarily large as $k\downarrow0$. Hence $\eta_i\to1$, while $m(k)\to\infty$. Since $\eta_i'$ is bounded, the marginal profit in \eqref{eq:unrestrictedmarginal} becomes positive for sufficiently small $k$.

As symmetric production increases, AI intellectual error decreases. For sufficiently large $n$, there exists a symmetric quantity $\bar k_n<k_H$ at which $D_{L,n}(\bar k_n)=\sigma^2$. At this quantity, $\eta_i=0$, and the left-hand limit of marginal profit is
\[
 h-c+\bar k_n\eta_i'(m(\bar k_n)-h)<0.
\]
Marginal profit is continuous between these two production profiles. There therefore exists a symmetric quantity $k_n^*\in(0,\bar k_n)$ at which every creator's first-order condition is satisfied. By \eqref{eq:unrestrictedsymmetricerror}, $\bar k_n\to0$ under low stylistic differentiation, and hence $k_n^*\to0$. The argument established above using the first-order condition then implies that AI intellectual error at this stationary profile converges to $\sigma^2$.

To establish that this profile constitutes an equilibrium, we now hold the production of all other creators fixed at $k_n^*$ and examine the profit of an individual creator as a function of their own production $k_i$. We show that profit is strictly concave at small production quantities and that larger production quantities are unprofitable.

Recall that $\eta_i'$ is uniformly bounded. Since $\eta_i(k_n^*)\to0$ and $k_n^*\to0$, it follows that $\eta_i(0)\to0$. Thus, even if an individual creator produces nothing, AI intellectual error converges to $\sigma^2$. Since intellectual error decreases with own production, it remains uniformly bounded for all unilateral production quantities. Differentiating \eqref{eq:unrestrictederror} consequently establishes that its first two own-production derivatives, and hence $\eta_i''$, are uniformly bounded.

Moreover, at zero own production, the expression for $\eta_i'$ derived above gives
\[
 \eta_i'(0)\longrightarrow
 -\frac{1}{1+\sigma^2}
 \left[
 \frac{(\sigma^2-\delta^2)^2}{\nu_t^2}
 +\frac{\delta^4}{\nu_s^2}
 \right]<0.
\]
Since $\eta_i''$ is uniformly bounded, $\eta_i'$ remains strictly negative and bounded away from zero throughout a sufficiently small fixed neighborhood of zero.

We can now establish strict concavity by differentiating the marginal profit condition:
\[
 \pi_i''(k_i)=
 2\eta_i'(m(k_i)-h-1)
 +k_i\eta_i''(m(k_i)-h)
 -\frac{\eta_i}{k_i}.
\]
As $k_i\downarrow0$, the first term becomes arbitrarily negative, the second converges to zero, and the third is negative whenever $\eta_i>0$. Profit is therefore strictly concave at sufficiently small production quantities for which humans retain a quality advantage.

Finally, since $\eta_i(0)\to0$ and $\eta_i'$ is bounded away from zero on the negative side near zero, the production quantity at which $\eta_i$ becomes zero converges to zero. Thus, for sufficiently large $n$, the entire region in which humans retain a quality advantage lies within the region of strict concavity. Production outside this region yields negative profit since $h<c$. Within this region, $k_n^*$ satisfies the first-order condition and, by strict concavity and zero profit at zero production, yields strictly positive profit and is the unique global maximizer. Hence no creator can profitably deviate from $k_n^*$, establishing the existence of a symmetric equilibrium for all sufficiently large $n$.
\qed

\paragraph*{\textbf{Proof of Proposition~\ref{prop:prodI}.}}\label{proof_prop:prodI}
Existence of optimal acquisition follows from continuity of revenues, including at an empty actual or refusal corpus (\hyperref[proof_prop:premium]{see the proof of Proposition~\ref*{prop:premium}}), and compactness of the acquisition set. We establish the limiting acquisition and production results jointly for both contracting specifications, treating the exact equilibrium implementation under common-fraction generic learning separately.

\textit{High stylistic differentiation: limiting acquisition and production.} Let $\delta^2>\sigma^2$ and suppose $n-1$ creators produce $k$ in a compact positive subinterval of the capacity range of Lemma~\ref{lm:commercial}, containing $k_I=k(\delta^2)$ in its interior, while the remaining creator produces $z\in[0,1]$. If total precision remained bounded along an optimizing subsequence, with limit $P_0\geq0$, then \eqref{eq:precision} would imply bounded total acquisition from the $n-1$ creators. For all but a vanishing proportion of their markets, both actual and refusal errors would converge to $\delta^2+1/P_0$ (interpreted as infinity at $P_0=0$). Average platform profit would therefore approach $hs_A(k,\delta^2+1/P_0)$. By \eqref{eq:premiumQ}, the feasible common fraction $\rho=n^{-1/2}$ yields strictly higher limiting profit, $hs_A(k,\delta^2)$. Since the deviating market contributes only $O(1/n)$ to average profit, a subsequence argument using compactness of the neighborhood establishes $P\to\infty$ uniformly over $k,z$ and optimal acquisition responses under either contracting specification.

Since $P-P_{-i}\leq1/\sigma^2$, refusal errors converge uniformly to $\delta^2$. Consequently, by continuity of revenues, the platform's average profit differs by $o(1)$ from
\[
 \frac{1}{n}\sum_i T\left(k_i,\frac{\delta^2\nu_s^2}{\nu_s^2+\delta^2\rho_i k_i}\right)-\frac{1}{n}\sum_i R(k_i,\delta^2).
\]
At symmetric production, both endpoint values of combined revenue are attainable as limits, by full acquisition or the common fraction $n^{-1/2}$. Lemma~\ref{lm:commercial} establishes that the preferred endpoint uniquely maximizes combined revenue under a strict comparison. By continuity, fractions bounded away from that endpoint incur a uniformly positive revenue loss. Thus only a vanishing proportion of fractions can remain bounded away from the preferred endpoint. This conclusion holds uniformly near $k_I$ in either strict regime, including following one unilateral deviation, since its market has vanishing weight.

The deviating creator's payoff converges uniformly on $z\in[0,1]$ to $R(z,\delta^2)-cz$, uniquely maximized at $k_I$ by Proposition~\ref{prop:bestk}. This establishes approximate symmetric equilibrium at $k_I$ and excludes best responses outside any fixed neighborhood of $k_I$ for sufficiently large $n$.

\textit{Exact equilibrium under strict individual learning.} Restrict $k$ and $z$ to a sufficiently small positive neighborhood of $k_I$ in this regime. By the preceding argument, almost all fractions approach one and hence $P$ is of order $n$. Under unrestricted acquisition, raising any one fraction to one changes each shared and refusal error by $O(n^{-2})$, so the total revenue effect through these errors is $O(n^{-1})$, by the derivative bounds in the proof of Lemma~\ref{lm:commercial} and the premium revenue formula for refusal errors. The strict endpoint comparison gives a uniformly positive gain from individual learning for any fraction bounded away from one. Hence every fraction at an optimum must approach one uniformly. Near one, the one-sided derivatives of combined revenue with respect to error are strictly negative, by the derivative signs established in the proof of Lemma~\ref{lm:commercial} and the strict endpoint comparison. The marginal gain from individual learning is therefore bounded away from zero, while the aggregate shared-error effect is $O(n^{-1})$. Full acquisition is consequently optimal under unrestricted acquisition, and, being feasible under common-fraction contracting, also optimal there. The symmetric full-acquisition fixed point in \eqref{eq:sparseI} converges to $k_I$: its quantity is at least $k(\delta^2)>0$, so the refusal error converges to $\delta^2$. Local deviations face full acquisition, and distant deviations are excluded by uniform payoff convergence. This verifies exact symmetric equilibria under both contracting specifications.

\textit{Exact equilibrium under common-fraction generic learning.} In the strict generic-learning regime, $N(k_I)<0$, $\rho\to0$ and $n\rho\to\infty$ at optimal acquisition. For $k,z$ sufficiently near $k_I$, actual and refusal errors eventually exceed $\sigma^2$ and prices clear capacity. Expanding \eqref{eq:errors}, \eqref{eq:refusal} and the premium revenue formulas gives the platform's average profit
\[
 \frac{\Pi_I(\rho)}{n}=hs_A(k,\delta^2)-\frac{A_k}{n\rho}-B_k\rho+o\big((n\rho)^{-1}+\rho\big),
\]
where $A_k=-hs_{A,D}(k,\delta^2)\nu_t^2/k>0$ and $B_k=T_D(k,\delta^2)\delta^4k/\nu_s^2>0$ measure the commercial losses from imperfect shared learning and individual learning, respectively. The expansion is uniform over these production profiles: one deviating catalog changes shared precision by a relative $O(1/n)$ and contributes $O(1/n)$ directly to average profit. Comparing with $\rho=n^{-1/2}$ and using positivity of both coefficients shows that $s=\sqrt n\rho$ at an optimum is bounded above and bounded away from zero.

For differentiability, set $\varepsilon=n^{-1/2}$ and $\rho=s\varepsilon$. The scaled precision is
\[
 \varepsilon P=\frac{(1-\varepsilon^2)sk}{\nu_t^2+\sigma^2sk\varepsilon}+\frac{\varepsilon^2sz}{\nu_t^2+\sigma^2sz\varepsilon}.
\]
This and the corresponding scaled refusal precisions extend smoothly to $\varepsilon=0$ with strictly positive value $sk/\nu_t^2$. The shared errors are $\varepsilon$ times their reciprocals, and the style errors and premium revenue formulas are smooth. Thus the normalized acquisition objective, after subtracting $hs_A(k,\delta^2)$ and dividing by $\varepsilon$, extends smoothly to $-A_k/s-B_ks$. Its unique maximizer is interior with strictly negative curvature. The implicit function theorem yields a unique smooth maximizing acquisition response for sufficiently large $n$, with locally bounded derivatives of $s$ through second order. The refusal error consequently converges to $\delta^2$ together with its first two own-production derivatives. Since limiting production profit has strictly negative curvature near $k_I$ by Proposition~\ref{prop:bestk}, local best responses are unique and continuous for large $n$. Uniform payoff convergence excludes distant best responses. The symmetric best-response map therefore maps a small closed interval about $k_I$ into itself and has a fixed point.

\textit{Low stylistic differentiation.} Let $\delta^2\leq\sigma^2$ and take the unique positive symmetric full-acquisition fixed point in \eqref{eq:sparseI}. The main text establishes $k_{I,n}\to0$ and $D_{-i},D_{L,i}\to\sigma^2$. Choose $\bar k>0$ sufficiently small that Lemma~\ref{lm:commercial} gives strict gains from learning at all positive quantities up to $\bar k$. Together with monotonicity of refusal revenue (and the AI-only revenue in inactive markets), this makes full acquisition optimal under either contracting specification whenever all catalogs are at most $\bar k$. At the candidate fixed point, deviations in $[0,\bar k]$ consequently face the same refusal error and are unprofitable by Proposition~\ref{prop:bestk}.

To exclude deviations $z\geq\bar k$, write $k=k_{I,n}$. In each of the other markets, the platform's payoff differs uniformly from $he^{-h}/(1+D_{L,j})$ by at most $2R^H(k)+hk=o(1)$, since AI sales differ from standalone demand by at most human sales. Their style error converges uniformly to $\delta^2$. The platform's average payoff thus differs by $o(1)$ from
\[
 \frac{he^{-h}}{1+\delta^2+1/P},
\]
including at abstention. By \eqref{eq:refusal}, the precision supplied by the other catalogs under full acquisition converges to $1/(\sigma^2-\delta^2)$ when $\delta^2<\sigma^2$, and diverges when $\delta^2=\sigma^2$. In the former case, total precision under full acquisition is uniformly bounded, since the deviator contributes at most $1/\sigma^2$. Any fixed shortfall in the precision acquired from the other catalogs would therefore reduce limiting average profit strictly relative to full acquisition. At equality, the same comparison excludes bounded remaining precision. Under either contracting specification, optimal acquisition following such deviations must therefore satisfy $D_{-i}\to\sigma^2$ uniformly in $z$. Continuity and $R(z,\sigma^2)\leq hz$ give
\[
 R(z,D_{-i})-cz\leq -(c-h)\bar k+o(1)<0.
\]
The candidate earns positive profit, ruling out all remaining deviations and establishing exact symmetric equilibria under both contracting specifications. \qed

\paragraph*{\textbf{Proof of Proposition~\ref{prop:financeI}.}}\label{proof_prop:financeI}
Write $F_I=T(k_I,D_I)-T(k_I,\delta^2)$ in this proof. If $F_0\leq0$, the Lemma~\ref{lm:commercial} implies $N(k_H)<0$ (otherwise $T(k_H,0)>R^H(k_H)$). Since $m(k)\geq1+c$, $\partial_k[he^{-h}-(1+\sigma^2)km(k)]=-(1+\sigma^2)(m(k)-1)<0$. There is a unique zero of this expression between zero and $k_H$. As $k_I$ increases continuously from zero to $k_H$, it crosses that quantity exactly once. On $N(k_I)>0$, $F_I>0$. At $N=0$, $D_I<\sigma^2$ for sufficiently small noise because $k_I$ is bounded away from zero; the Lemma~\ref{lm:commercial} then gives $F_I>0$ as well.

On $N(k_I)\leq0$, differentiate \eqref{eq:T} with respect to stylistic differentiation, writing $k_I'=dk_I/d(\delta^2)$:
\[
\frac{dT(k_I,\delta^2)}{d\delta^2}=-\frac{N(k_I)}{(1+\delta^2)^2}+\frac{\delta^2-\sigma^2}{1+\delta^2}(m(k_I)-1)k_I'.
\]
The first term is nonnegative, the retained fraction of the scarcity premium is bounded away from zero in this region, and $m(k_I)-1\geq c$. Hence the derivative is bounded below by a positive constant times $k_I'$. For the local error,
\[
\left|D_I'\right|\leq \frac{\nu_s^4}{\delta^4 k_I^2}+\frac{\nu_s^2}{k_I^2}k_I'.
\]
Since $k_I'=k_I(c-h)(1+\sigma^2)/(\delta^2-\sigma^2)^2$, and $k_I$ is bounded below in this region, $|D_I'|/k_I'=O(\nu_s^2)$ uniformly. The proof of Lemma~\ref{lm:commercial} bounds $T_D$ and gives $T_k\leq0$ at $D_I<\sigma^2$ (here $h<1$). Thus the derivative of $F_I$ is strictly negative, for sufficiently small noise, on each smooth segment and in the integrated sense across pricing boundaries. Finally $F_I\to T(k_H,\nu_s^2/k_H)-R^H(k_H)<0$ as $\delta^2\to\infty$. The strict inequality follows by continuity for $F_0<0$ and sufficiently small noise; for $F_0=0$ it follows from the strict interior inequality in the collective-rights proof, since $\nu_s^2/k_H>0$. This yields the unique threshold.

If $F_0>0$, the case $N>0$ is immediate. Where $N=0$ the same strict argument for small $D_I$ applies. Where $N<0$ we have $h<1$ and $k_I$ bounded below. By $T_k\leq0$ at zero error, $T(k_I,0)\geq T(k_H,0)$. By \eqref{eq:T}, $T(k_I,\delta^2)<R^H(k_I)\leq R^H(k_H)$. The difference is therefore at least $F_0>0$, up to a uniformly vanishing residual-error term. This proves full learning throughout the positive-production region.

For $\delta^2\leq\sigma^2$, full acquisition along the constructed branch was established in the proof of Proposition~\ref{prop:prodI}. \qed

\paragraph*{\textbf{Proof of Proposition~\ref{prop:C}.}}\label{proof_prop:C}
Dominant monopoly production follows from \eqref{eq:inclusiveC}. At $k_i=k_H$, every attainable error belongs to $[D_L(1),\infty]$. Lemma~\ref{lm:commercial} bounds combined revenue in each market by the larger endpoint revenue, and either endpoint can be attained simultaneously in all markets. This establishes the acquisition comparison, including for creator-specific fractions.

If $F_0\leq0$, then $N(k_H)<0$ by Lemma~\ref{lm:commercial}, since otherwise $T(k_H,0)>R^H(k_H)$. The strict increase of $T$ above $\sigma^2$, together with its decreasing-then-increasing shape below $\sigma^2$, implies $T(k_H,D)<R^H(k_H)$ for every finite $D>0$. Since full-acquisition error is positive at finite $n$, abstention is uniquely optimal. If $F_0>0$, continuity at $D=0$ and the bound $D_C\leq\nu_s^2/k_H$ imply that full acquisition is strictly preferred in the population limit for sufficiently small positive noise. \qed

\paragraph*{\textbf{Proof of Proposition~\ref{prop:acqO}.}}\label{proof_prop:acqO}
\textit{Posterior geometry.}
For a posterior target $z$ and posterior estimate $\hat z$, the Gaussian posterior residual has zero mean and covariance with coordinate variances independent of $d$. For the content block at fixed true $t$, translation equivariance means that the modification $w-\hat z$ depends only on content contrasts and style signals, from which the common estimation error is independent. The remaining content residual and the style residual are likewise independent of those contrasts and style signals by Gaussian projection. Its normalized squared norm converges to its per-coordinate variance (summing the content and style blocks). For a signal-measurable response $w$ with bounded normalized modification norm, the conditional variance of $(w-\hat z)^\top(z-\hat z)/d$ is $O(1/d)$. The Gaussian tail bound is summable for uniformly bounded normalized norms, yielding almost-sure convergence of the cross term to zero. Expanding the squared distance gives \eqref{eq:posteriorgeometry} and the corresponding identity for each protected work. With the diffuse prior, the conditional calculation uses the proper Gaussian posterior for a nonempty corpus; equivalently, for content, decompose the residual into the common estimation error and independent Gaussian contrasts of the observed catalogs. The common-error component is independent of those contrasts, and the same distance identities apply to the translation-equivariant responses constructed in this proof.

The preceding posterior geometry implies that a modification $u=w-\hat z_i$ with normalized squared norm $e$ changes the squared distance from protected work $j$ by $e-2u^\top g_j/d$ relative to the unconstrained response. For fixed $n$ the span of the estimated center directions has dimension at most $n$. In the dimensional limit every vector of coefficients $\mathbf c$ has squared norm $\mathbf c^\top G\mathbf c$, and any nonnegative remaining norm can be assigned orthogonally to this span. This proves the equivalence with \eqref{eq:finiteoutput}. The feasible set is nonempty because a sufficiently large orthogonal modification is permissible. With a single constraint, projection away from its center gives \eqref{eq:singleconstraint}.

For the population limit, put $\ell_j=\sigma^2 k_j/(\nu_t^2+\sigma^2 k_j)$. In each coordinate, $\hat\alpha_j=\ell_j(\bar X_j-\hat t)$. The independent signals $\bar X_j-t$ have variances $\sigma^2+\nu_t^2/k_j$, and their precision-weighted average has variance $1/P$. Consequently the limiting Gram entries of estimated content deviations are
\[
 \frac{\hat\alpha_j^\top\hat\alpha_l}{d}\longrightarrow
 \begin{cases}
 \ell_j^2(\sigma^2+\nu_t^2/k_j-1/P),&j=l,\\
 -\ell_j\ell_l/P,&j\ne l.
 \end{cases}
\]
The style estimates are orthogonal across creators, with normalized squared norms $a(k_j)^2$. As $P\to\infty$, the content diagonal converges to $b(k_j)^2$, uniformly in $k_j\in(0,1]$, and the off-diagonals vanish uniformly. The content estimation error of the protected work has variance $\sigma^2(1-\ell_j)+(1-\ell_j)^2/P$; its style error is $D_L(k_j)$. Combining these with the Gram entries shows that the unconstrained individual response has limiting squared distance $\sigma^2+D_L(k_i)$ from its own protected work and $\sigma^2+D_L(k_i)+2a(k_i)^2$ from every other protected work. The convergence of these distances as $P\to\infty$ is uniform in the remaining creators' capacities.

Write the modification's normalized squared norm as $e$ and its projections onto the unit directions opposite to $\hat\alpha_i$ in content space and along $\hat\beta_i$ in style space as $d_x,d_y$, respectively. Zero-norm directions can be omitted. The own constraint implies $2b(k_i)d_x\geq\lambda^2-\sigma^2-D_L(k_i)-e$ in the limit. For the other constraints, take the average over other active creators. Their average estimated individual characteristics have normalized squared norm tending to zero: the diagonal Gram entries are bounded, the off-diagonal content entries are $O(1/P)$, and the number of active creators diverges because each contributes bounded precision. By Cauchy--Schwarz the corresponding average inner product with any bounded-norm modification vanishes. The averaged constraint consequently implies $2a(k_i)d_y\geq\lambda^2-\sigma^2-D_L(k_i)-e-2a(k_i)^2$. Since $e\geq d_x^2+d_y^2$, these are the necessary lower bounds on modification magnitude in \eqref{eq:outputerror} (a negative required projection need not be used). Conversely, modifications using these two nonnegative directions have exactly the required limiting distances from the own and all other works; the off-diagonal Gram bound gives uniform convergence over the other constraints. Any spare magnitude can be assigned to an orthogonal direction. At a limiting equality, a vanishing additional squared norm in an orthogonal direction restores feasibility for the finite-population Gram problem. This proves sufficiency and the formula. The argument applies along sequences of own quantities in a compact positive interval with other quantities bounded away from zero, with convergence of the optimal error uniform there: the Gram bounds are uniform and the objective is bounded by using an orthogonal modification of squared norm $\lambda^2$.

For fixed candidate $D$, increasing $k_i$ decreases $D_L(k_i)$ and increases $a(k_i),b(k_i)$, relaxing the inequality in \eqref{eq:outputerror}; increasing $\lambda$ tightens it. This proves the monotonicities. The left side is continuous and nonincreasing in $D$ when the relevant denominators are positive, whereas the right side strictly increases. If a denominator is zero, the corresponding constraint reduces to a lower bound on $D$. This also establishes continuity in positive $k_i$ and in $\lambda$ (including $\delta^2=0$ with the zero-denominator convention). Solving the single own constraint gives \eqref{eq:outputerrorlocal}.

At symmetric positive production, shared precision diverges uniformly over unilateral deviations. Uniform convergence of response errors established above, together with continuity of revenue, implies uniform convergence of unilateral profits on compact positive production intervals. Since absolute profit is bounded by $R^H(k)+ck\to0$ as $k\downarrow0$, convergence extends to $[0,1]$. Every positive limiting optimum therefore supports an approximate symmetric equilibrium, and every positive limit of exact symmetric equilibria at a fixed protection radius maximizes \eqref{eq:outputproductionproblem}. \qed

\paragraph*{\textbf{Proof of Proposition~\ref{prop:outputcomplementarity}.}}\label{proof_prop:outputcomplementarity}
Fix $\delta^2>\sigma^2$ and put $L_0=D_U$. Write $L=\lambda^2-\sigma^2$. At $L=L_0$, every quantity $k\leq k_U$ has $D_L(k)\geq L_0$ and is unaffected by protection. Any positive optimum at $k>k_U$ has $D_L(k)<L_0$. At candidate $D=L_0$ the left side of \eqref{eq:outputerror} is zero and its right side is strictly positive; both $a(k)$ and $b(k)$ are positive. Hence a strictly lower $D$ is feasible. If any such optimum exists, the proposition follows at this radius.

Otherwise the unique maximizer at $L=L_0$ is $k_U$, by uniqueness of the unrestricted optimum. The limiting production objective is continuous in $(k,L)$, also at $k=0$ by the monopoly revenue bound. Thus as $L\downarrow L_0$ from above every maximizer converges to $k_U$. In this neighborhood the other-creators constraint is slack because $2a(k_U)^2>0$. Writing $L=L_0+\epsilon$ and $g=L-D_L(k)$, the local expression for permissible error is
\[
 D_O=D_L(k)+\frac{g_+^2}{(\sqrt{b(k)^2+g_+}+b(k))^2}.
\]
The correction is $O(g_+^2)$; its own-quantity derivative is $-D_L'(k)g_+/(2b(k)^2)+O(g_+^2)$, uniformly near $k_U$. In the binding region near $k_U$, the profit gain relative to unrestricted imitation is $R_D(k,D_L(k))g^2/(4b(k)^2)+O(g^3)$, with strictly positive $R_D$ and with a strictly positive derivative for sufficiently small positive $g$ (the leading derivative is $-R_D D_L' g/(2b^2)>0$). In the nonbinding region the gain is zero. The unrestricted objective increases strictly up to $k_U$ in a neighborhood of $k_U$ and has strictly negative curvature there. Thus the protected objective increases up to $k_U$ in that neighborhood, and at $k_U$ its derivative is a strictly positive constant times $\epsilon+O(\epsilon^2)$. Every maximizer is consequently interior and above $k_U$ for small positive $\epsilon$.

Write $x=k-k_U>0$ at any such maximizer. The binding formula gives $g=O(\epsilon+x)$ and smooth bounded second derivatives in the local binding region. By the mean value theorem and the positive derivative of order $\epsilon$ at $k_U$, the first-order condition implies $x\geq C\epsilon$ for some $C>0$ independent of sufficiently small $\epsilon$. The change in permissible error is
\[
 D_O(k,\lambda)-D_U=D_L'(k_U)x+O(x^2+(\epsilon+x)^2)<0,
\]
since $D_L'(k_U)<0$, $x\to0$ and $\epsilon=O(x)$. This establishes the strict complementarity without requiring global concavity of the protected production objective. Finally, the own constraint implies $D_O+2b(k)\sqrt{D_O-D_L(k)}\geq L$; with $b(k)\leq\sigma$, error tends to infinity uniformly for positive $k\leq k_H$ as $\lambda\to\infty$. Revenue approaches monopoly uniformly away from zero, and the unique monopoly optimum implies convergence of optimal production to $k_H$. \qed

\paragraph*{\textbf{Proof of Theorem~\ref{thm:CI}.}}\label{proof_thm:CI}
\phantomsection\textit{Welfare properties.}\label{proof:lem:welfare}
For $D\geq0$, $W(0,D)=(1+h)e^{-h}/(1+D)$. For $D>\sigma^2$ and $k\leq k_H$, equations \eqref{eq:premiumprice}--\eqref{eq:premiumQ} yield
\begin{equation}
W(k,D)=W(0,D)+k\left[\frac{D-\sigma^2}{1+D}(1+m(k))-c\right].\label{eq:Wexplicit}
\end{equation}
The second term measures the welfare contribution of adding scarce human production to the consumption opportunities attainable from AI alone, with both products priced according to the product-market equilibrium. For $D=\sigma^2$, this contribution is simply $-ck$.

For $D>\sigma^2$, differentiation of \eqref{eq:Wexplicit} gives
\[
 W_D=-\frac{(1+h)e^{-h}-(1+\sigma^2)k(1+m(k))}{(1+D)^2}<0,
\]
since $(1+\sigma^2)k=e^{-m(k)}$, $m(k)\geq1+c>h$, and $(1+p)e^{-p}$ strictly decreases for positive $p$. For $D<\sigma^2$, use the cutoff $\tau=(h-p^*)/(\sigma^2-D)$ and the price and sales derivatives established in the proof of Lemma~\ref{lm:commercial}. When capacity binds, substituting these derivatives into \eqref{eq:W} gives
\[
 W_D=-s_A\left[(1+h)\left(\frac{1}{1+D}+\tau\right)+h(1+D)\tau_D\right]<0,
\]
and, at fixed error,
\[
 W_k=p^*-c-\frac{h(1+D)s_A}{(\sigma^2-D)k+(1+D)s_A}<h-c.
\]
When capacity is slack, $W_k=-c$ and Lemma~\ref{lm:commercial}'s proof establishes $T_D<0$. The remaining consumer-surplus derivative is
\[
 (s_H+s_A)_D=s_H((\sigma^2-D)\tau_D-\tau)-s_A\left(\frac{1}{1+D}+\tau\right).
\]
The expression for $\tau_D$ in the slack-capacity proof implies $(\sigma^2-D)\tau_D<\tau$, since $(e^{(1+\sigma^2)\tau}-1)/(1+\sigma^2)<\tau e^{(1+\sigma^2)\tau}$. Hence $W_D<0$ here as well. At equal accuracy welfare is continuous, and its direct production derivative is $-c$. The derivative bounds on either side of the pricing transitions give the integrated welfare inequalities.

The comparison $W(0,\sigma^2)>W(k_H,\infty)$ follows from $W(0,\sigma^2)/W(k_H,\infty)=(1+h)e^{1+c-h}/2>1$, since $c>h>0$.

The bounded cutoff and cutoff derivatives established in the proof of Lemma~\ref{lm:commercial} imply a uniform bound on $|W_D|$ for $0<k\leq k_H$, $0\leq D\leq\sigma^2$. The explicit formula gives a uniform bound for $D>\sigma^2$ as well.

Finally, uniformly for $D$ in a compact neighborhood of $\sigma^2$ as $k\downarrow0$, $W_D\to W_D(0,D)$ on both sides of the boundary, using the explicit inferior-AI expression and the clearing expression above. For superior AI, sufficiently small capacity binds uniformly in that neighborhood: $\tau\to0$ by $1-e^{-(1+\sigma^2)\tau}\leq(1+\sigma^2)ke^h$. Slack capacity would then imply $p_0\to0$ by the unconstrained pricing condition, contradicting $p_0=h-(\sigma^2-D)\tau\to h$. Thus the formulas give the stated uniform convergence and a uniform lower bound on $W_k$. On the inferior side, $W_k=(D-\sigma^2)m(k)/(1+D)-c\geq-c$. These bounds justify the learning-versus-cost comparison near the production threshold.

\textit{Affordable collective compensation.} For $F_0>0$ both regimes undertake full learning. Let $u=k_I/\nu_s^2$. For any sequence of vanishing noise and $u\to0$, we have $\delta^2\to\sigma^2$ and $D_I\to\sigma^2$, hence $W_C-W_I\to W(k_H,0)-W(0,\sigma^2)>0$. For $u\to\infty$ with $k_I\to0$, $D_I\to0$ and $W_C-W_I\to W(k_H,0)-W(0,0)<0$. If $k_I$ is bounded away from zero, both AI errors are eventually below $\sigma^2$ and
\[
D_I-D_C=\frac{\delta^4\nu_s^2(k_H-k_I)}{(\nu_s^2+\delta^2 k_I)(\nu_s^2+\delta^2 k_H)}\leq\frac{\nu_s^2(k_H-k_I)}{k_Ik_H}.
\]
By the welfare properties established above, writing $M$ for a uniform bound on $|W_D|$, resource savings dominate:
\[
W_I-W_C\geq(k_H-k_I)\left[c-h-\frac{M\nu_s^2}{k_Ik_H}\right]>0.
\]
This excludes even crossings with $k_I\to k_H$. Here $u^*$ is the unique positive solution of $W(0,\sigma^2/(1+\sigma^2u^*))=W(k_H,0)$; uniqueness follows because the left-hand side strictly increases from $W(0,\sigma^2)$ to $W(0,0)$, with $W(k_H,0)$ strictly between these values. These sequence arguments, together with convergence on compact positive intervals of $u$, exclude roots outside any fixed neighborhood of $u^*$. On a compact interval of positive $u$ containing $u^*$, the inverse production formula gives
\[
\delta^2=\sigma^2+\frac{(c-h)(1+\sigma^2)}{\log(k_H/(\nu_s^2u))}.
\]
Its $u$ derivative tends uniformly to zero. On this interval $D_I\to\sigma^2/(1+\sigma^2u)$, strictly below $\sigma^2$, with uniform convergence of derivatives; capacity is binding for small $k_I$. The bounded $W_k$ and the uniform convergence of $W_D$ to $W_D(0,\cdot)$ imply convergence of individual welfare derivatives to those of $W(0,\sigma^2/(1+\sigma^2u))$. Collective welfare derivatives tend to zero because $D_C\to0$ with derivative tending to zero and $W_D$ bounded. Therefore the difference has a strictly negative derivative on a neighborhood of $u^*$ for sufficiently small noise. Continuity and the strict opposite signs on either side establish existence and uniqueness, with $u\to u^*$ at the crossing. Substitution gives the threshold expansion stated in the main text.

\textit{The generic-learning welfare benchmark.} For $D>\sigma^2$, write $\eta=(D-\sigma^2)/(1+D)\in(0,1)$ and $z=c-h>0$. Substitution of $k(D)=e^{-1-h-z/\eta}/(1+\sigma^2)$ into \eqref{eq:Wexplicit} gives
\[
 W(k(D),D)=W(0,\sigma^2)(1-\eta)+k(D)[(2+h)\eta-h].
\]
Dividing its $\eta$ derivative by $k(D)>0$ yields an upper bound
\[
 -(1+h)e^{1+z/\eta}+(2+h)(1+z/\eta)<0.
\]
The inequality holds because $e^{1+x}>e(1+x)$ for $x>0$ and $(1+h)e>2+h$. Thus the benchmark is strictly decreasing in $D$, from $W(0,\sigma^2)$ to $2k_H=W(k_H,\infty)$. In particular, for finite $\delta^2>\sigma^2$, $W(k_I,\delta^2)>W(k_H,\infty)$; full learning strictly improves on the generic allocation by welfare monotonicity. Together with $W(0,\sigma^2)>W(k_H,\infty)$ this proves $W_I>W_C$ when $F_0\leq0$.

\phantomsection\label{proof:thm:IO}
\textit{The welfare bound under output rights and its attainability.} Every positive limiting optimal-production allocation has strictly positive profit and $D_O>\sigma^2$. Welfare monotonicity implies $W(k_O,D_O)<W(0,\sigma^2)-ck_O$. For exact symmetric equilibrium sequences with vanishing production, each positive finite-population quantity has nonnegative profit, which requires permissible AI error strictly greater than $\sigma^2$ (or no AI). At such quantities $k_n\to0$, the continuity and sales bounds established in the \hyperref[proof_prop:premium]{proof of Proposition~\ref*{prop:premium}} imply $\limsup W\leq W(0,\sigma^2)$, including unbounded errors. An all-zero finite-population profile is not an equilibrium: a small unilateral catalog generates inferior AI even without protection and yields positive profit. When $\delta^2\leq\sigma^2$, unrestricted imitation attains the bound along the exact sparse branch. When $\delta^2>\sigma^2$, the fixed profitable deviation used in the unrestricted-imitation proof guarantees positive profit also under protection, uniformly in the radius, so vanishing production cannot be an exact symmetric equilibrium limit. These observations justify the upper bound for the welfare criterion specified in the main text.

To prove uniform attainability as style-learning noise vanishes, fix $\varepsilon>0$ and use $\lambda^2=2\sigma^2+\varepsilon$. Let $L=\sigma^2+\varepsilon$. Since $D=\max\{D_L(k),\lambda^2-\sigma^2\}$ is feasible in \eqref{eq:outputerror}, $D_O(k,\lambda)\leq\max\{D_L(k),\lambda^2-\sigma^2\}$. For any fixed positive $k_0$, $D_L(k_0)\leq\nu_s^2/k_0$ uniformly in differentiation, so $D_O(k_0,\lambda)\leq L$ for small noise. The own protection constraint then implies $D_O(k_0,\lambda)\geq L-2b(k_0)\sqrt L$. Choose $k_0$ sufficiently small that the latter is at least $\sigma^2+\varepsilon/2$ and production at $k_0$ facing error $\sigma^2+\varepsilon/2$ is strictly profitable. This produces a positive profit bound independent of differentiation and small learning noise. Since monopoly revenue vanishes at zero, all maximizers at this radius are bounded away from zero uniformly in those parameters. For sufficiently small noise, therefore, $D_L(k_O)\leq\nu_s^2/k_O<L$ and
\[
 \sigma^2<D_O(k_O,\lambda)\leq L,\qquad
 k_O\leq k_H\exp[-(c-h)(1+\sigma^2)/\varepsilon].
\]
The second inequality follows from $k_O\leq k(D_O)$ and monotonicity of the fixed-error optimum. Taking small noise at fixed $\varepsilon$, then $\varepsilon\downarrow0$, continuity of $W$ at $(0,\sigma^2)$ establishes \eqref{eq:welfareOlimit} uniformly in differentiation.

\textit{Individual input rights versus optimal output protection.} First suppose $\sigma^2<\delta^2<\bar\delta_I^2$, so $W_I=W(k_I,D_I)$. For any fixed sufficiently small $u_0>0$, if $k_I/\nu_s^2\geq u_0$, individual welfare strictly exceeds $W(0,\sigma^2)$ uniformly for sufficiently small noise. To see this, along any sequence of vanishing noise either $k_I$ is bounded away from zero, in which case $D_I\to0$ and any limiting welfare is at least $W(k_H,0)>W(0,\sigma^2)$, or $k_I\to0$, in which case $\delta^2\to\sigma^2$ and $\limsup D_I\leq\sigma^2/(1+\sigma^2u_0)<\sigma^2$. This proves strict superiority to output rights in this region.

For the remaining region $0<k_I/\nu_s^2<u_0$, the learning errors $D_L(k)$ for $0<k\leq k_I$ remain uniformly in a compact neighborhood of $\sigma^2$ for small $u_0$ and small noise. The supporting welfare properties give a lower bound on $W_k$ and a strictly positive lower bound on $-W_D$ there; $-D_L'(k)$ is bounded below by a positive constant times $1/\nu_s^2$. Thus $k\mapsto W(k,D_L(k))$ strictly increases up to $k_I$ for sufficiently small noise. For any output-rights optimum with $k_O<k_I$, welfare is at most $W(k_O,D_L(k_O))<W_I$. For any with $k_O\geq k_I$, let $D^*$ be the fixed-error inverse of $k(D)$ at $k_O$ (with $D^*=\infty$ at $k_H$). The bound $k_O\leq k(D_O)$ implies $D_O\geq D^*\geq\delta^2$. The generic-learning comparison above then implies
\[
 W(k_O,D_O)\leq W(k(D^*),D^*)\leq W(k_I,\delta^2)<W_I.
\]
These pointwise comparisons also give a strict gap for the supremum over output policies at each fixed set of primitives. Indeed, for quantities bounded away below $k_I$ the increasing learning-curve comparison gives a strict gap, and for quantities approaching $k_I$ from below the inverse fixed-error bound applies with $D^*\to\delta^2$, leaving the same strict gap by continuity. This covers every sequence of output optima, including limits at zero or at monopoly. Hence $W_I>W_O$ throughout the full-individual-learning region.

In the generic-learning region, $W_I=W(k_I,\delta^2)<W(0,\sigma^2)$. For sufficiently small noise this gap is uniformly positive over the region: the strict condition $N(k_I)>0$ near $k_I=0$ guarantees full learning there, independently of noise, so the generic region is bounded away from $\delta^2=\sigma^2$; the generic welfare benchmark is strictly decreasing. Uniform attainability of the output bound then gives $W_O>W_I$. When $F_0\leq0$, $W_O>W(k_H,\infty)$ for sufficiently small noise by the same uniform limit. When $F_0>0$, $W_C\to W(k_H,0)>W(0,\sigma^2)$ uniformly because $D_C\leq\nu_s^2/k_H$. Combining these comparisons with the unique collective-versus-individual threshold established above yields every ordering in Theorem~\ref{thm:CI}, including the equality of individual and output welfare at limited differentiation. \qed

\section{Supplementary contracting and financing arguments}\label{sec:extensions}
\paragraph{Advance procurement.}
The sparse-corpus sequence has positive production in each market at every finite population size. It characterizes works produced for sale and acquired afterwards. If the platform could instead commission $n^{-1/2}$ works per creator with training permission, aggregate cost would be of order $\sqrt n$, while full acquisition would reduce limiting error from $\sigma^2$ to $\delta^2$ for $\delta^2<\sigma^2$. The increase in access revenue per market would approach $he^{-h}[1/(1+\delta^2)-1/(1+\sigma^2)]$. This creates an order-$n$ gross incentive to procure additional information, subject to participation and contracting costs. Commissioning may therefore remove the sparse-corpus constraint. Its welfare under this particular construction approaches $W(0,\delta^2)>W(0,\sigma^2)$, but comparison with collective licensing depends on the informational productivity and cost of procurement. Positive fixed entry costs would also affect the sparse-corpus outcome, since individual profits vanish along the sequence.

\paragraph{Licensing surplus and production incentives.}
Consider an alternative local contract under which creator $i$ receives its exact-loss compensation plus a share $\gamma\in[0,1)$ of positive incremental local combined revenue $[T(k_i,D_{L,i})-T(k_i,D_{-i})]_+$. At fixed $\delta^2>\sigma^2$ and away from acquisition indifference, consider the large-population acquisition problem. In the large-population acquisition comparison, dispersed acquisition still strictly dominates bounded shared precision because the extra payment vanishes when individual learning vanishes. Once shared precision diverges, the platform retains the fraction $1-\gamma$ of any positive incremental combined revenue from individual learning, so the strict endpoint comparison is unchanged conditional on symmetric production. In a neighborhood of a strict full-learning equilibrium the creator solves
\begin{multline*}
\max_{k_i\in[0,1]}\Big\{R(k_i,\delta^2)-ck_i\\
+\gamma\big[T(k_i,\delta^2\nu_s^2/(\nu_s^2+\delta^2 k_i))-T(k_i,\delta^2)\big]_+\Big\},
\end{multline*}
where the local expression applies when the acquisition regime remains full. At the exact-loss optimum, the derivative of generic combined revenue with respect to capacity is $c-h(1+\sigma^2)/(1+\delta^2)>0$. If $h\leq1$, superior-AI combined revenue weakly decreases with capacity holding error fixed. For fixed positive $k_I$, the marginal change in individual error tends to zero with $\nu_s^2$. Hence, for sufficiently small learning noise, the derivative of incremental licensing surplus at $k_I$ is strictly negative. At smooth pricing points the local production optimum decreases with $\gamma$ at zero, by the negative curvature $-(\delta^2-\sigma^2)/[(1+\delta^2)k_I]$ of the exact-loss objective. The implicit function theorem then gives the local comparative static. Additional licensing income can weaken marginal creation incentives because larger catalogs improve the commercial opportunities available after refusal. In the strict generic-learning regime the limiting local surplus vanishes and limiting production is unchanged.

\paragraph{Financing and access pricing.}
Partial licenses are feasible under collective rights. The endpoint result follows from combined commercial revenue. If that revenue falls below monopoly revenue, no redistribution can satisfy both participation constraints. Conditional on production, granting the association a fixed share less than one of incremental joint revenue leaves the acquisition optimum and feasibility unchanged, although sharing can change investment incentives.

At perfect AI accuracy, human prices cannot exceed $h$ and total sales cannot exceed one, so $T(k_H,0)\leq h$. In particular, $h<(1+c)e^{-(1+c)}/(1+\sigma^2)$ implies $F_0<0$. Unaffordability thus occurs on an open interval of positive prices. Conversely, allow a monopoly platform to choose an unrestricted access price, holding monopoly production and a learned technology with $D<\sigma^2$ fixed. For sufficiently large finite $h$, human capacity binds: as $h$ grows, the demand problem approaches monopoly and the monopoly clearing price is strictly above one. Human demand and AI sales then imply $e^{-p}=(1+\sigma^2)k_H+(1+D)s_A$. The loss requiring compensation is
\[
 k_H(1+c-p)=k_H\log\left(1+\frac{(1+D)s_A}{(1+\sigma^2)k_H}\right)<\frac{1+D}{1+\sigma^2}s_A.
\]
For sufficiently large $h>(1+D)/(1+\sigma^2)$, access revenue covers this loss. A monopoly platform can finance collective licensing of a superior technology by serving consumers with high intellectual requirements. Sufficiently high access prices violate $h<c$ and change AI consumption, placing this case outside the welfare comparison.

\section{Efficient informational investment}\label{sec:efficient}
Consider a planner who acquires all available information and allocates human and AI works efficiently, taking the population limit before making individual learning accurate. AI has zero marginal resource cost. For fixed positive differentiation and sufficiently small positive learning noise, efficient production supplies information supporting individual AI of error below $\sigma^2$. Since this technology is superior and unconstrained, efficient consumption uses only AI. The planner chooses production to maximize
\[
 \max_{k\in[0,1]}\left\{\frac{1}{1+\delta^2\nu_s^2/(\nu_s^2+\delta^2k)}-ck\right\}.
\]
The marginal informational return is $\delta^4\nu_s^2/[\nu_s^2(1+\delta^2)+\delta^2k]^2$. This is strictly decreasing in production. Equating it to $c$ yields an interior solution at sufficiently small noise. Its error tends to zero and its welfare tends to one. Any allocation with all available works of error at least $\sigma^2$ yields gross welfare at most $1/(1+\sigma^2)$, establishing global optimality of the solution for sufficiently small noise. The objective provides an upper bound market by market even with heterogeneous production and imperfect shared learning; full acquisition at the symmetric positive optimum attains that bound in the population limit.

For fixed $\delta^2>0$ and sufficiently small positive $\nu_s^2$, efficient production is
\[
 k_{\mathrm{FB}}=\sqrt{\nu_s^2/c}-\nu_s^2(1+1/\delta^2).
\]
If $\delta^2>\sigma^2$, $k_U<k_{\mathrm{FB}}<k_I<k_H$. If $0<\delta^2\leq\sigma^2$, $k_I=0<k_{\mathrm{FB}}<k_H$ in the population limit.

Efficient production is of order $\nu_s$, whereas profitable unrestricted imitation at positive differentiation requires $k_U<\nu_s^2(1/\sigma^2-1/\delta^2)$ when $\delta^2>\sigma^2$. Input rights can preserve production beyond the informational requirements of efficient learning. With limited differentiation, individual rights supply too little information per market. At $\delta^2=0$ the planner needs no individual learning and vanishing per-market production can support perfect shared learning in the population limit. These are production comparisons: welfare losses also reflect the positive access price in institutional equilibria. External financing of collective compensation could permit training while retaining monopoly production, which remains excessive relative to the first best.

\bibliographystyle{plainnat}
\bibliography{references}
\end{document}